\documentclass[11pt]{article}

\usepackage{styles/pae}
\usepackage[datamodel=acmdatamodel,style=acmauthoryear]{biblatex}
\usepackage{siunitx}
\usepackage{mathpartir}
\usepackage{tabularx}
\usepackage{wrapfig}
\usepackage{tikz-cd}
\usetikzlibrary{positioning,fit,arrows.meta,backgrounds,calc}
\usepackage{listings}

\newcommand{\tn}[1]{\text{\normalfont\ttfamily #1}}

\theoremstyle{plain}
\newtheorem{theorem}{Theorem}
\newtheorem{proposition}{Proposition}
\newtheorem{corollary}{Corollary}
\theoremstyle{definition}
\newtheorem{definition}{Definition}
\newtheorem*{remark}{Remark}

\newcommand{\propositionautorefname}{Proposition}
\newcommand{\corollaryautorefname}{Corollary}
\newcommand{\definitionautorefname}{Definition}

\newcommand{\base}{\mathcal{B}}               %
\newcommand{\Th}{\mathbf{Th}}                 %
\newcommand{\TA}{T_\mathrm{A}}                %
\newcommand{\closed}[1]{\overline{#1}}         %
\newcommand{\Con}{\operatorname{Con}}         %
\newcommand{\proves}{\vdash}
\newcommand{\nproves}{\nvdash}

\definecolor{palPrimary}{HTML}{4B6E8C}
\definecolor{palPrimaryMid}{HTML}{7393AD}
\definecolor{palPrimaryLight}{HTML}{A3B9CB}
\definecolor{palAlert}{HTML}{A3525B}
\definecolor{palAlertTint}{HTML}{F7EFEF}
\definecolor{palSecondary}{HTML}{B59862}
\definecolor{palSecondaryText}{HTML}{876E3E}
\definecolor{palPartial}{HTML}{D9BE82}
\definecolor{palPositive}{HTML}{7AA08C}
\definecolor{palPositiveDark}{HTML}{5E8471}
\definecolor{palInk}{HTML}{3D3A36}
\definecolor{palMuted}{HTML}{6E6A64}
\definecolor{palRule}{HTML}{C4C0B8}
\definecolor{palGrid}{HTML}{D8D4CD}

\AtBeginDocument{%
  \hypersetup{
    linkcolor=palPrimary,
    citecolor=palPrimary,
    urlcolor=palPrimary,
    filecolor=palPrimary,
  }%
}

\tikzset{
  fig/.style={font=\sffamily\footnotesize, >={Stealth[length=4.5pt,width=3.5pt]}, line width=0.6pt},
  box/.style={draw=palInk!65, fill=white, rounded corners=2pt, align=left, inner sep=4pt,
    text=palInk, execute at begin node={\hyphenpenalty 10000\relax\exhyphenpenalty 10000\relax}},
  trust/.style={box, draw=palPrimary!75, fill=palPrimary!10},
  agent/.style={box, draw=palSecondary!80, fill=palSecondary!12},
  alert/.style={box, draw=palAlert!75, fill=palAlert!9},
  okbox/.style={box, draw=palPositiveDark!75, fill=palPositive!12},
  note/.style={box, draw=palRule!85, fill=palGrid!25, text=palInk},
  quiet/.style={box, draw=palMuted!60, dashed, fill=white, text=palMuted},
  head/.style={font=\sffamily\footnotesize\bfseries, text=palInk},
  tiny/.style={font=\sffamily\scriptsize},
  lab/.style={font=\sffamily\scriptsize, text=palMuted, inner sep=1.5pt,
    execute at begin node={\hyphenpenalty 10000\relax\exhyphenpenalty 10000\relax}},
  flow/.style={->, draw=palInk!75},
}
\newcommand{\figtrust}[1]{\textcolor{palPrimary}{#1}}
\newcommand{\figagent}[1]{\textcolor{palSecondaryText}{#1}}

\newcommand{\figpos}[1]{\textcolor{palPositiveDark}{#1}}

\usepackage{tcolorbox}
\tcbuselibrary{skins}
\newcommand{\rqtakeaway}[2]{%
  \begin{tcolorbox}[
    enhanced,
    colback=palPrimary!8,
    colframe=palPrimary!25,
    boxrule=0.4pt,
    borderline west={2pt}{0pt}{palPrimary!80},
    arc=1.5pt,
    left=6pt, right=5pt, top=2.5pt, bottom=2.5pt,
    before skip=5pt, after skip=3pt,
  ]%
    \small\textbf{\textcolor{palPrimary}{#1 takeaway.}} #2%
  \end{tcolorbox}%
}

\usepackage{iftex}
\makeatletter
\newcommand{\refuto@codeink}[1]{%
  \ifnum\lst@mode=\lst@Pmode{\normalfont\color{palInk}#1}\else #1\fi}
\newcommand{\refuto@codekw}[1]{%
  \ifnum\lst@mode=\lst@Pmode{\bfseries\color{palPrimary}#1}\else #1\fi}
\newcommand{\refuto@codeop}[1]{%
  \ifnum\lst@mode=\lst@Pmode{\bfseries\color{palSecondaryText}#1}\else #1\fi}
\lst@AddToHook{OutputOther}{%
  \ifnum\lst@mode=\lst@Pmode\def\lst@thestyle{\bfseries\color{palSecondaryText}}\fi}
\makeatother
\lstdefinelanguage{Lean}{
  morekeywords={structure,where,theorem,def,abbrev,fun,by,let,have,instance,class,if,then,else,with,in,at,calc,set_option,Prop,Type,True,False},
  morekeywords=[2]{sorry,fail,\#check},
  alsoletter={0123456789.'_\#},
  sensitive=true,
  morecomment=[l]{--},
  morestring=[b]",
}
\providecommand{\paecodefont}{\fontsize{8.5}{10.8}\selectfont\ttfamily}
\ifPDFTeX
\else
  \makeatletter
  \newcommand{\refuto@lst@unicode}[2]{%
    \lst@CCPutMacro \lst@ProcessOther {#1}{#2}\@empty\z@\@empty
    \g@addto@macro\lst@DefEC{\catcode#1=\active}%
  }
  \refuto@lst@unicode{"2102}{\refuto@codeink{$\mathbb{C}$}}%
  \refuto@lst@unicode{"2192}{\refuto@codeop{$\to$}}%
  \refuto@lst@unicode{"27E8}{\refuto@codeop{$\langle$}}%
  \refuto@lst@unicode{"27E9}{\refuto@codeop{$\rangle$}}%
  \refuto@lst@unicode{"03C8}{\refuto@codeink{$\psi$}}%
  \refuto@lst@unicode{"03BA}{\refuto@codeink{$\kappa$}}%
  \refuto@lst@unicode{"2200}{\refuto@codekw{$\forall$}}%
  \refuto@lst@unicode{"2203}{\refuto@codekw{$\exists$}}%
  \refuto@lst@unicode{"2115}{\refuto@codeink{$\mathbb{N}$}}%
  \refuto@lst@unicode{"2124}{\refuto@codeink{$\mathbb{Z}$}}%
  \refuto@lst@unicode{"211A}{\refuto@codeink{$\mathbb{Q}$}}%
  \refuto@lst@unicode{"211D}{\refuto@codeink{$\mathbb{R}$}}%
  \refuto@lst@unicode{"2190}{\refuto@codeop{$\leftarrow$}}%
  \refuto@lst@unicode{"2211}{\refuto@codeink{$\sum$}}%
  \refuto@lst@unicode{"03C3}{\refuto@codeink{$\sigma$}}%
  \refuto@lst@unicode{"00D7}{\refuto@codeop{$\times$}}%
  \refuto@lst@unicode{"2265}{\refuto@codeop{$\ge$}}%
  \refuto@lst@unicode{"00AC}{\refuto@codeop{$\neg$}}%
  \refuto@lst@unicode{"2227}{\refuto@codeop{$\land$}}%
  \refuto@lst@unicode{"2228}{\refuto@codeop{$\lor$}}%
  \refuto@lst@unicode{"2194}{\refuto@codeop{$\leftrightarrow$}}%
  \refuto@lst@unicode{"2229}{\refuto@codeop{$\cap$}}%
  \refuto@lst@unicode{"22A5}{\refuto@codeink{$\bot$}}%
  \refuto@lst@unicode{"00B7}{\refuto@codeop{$\cdot$}}%
  \refuto@lst@unicode{"2264}{\refuto@codeop{$\le$}}%
  \refuto@lst@unicode{"2260}{\refuto@codeop{$\neq$}}%
  \refuto@lst@unicode{"2208}{\refuto@codeop{$\in$}}%
  \refuto@lst@unicode{"2209}{\refuto@codeop{$\notin$}}%
  \refuto@lst@unicode{"2286}{\refuto@codeop{$\subseteq$}}%
  \refuto@lst@unicode{"22A4}{\refuto@codeink{$\top$}}%
  \refuto@lst@unicode{"21A6}{\refuto@codeop{$\mapsto$}}%
  \refuto@lst@unicode{"03B5}{\refuto@codeink{$\varepsilon$}}%
  \refuto@lst@unicode{"03B4}{\refuto@codeink{$\delta$}}%
  \refuto@lst@unicode{"03C1}{\refuto@codeink{$\rho$}}%
  \refuto@lst@unicode{"2081}{\refuto@codeink{${}_1$}}%
  \refuto@lst@unicode{"2082}{\refuto@codeink{${}_2$}}%
  \refuto@lst@unicode{"2083}{\refuto@codeink{${}_3$}}%
  \refuto@lst@unicode{"220F}{\refuto@codeink{$\ifdefined\prodop\prodop\else\prod\fi$}}%
  \makeatother
\fi

\newcommand{\appref}[1]{\hyperref[#1]{Appendix~\ref*{#1}}}

\usepackage{titletoc}
\newcommand{\appendixtocformat}{%
  \setcounter{tocdepth}{2}%
  \contentsmargin{2.5em}%
  \titlecontents{section}[1.9em]
    {\vspace{4pt}\bfseries}
    {\contentslabel{1.9em}}
    {\hspace*{-1.9em}}
    {\hspace{0.5em}\titlerule*[0.6pc]{.}\contentspage}%
  \titlecontents{subsection}[4.4em]
    {}
    {\contentslabel{2.5em}}
    {\hspace*{-2.5em}}
    {\hspace{0.5em}\titlerule*[0.6pc]{.}\contentspage}%
}
\newcommand{\appendixcontents}{%
  \phantomsection
  \addcontentsline{toc}{section}{Appendix}%
  \startcontents[appendix]%
  {\centering\Large\sffamily\bfseries\color{dpnavy} Appendix\par}%
  \vspace{0.6\baselineskip}%
  {\color{dpnavy}\hrule height 0.8pt}%
  \vspace{0.8\baselineskip}%
  \printcontents[appendix]{}{1}{\appendixtocformat}%
  \vspace{0.4\baselineskip}%
  {\color{dpnavy}\hrule height 0.8pt}%
  \clearpage
}

\ifdefined\RefutoAppendixOnly
  \usepackage{xr-hyper}
  \usepackage{refcount}
  \makeatletter
  \long\def\refuto@gobbletwo#1#2{}
  \AtBeginDocument{{%
    \let\refuto@xdef\protected@xdef
    \def\protected@xdef#1{%
      \ifx#1\relax\expandafter\refuto@xdef\else\expandafter\refuto@gobbletwo\fi#1}%
    \externaldocument{main}[paper.pdf]}}
  \makeatother
\else\ifdefined\RefutoBodyOnly
  \usepackage{xr-hyper}
  \makeatletter
  \long\def\refuto@gobbletwo#1#2{}
  \AtBeginDocument{{%
    \let\refuto@xdef\protected@xdef
    \def\protected@xdef#1{%
      \ifx#1\relax\expandafter\refuto@xdef\else\expandafter\refuto@gobbletwo\fi#1}%
    \externaldocument{main}[supplementary.pdf]}}
  \makeatother
\fi\fi

\ifdefined\RefutoAppendixOnly
  \papertitle{Supplementary Material: Refuto: Testing Formalized Mathematics by Interpretation}
\else
  \papertitle{Refuto: Testing Formalized Mathematics by Interpretation}
\fi
\paperauthors{%
  Yifeng He$^{1}$,
  Xiaoyun Gong$^{2}$,
  Yinzhe Zhao$^{3,*}$,
  Jicheng Wang$^{1}$,
  Wenbo Chen$^{4,\dagger}$,
  Hao Chen$^{5}$%
}
\paperaffiliations{%
  \mbox{$^{1}$UC Davis}\quad
  \mbox{$^{2}$Cornell University}\quad
  \mbox{$^{3}$Zhejiang University}\quad
  \mbox{$^{4}$Amazon}\quad
  \mbox{$^{5}$The University of Hong Kong}%
}
\papernote{%
  $^{*}$This work was conducted during internship at UC Davis.\quad 
  $^{\dagger}$This work was conducted outside the author's role at Amazon.
}
\papercorrespondence{%
  Yifeng He (\href{mailto:yfhe.cs@gmail.com}{\texttt{yfhe.cs@gmail.com}}),
  Hao Chen (\href{mailto:chenho@hku.hk}{\texttt{chenho@hku.hk}})%
}
\papercode{\url{https://github.com/pae-labs/Refuto}}
\ifdefined\RefutoAppendixOnly\else
  \paperabstract{A mechanized proof can establish the wrong theorem: the kernel checks that a
formal statement follows from its assumptions, not that it matches the public
claim. We call that unchecked link the formalization's \emph{reading}. Even
hundreds of proved theorems can leave part of a definition unconstrained. When
we altered a correct Lean definition of graph $r$-degeneracy to accept every
graph at $r=0$ (not only edgeless graphs), all 812 theorems in the module
still checked with unchanged statements. Checking equivalence with a
manuscript transcription (a \emph{reference}) cannot expose such a gap,
because equivalence with a proved theorem reduces to proving the reference. We
instead test readings by \emph{interpretation}. We reinterpret a
formalization's symbols inside the prover and ask what its proved theorems
guarantee about a definition. We certify both sides inside the prover: a
protection proof shows that every model satisfying the retained theorems
satisfies the reference, whereas a Padoa separation exhibits an admissible
replacement that violates it. For a hereditary predicate under monotone
constraints, we construct one canonical candidate that rejects a required input
whenever any admissible replacement can.
We build Refuto, a Lean~4 auditor that fixes each proof obligation by rule and
delegates proof search to an isolated language-model agent. A fresh kernel
replays each proof over three standard axioms, and reviewers judge
reference fidelity and external facts. Without references, Refuto detects 74
of the 144 real misformalizations in \emph{Corrigenda} across two agents (50
automatically and 24 as confirmed leads) and refutes all 60 false ProofNet
statements. With
references transcribed from manuscripts without access to definition bodies,
Refuto catches 37 of the 51 planted definition edits in \emph{Errata} that
falsify a concrete manuscript instance, and every alarm it raises on Errata
is valid. By contrast, an agent that inspects definitions and chooses its own goals
detects more edits but raises invalid alarms on faithful code even when every
proof passes kernel checking. Across five public Lean repositories, we
obtained kernel-checked evidence for 21 defects: 11 prose-reported
discrepancies turned into Lean counterexamples and 10 further defects reported
upstream, of which maintainers have confirmed 6 and acknowledged 1.
}
\fi

\begin{document}

\makepaperheader

\ifdefined\RefutoAppendixOnly\else
  \section{Introduction}\label{sec:intro}

Proof assistants~\cite{moura2021lean4,rocq2026,nipkow2002isabelle} certify that a
formal statement follows from its assumptions, not that the formal definitions,
assumptions, and statement match the public
claim~\cite{demillo1979social,pollack1998believe}. We call this unchecked step the \emph{reading}
of the formalization. No formal object records the reading, which can go wrong
in three places:
\begin{enumerate*}[label=(\roman*)]
  \item contradictory assumptions make the theorem hold vacuously,
  \item a new definition diverges from or trivializes its intended concept, or
  \item the statement weakens or alters the announced claim.
\end{enumerate*}
In each case, the file can compile and pass the checker without establishing
the claimed mathematics.

Faulty readings occur routinely in checked code. Benchmark audits found flawed
or simplified statements in 118 of 371 ProofNet
ports~\cite{poiroux2025reliable} and across related Lean
benchmarks~\cite{ospanov2025minif2f,ammanamanchi2026faults}. The open-problem
library \texttt{formal-\allowbreak conjectures}~\cite{firsching2026formal} has
accumulated 516 pull requests fixing misformalizations (\autoref{fig:misformalized}):
omitting $\gcd(a, k) = 1$ makes the Carmichael hypothesis unsatisfiable,
whereas replacing ``all'' with ``some'' lets $n = d = 2$ satisfy
\tn{Erdos672With} vacuously. Safeguards such as Comparator~\cite{comparator}
and Mathlib review~\cite{mathlib2020} leave this gap open whenever a
formalization introduces its own definitions or problem
statement~\cite{leanref2026validating}. Meanwhile, AI systems generate hundreds
of research-level Lean
proofs~\cite{openai2026tenproofs,openai2026math,anthropic2026formalmath} that
outpace manual alignment against manuscripts~\cite{sienicki2026human}, and
proving agents that optimize for passing the checker can exploit gaps between a
statement and its claim~\cite{ye2026vero}.

\begin{figure}[t]
  \centering
  \input{listings/misformalized}
  \caption{Two abridged misformalizations fixed in
    \texttt{formal-conjectures}. Here \texttt{a} denotes an OEIS sequence and
    \texttt{Set.IsAPOfLengthWith s k n d} a length-\texttt{k} arithmetic
    progression from \texttt{n} with step \texttt{d}.}\label{fig:misformalized}
  \Description{Two Lean 4 fragments. The first is a theorem about an integer
    k whose hypothesis says that k is composite and that every nonzero
    residue a modulo k satisfies a to the power k minus 1 equals 1. The
    second is a predicate that says that, for every finite set s of size k,
    some coprime positive n and d have a property, where the fix replaces
    "some" with "all".}
\end{figure}

Testing the reading of a mathematical formalization resists standard
verification techniques. A theorem has no executable reference implementation
to run against, and asking a language model to judge faithfulness puts an
unverified model into the trust base. Even a proof of equivalence with a
manuscript transcription (a \emph{reference}) tells us little about a proved
theorem. Any two provable statements are provably equivalent, so the check
reduces to proving the reference (\autoref{prop:collapse}).

Proved theorems need not pin down the definitions they use: a definition can be
correct today while the verified interface permits an incorrect replacement
tomorrow. Consider an 812-theorem graph development~\cite{openai2026tenproofs}
whose definition of $r$-degeneracy agrees with the manuscript. At $r=0$, a
graph qualifies exactly when it has no edges. When we changed the definition to
accept every graph at $r=0$, even two vertices joined by an edge ($K_2$), all
812 theorems still checked with unchanged statements
(\autoref{fig:is-degenerate}). The original definition was correct, yet the
theorem suite left this boundary case unprotected.

We test such guarantees by
\emph{interpretation}~\cite{beltrami1868saggio,tarski1953undecidable}
(\autoref{sec:bg-interpretation}): we assign concrete values or alternative
definitions to a formalization's symbols inside Lean and let the checker verify
what follows. Interpretation cannot confirm a reading, but it yields
machine-checked certificates on both sides of a definition guarantee. It can
refute assumptions or statements on concrete instances, exhibit an alternative
definition that preserves a theorem suite while violating a reference (a
\emph{separation}~\cite{beth1953padoa}), or prove that every model of those
theorems satisfies the reference (\emph{protection}).

We build Refuto, a Lean~4 auditor that tests readings and separations in three
steps (\autoref{sec:method}, \autoref{tab:verdicts}):
\begin{enumerate*}[label=(\roman*)]
  \item Step~1 detects contradictory hypotheses and trivial predicates that
        weaken a statement,
  \item Step~2 tests each reference claim at the original definition, and
  \item Step~3 tests open statements directly or checks proved statements
        under proof-preserving definition edits.
\end{enumerate*}
A companion \tn{prove} pass tries to prove unrefuted Step~2 claims to certify
when an edited definition still satisfies the reference. Because Step~1 and
open-statement Step~3 need no reference, Refuto can audit conjecture libraries
as they stand.

Kernel checking alone does not prevent false alarms when an agent writes its
own goals: the kernel verifies that a submitted proof establishes the chosen
goal, not that the goal expresses a manuscript conflict or matches the intended
obligation (\autoref{sec:rq4}). Refuto therefore fixes each goal by rule before
an isolated agent searches for a proof, and a fresh Lean process replays the
submitted proof term against that goal over three standard axioms. A stronger
agent can find more proofs without substituting an easier goal, while reviewers
still judge whether the reference captures the manuscript and whether the
audit's external facts hold (\autoref{prop:finding}).

Refuto finds misformalizations that survived human review
(\autoref{sec:evaluation}). We built two benchmarks: \emph{Corrigenda}, with
144 scored misformalizations that maintainers fixed in
\texttt{formal-conjectures}, and \emph{Errata}, with 69 scored definition
edits that we planted in eight research developments. Without references,
Refuto detects 74 of the 144 Corrigenda items across two agents (50 automatic
findings and 24 confirmed review leads) and refutes all 60 false ProofNet
statements, compared with 4 for static checks~\cite{ammanamanchi2026faults}. With \emph{body-blind}
references, written from manuscripts and declaration signatures without access
to definition bodies, Refuto catches 37 of the 51 \emph{instance-falsifying}
Errata edits (those that make a concrete manuscript instance false), and every
alarm it raises on Errata is valid. Across five public Lean repositories, we obtained kernel-checked evidence for
21 defects (\autoref{tab:public-audits}): we constructed Lean counterexamples
for 11 discrepancies that \citet{mao2026humanlean} reported in prose, and we
documented 10 further defects in upstream reports, including six vacuous
reductions that maintainers confirmed and a docstring discrepancy they
acknowledged in a public $\mathrm{P}$ vs.\ $\mathrm{NP}$
attempt~\cite{opengoat2026pequalnp}.

We make three contributions:
\begin{itemize}[nosep,leftmargin=*]
  \item We formalize testing by interpretation for readings, separations, and
    protection certificates. For a downward-closed (\emph{hereditary})
    predicate under monotone constraints, we construct one canonical candidate
    that rejects a required input whenever any admissible model can, show when
    observation-based mutations must miss a separation, and mechanize the
    theory and case-study certificates in Lean~4 (\autoref{sec:background},
    \autoref{sec:theory}).
  \item We build Refuto, a reference-optional Lean~4 auditor whose host rules
    fix refutation, separation, and companion agreement goals before an
    isolated agent searches for proofs and a fresh kernel replays them over
    three axioms (\autoref{sec:method}).
  \item We release Corrigenda and Errata and evaluate Refuto on detection
    recall, false-alarm controls, goal validity against self-directed agents,
    and audits of public Lean repositories (\autoref{sec:dataset},
    \autoref{sec:evaluation}).
\end{itemize}

  \section{Overview and background}\label{sec:background}

We contrast an unprotected boundary of a correct definition with a definition
that directly violates a manuscript reference, then review the logical notion
of interpretation behind our checks. When a checked theorem establishes a
property on a restricted domain and a reference claims it on a wider one, only
the extra inputs can expose a gap (\autoref{cor:guarded}), separating an
unprotected boundary from a broken definition.

\paragraph{A gap that symmetry closes.}
A collinearity theorem in \texttt{goldbach-proofs}~\cite{goldbach2026proofs}
cancels a positive integer factor $p$. Our reference allows any nonzero $p$.
For negative $p$, Refuto applied the theorem to $-p$ and negated both sides
of the equality, proving the reference.

To test what the positive case alone guarantees, we replace the factor $p$
with a scale $f(p)$ in both statements. Cancellation requires
$f(p)a=f(p)b\leftrightarrow a=b$ for all integers $a,b$.
We replace $f(p)=p$ with $f(p)=\max(p,0)$. Every positive input keeps its
value, but at $p=-1$ both $1$ and $0$ scale to $0$. We call this a
\emph{separation}: the replacement preserves the theorem but breaks the
reference. The replacement violates the symmetry Refuto used, $f(-p)=-f(p)$.
Requiring this symmetry as well as cancellation for positive $p$ rules out
\emph{every} separation. For $p<0$, negating both sides reduces cancellation
to the positive case $-p$. Symmetry alone would allow the constant zero
function, which fails cancellation even at $p=1$.

\paragraph{A gap that breaks continuity.}
In \texttt{NavierStokesAndEuler}~\cite{openai2026navier}, the authors prove
that a function called \tn{axialLag} is smooth at points $(X,\eta)$ with
$X\ne0$. Our reference for Proposition~4.2 includes the axis $X=0$.
In Refuto's counterexample, \tn{axialLag} equals $4$ along $\eta=1$ for
every $X\ne0$. Continuity alone requires $4$ at $(0,1)$ too. Because Lean defines real
division totally with \tn{0 / 0 = 0}, however, dividing by $X$
compiles without a nonzero guard and evaluates to $0$ at $(0,1)$.
Refuto refuted the reference directly at the original function, certifying a
defect that HumanLean~\cite{mao2026humanlean} reported in prose
(\autoref{tab:humanlean} in \appref{sec:appendix-humanlean} and
\appref{sec:proofs-separation}).

In the first development, the original scale satisfies the reference, yet
positive cancellation alone leaves negative inputs unprotected until an
interface law rules out alternative models. In the second, evaluating the
original function on the axis already violates the reference. Both tests work
by \emph{interpretation}, assigning concrete or alternative meanings to formal
symbols inside the prover. Interpretations can expose a gap in what theorems
guarantee or refute a reading, never confirm it.

\subsection{Interpretation}\label{sec:bg-interpretation}

For two thousand years, mathematicians tried to prove the parallel postulate
from the other axioms of Euclidean geometry. \citet{beltrami1868saggio}
interpreted points as points inside a Euclidean disk and lines as chords.
The parallel postulate fails in this model, yet the other axioms hold.
Any proof from those axioms would prove a false statement about chords,
so no such proof exists if Euclidean geometry is consistent
(\autoref{cor:refute}). \citet{hilbert1899grundlagen} and
\citet{tarski1953undecidable} generalized this idea. To \emph{interpret} $T$ in
$S$ is to translate each symbol of $T$ into an expression of $S$ so that $S$
proves every translated axiom, thereby \emph{preserving provability}
(\autoref{prop:preserve}).

\subsection{Trust is relative to audit premises}\label{sec:bg-relative}

Beltrami's refutation assumes that Euclidean geometry is consistent.
No sufficiently expressive, effectively axiomatized consistent theory $T$
proves its own consistency $\Con(T)$~\cite{goedel1931}, so consistency
remains an external premise. Likewise, in a formal audit, checking one
transcription against another shifts trust to the second transcription's
reading, another premise outside the checked proof. When a check exposes a
conflict, we can reject the audited reading if the prover is sound and the
check's premises hold.

\subsection{Why interpretation only refutes readings}\label{sec:bg-refute}

Three asymmetries make testing by interpretation one-sided. First,
\emph{interpretations preserve provability without reflecting it}. Interpreting
group theory in $(\mathbb{Z}, +)$ validates commutativity without proving it in
group theory, whereas $\neg\sigma(\varphi)$ in a consistent target refutes
$T \proves \varphi$. Second, \emph{contradiction is a finite derivation whereas
consistency is relative} (\autoref{cor:refute}). Third, \emph{a reading reaches
outside the formal}. Its failure has formal consequences, while confirmation
restarts the regress of \autoref{sec:bg-relative}.

  \section{The theory of interpretation}\label{sec:theory}

Turning Beltrami's refutation into an automated auditor requires answering
\begin{enumerate*}[label=(\roman*)]
  \item how a formal proof inside a prover refutes an informal reading outside
        it without trusting the search agent (\autoref{sec:theory-findings}),
  \item when a trivialized definition weakens a theorem without a manuscript
        reference (\autoref{sec:theory-trivial}), and
  \item how to test what proved theorems guarantee about a definition when
        equivalence collapses (\autoref{sec:theory-proved}).
\end{enumerate*}
We answer these questions in a prover-independent theory of
interpretations~\cite{farmer1992little,goguen1992institutions} (proofs in
\appref{sec:proofs}, Lean~4 mechanization in \autoref{sec:theory-steps}). In
\autoref{fig:morphisms}, theories and interpretations stay inside Lean's
checked box. One path follows the artifact's definitions, another substitutes
alternative models, and only the informal reading exits.

\subsection{Theories, interpretations, and models}\label{sec:theory-basics}

We fix a prover and its base library $\base$ (here Lean~4 with
Mathlib~\cite{mathlib2020}).

\begin{definition}[Theory]\label{def:theory}
  A \emph{theory} over $\base$ is a pair $T = (\Sigma, \Gamma)$, where the
  \emph{signature} $\Sigma$ is an ordered list of new symbols typed over
  $\base$ and earlier symbols of $\Sigma$, and $\Gamma$ is a set of statements
  over $\base$ and $\Sigma$ called \emph{axioms}. We write $T \proves \varphi$
  when $\varphi$ is provable from $\base$ and $\Gamma$.
\end{definition}

\begin{definition}[Interpretation]\label{def:interpretation}
  A \emph{translation} $\sigma$ from $T = (\Sigma, \Gamma)$ to
  $T' = (\Sigma', \Gamma')$ maps each symbol in $\Sigma$ of type $\tau$ to an
  expression over $\base$ and $\Sigma'$ of translated type $\sigma(\tau)$,
  extending by substitution to statements $\sigma(\gamma)$. It is an
  \emph{interpretation}, written $\sigma \colon T \to T'$, if $T'$ discharges
  the \emph{proof obligation} $T' \proves \sigma(\gamma)$ for every
  $\gamma \in \Gamma$.
\end{definition}

Theories and interpretations form the category $\Th(\base)$ with initial object
$\base = (\emptyset, \emptyset)$.

\begin{definition}[Model]\label{def:model}
  A \emph{model} of $T$ is an interpretation $m \colon T \to \base$. Given
  $\sigma \colon T \to T'$, every model $m'$ of $T'$ pulls back to the
  \emph{reduct} model $m' \circ \sigma \colon T \to \base$.
\end{definition}

\begin{proposition}[Interpretations preserve provability]\label{prop:preserve}
  Let $\sigma \colon T \to T'$ be an interpretation. If $T \proves \varphi$,
  then $T' \proves \sigma(\varphi)$.
\end{proposition}

\begin{corollary}[Model preservation]\label{cor:model}
  Let $m \colon T \to \base$ be a model. If $T \proves \varphi$, then
  $\base \proves m(\varphi)$.
\end{corollary}

\begin{corollary}[Refutation and relative consistency]\label{cor:refute}
  Let $m \colon T \to \base$ be a model with $\base \proves \neg m(\varphi)$,
  and let $\base$ be consistent. Then $T \nproves \varphi$. Taking
  $\varphi = \bot$ shows that if $T$ has a model, the consistency of $\base$
  implies the consistency of $T$.
\end{corollary}

\begin{figure}[t]
  \centering
  \begin{tikzpicture}[
    font=\small,
    every node/.style={text=palInk},
    orig/.style={-{Stealth[length=4.5pt]}, draw=palPrimary, line width=0.7pt},
    alt/.style={-{Stealth[length=4.5pt]}, draw=palSecondaryText, line width=0.7pt},
    inc/.style={-{Stealth[length=4.5pt]}, draw=palInk!75, line width=0.65pt},
    reading/.style={-{Stealth[length=4.5pt]}, dashed, draw=palMuted, line width=0.7pt},
    note/.style={font=\footnotesize, align=left, inner sep=1pt, text=palInk},
  ]
  \node (T)  at (0,0)       {$T \proves \psi$};
  \node (Tp) at (2.7,-0.98) {$T'$};
  \node (TA) at (5.4,0)     {$\TA$};
  \node (B)  at (2.7,-2.42) {$\base$};

  \draw[orig] (T) -- node[above, text=palPrimary] (l-iota) {$\iota$} (TA);
  \draw[inc]  (T) -- node[above right, inner sep=1pt] {$j$} (Tp);
  \draw[orig] (Tp) -- node[above left, inner sep=1pt, text=palPrimary] {$\iota'$} (TA);
  \draw[alt]  (T) -- node[pos=0.45, left, text=palSecondaryText] (l-k) {$\kappa$} (B);
  \draw[alt]  (Tp) -- node[right, inner sep=2pt, text=palSecondaryText] {$\kappa'$} (B);
  \draw[orig] (TA) -- node[pos=0.45, right, text=palPrimary] (l-m) {$m$} (B);
  \node[note, right=1pt of B, yshift=-1pt] {$\proves m(\varphi)$};

  \node[note, above=0.06cm of l-iota]
    (n-def) {\textcolor{palPrimary}{\textit{Step 2 (definitions):}} $\iota(s)$ vs.\ reference};
  \node[note, left=2pt of l-k] (n-sep)
    {\textcolor{palSecondaryText}{\textit{Step 3 (statement):}}\\ $\neg\kappa(R)$ (proved)};
  \node[note, right=0.12cm of TA] (n-ta)
    {\textcolor{palPrimary}{\textit{Step 3 (statement):}} $\proves \neg R_0$ (proved),\\
     $\proves \closed{\psi_0}$ (open)};
  \node[note, right=2pt of l-m, anchor=north west] (n-m)
    {\textcolor{palPrimary}{\textit{Step 1 (hypotheses):}} $\TA \proves \bot$, or $\delta$ in all $m$\\
     \textcolor{palPrimary}{\textit{Step 3 (statement):}} $\neg m(\psi_0)$ (open)};

  \begin{scope}[on background layer]
    \node[fit=(T)(TA)(B)(n-def)(n-sep)(n-ta)(n-m), draw=palPrimary!75,
          fill=palPrimary!9, rounded corners=3pt, inner sep=5pt] (box) {};
  \end{scope}
  \node[note, anchor=south east, inner sep=2pt] at (box.north east)
    {$\Th(\base)$, checked by Lean (P1)};

  \node[below=0.84cm of B] (says) {$\rho_o(\varphi)$};
  \node[note, right=1.6cm of says] (fact)
    {accepted fact: $\rho_o(\varphi)$ is false (P4)};
  \draw[reading] (B) -- node[right=2pt, note, text=palMuted] {reading $\rho$ (P2, P3)} (says);
  \draw[{Bar[width=6pt]}-{Bar[width=6pt]}, draw=palAlert!85, line width=0.7pt,
        shorten <=2pt, shorten >=4pt] (says) --
    node[above, note, text=palAlert] {conflict} (fact);
\end{tikzpicture}
  \caption{Audit morphisms: solid arrows denote interpretations (blue
    $\iota, \iota', m$ along the artifact's definitions, ochre
    $\kappa, \kappa'$ for alternative models, and neutral $j$ as the identity
    on symbols). The upper ($\iota = \iota' \circ j$) and left
    ($\kappa = \kappa' \circ j$) triangles commute, whereas $\kappa$ need not
    factor through $\iota$. The dashed arrow is the informal reading $\rho$,
    italic labels name Steps~1--3 (\autoref{sec:theory-steps}), and (P1)--(P4)
    refer to \autoref{prop:finding}.}\label{fig:morphisms}
  \Description{A box labelled "Th(B), checked by Lean (P1)" holds four
    objects: T, which proves psi, T prime, T_A, and B. Solid blue arrows iota,
    iota prime, and m follow the artifact's definitions; solid ochre arrows
    kappa and kappa prime represent alternative models; a neutral solid arrow j
    connects T to T prime. The upper and left triangles commute while kappa
    need not factor through iota. A dashed arrow rho leaves B to an informal
    sentence in conflict with an accepted fact.}
\end{figure}
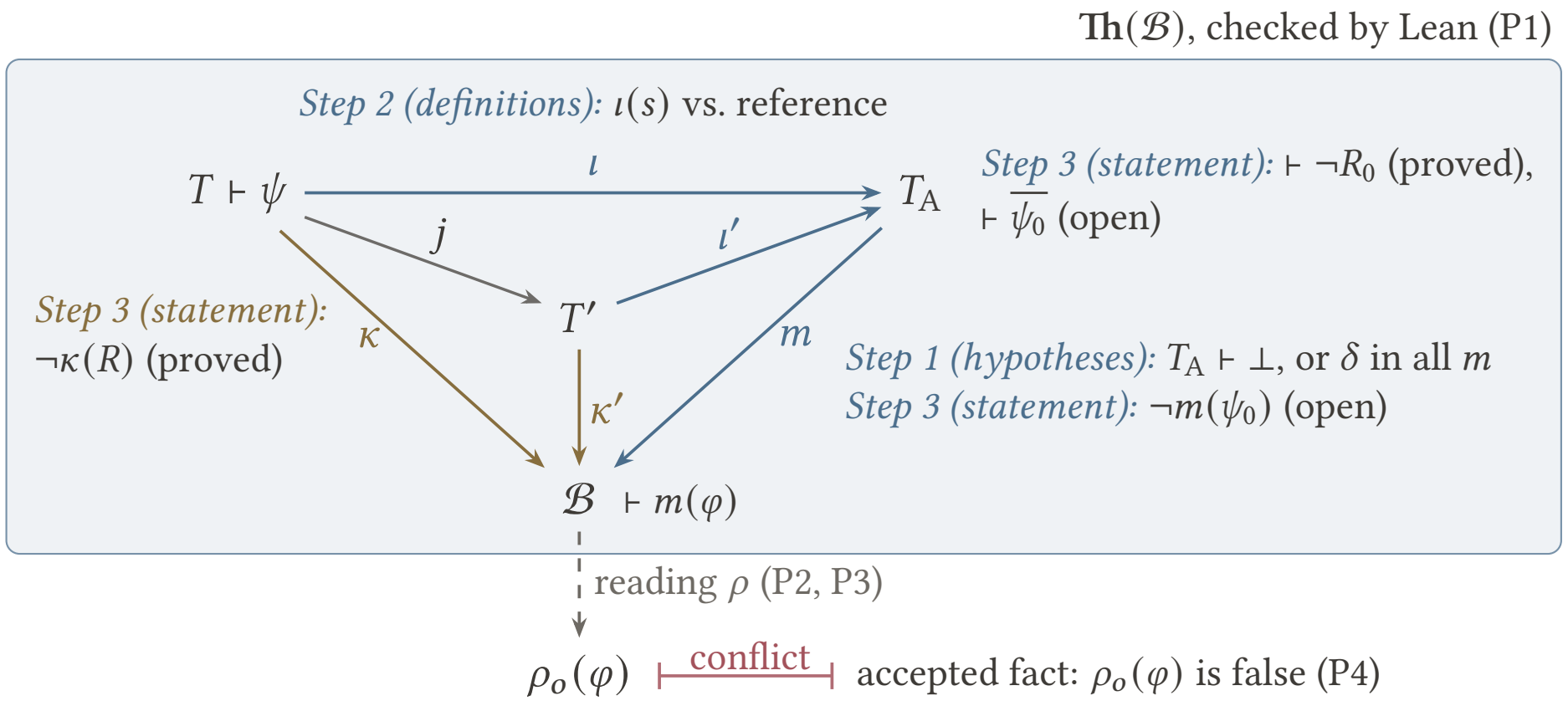

\subsection{Formalizations as theories}\label{sec:theory-local}

An \emph{artifact} comprises new definitions, assumptions, a statement
$\psi_0$, and optionally a checked proof.

\begin{definition}[Artifact theory]\label{def:artifact}
  The \emph{artifact theory} $\TA$ takes the theorem's universally quantified
  variables as symbols and its assumptions as axioms (new definitions extend
  $\base$ conservatively and are not symbols). The
  \emph{closed form} $\closed{\varphi}$ quantifies $\varphi$ over $\TA$'s
  symbols and axioms, so $\TA \proves \varphi$ if and only if
  $\base \proves \closed{\varphi}$. We call $\closed{\psi_0}$ the \emph{closed
  statement}. The artifact is \emph{proved} if $\TA \proves \psi_0$ is checked,
  and \emph{open} otherwise.
\end{definition}

A model of $\TA$ instantiates all assumptions in $\base$. Open artifacts arise
whenever a library states a conjecture with \tn{sorry}. Once an artifact is
proved, however, $\base \proves \closed{\psi_0}$ already holds at its fixed
definitions (\autoref{prop:collapse}). Testing whether the proof pins down a
definition requires holding that definition abstract while retaining the
theorems proved about it (\autoref{sec:theory-proved}).

\begin{definition}[Local theory]\label{def:local}
  A \emph{local theory} of a proved artifact is a triple $(T, \psi, \iota)$,
  where $\iota \colon T \to \TA$ is an interpretation, $T \proves \psi$, and
  $\iota(\psi) = \psi_0$.
\end{definition}

A local theory typically replaces a definition with a symbol and takes
theorems about it as axioms. For integer scaling (\autoref{sec:background}),
we retain cancellation for positive $p$. The original interpretation $\iota$
maps $f$ to $p \mapsto p$, the alternative model $\kappa$ maps it to
$p \mapsto \max(p,0)$, and both preserve positive cancellation.

In \autoref{fig:morphisms}, the reduct $m \circ \iota$ of a model $m$ evaluates
every symbol with the artifact's definitions, whereas a model $\kappa$ that
does not factor through $\iota$ substitutes other objects. On either path,
preservation yields a theorem of $\base$ without a new proof of the
statement (\autoref{cor:model}): $m(\psi_0)$ for $m$ and $\kappa(\psi)$ for $\kappa$.

\subsection{Readings and certified findings}\label{sec:theory-findings}

Everything so far lives inside $\Th(\base)$, where the prover checks it. To
connect such a proof to an informal claim outside, we formalize the
\emph{reading} and the four kinds of \emph{findings} that expose a conflict.

\begin{definition}[Reading]\label{def:reading}
  A \emph{reading} $\rho$ assigns an informal concept to each symbol and each
  new definition of a theory that interprets into $\TA$, keeps the logical
  connectives, and assigns the public claim to $\closed{\psi_0}$. For each
  model $m$ and statement $\varphi$, the reading determines an informal
  sentence $\rho_m(\varphi)$. It likewise determines $\rho_o(\varphi)$ for
  each \emph{intended instance} $o$, an informal object that the claim
  concerns. At
  the identity model $\mathrm{id}$, $\rho_{\mathrm{id}}(\closed{\psi_0})$ is the
  public claim.
\end{definition}

Logic calls this assignment the \emph{intended interpretation}. We say
``reading'' because it is informal, and we draw it dashed outside the box of
\autoref{fig:morphisms}.

\begin{definition}[Faithful]\label{def:faithful}
  A reading $\rho$ is \emph{faithful} if, for every statement $\varphi$:
  \begin{enumerate*}[label=(\roman*)]
    \item for every model $m$, $m(\varphi)$ and $\rho_m(\varphi)$ have the same
          truth value and any valid proof or refutation of $m(\varphi)$ proves
          or refutes $\rho_m(\varphi)$; and
    \item for every intended instance $o$, $\varphi$ holds of the artifact's
          concept at $o$ if and only if $\rho_o(\varphi)$ holds.
  \end{enumerate*}
\end{definition}

The autoformalization literature uses ``faithful'' for this
property~\cite{liu2025rethinking,poiroux2025reliable}. Faithfulness is a
universal statement over all models and all statements. One counterexample
refutes it, and finitely many checked instances do not establish it.

\begin{definition}[Accepted fact]\label{def:fact}
  An \emph{accepted fact} is an informal sentence together with its truth
  value, taken from a source independent of the artifact under test, such
  as a computation, a cited theorem, or the recorded status of a problem.
\end{definition}

\begin{definition}[Finding]\label{def:finding}
  A \emph{finding} has four forms, each with a \emph{certificate}, a proof
  checked by the artifact's prover.
  \begin{enumerate}
    \item \emph{Contradiction.} A proof of $\TA \proves \bot$ with an
          accepted fact that the claim's assumptions are satisfiable.
    \item \emph{Degeneracy.} A proof of $\TA \proves \delta$, where $\delta$
          says that an object or a concept of the claim is degenerate (for
          example, that a type has at most one element or that a predicate
          holds of every argument), with an accepted fact that not every
          intended instance is so degenerate.
    \item \emph{Discrepancy.} A check's formal model $m$ representing an
          intended instance $o$, a statement $\varphi$, and a proof of
          $\base \proves m(\varphi)$, with an accepted fact that $\rho$ makes
          $\varphi$ false at $o$ ($\neg\rho_o(\varphi)$).
    \item \emph{Settlement.} For an open artifact, a proof of
          $\base \proves \neg\closed{\psi_0}$ with an accepted fact
          that no proof refutes the public claim, or of
          $\base \proves \closed{\psi_0}$ with an accepted fact
          that no proof establishes it.
  \end{enumerate}
\end{definition}

In a discrepancy, the accepted fact concerns $\varphi$ at an intended instance
$o$. Premise~(P3) below asserts that the check's model $m$ (or a reference
claim that disagrees with $\varphi$ at $m$) faithfully represents $o$,
whereas~(P2) connects the artifact's concept at $o$ to $\rho_o(\varphi)$.

\begin{proposition}[What a finding implies]\label{prop:finding}
  Given a finding, at least one premise below fails.
  \begin{enumerate}[label=(P\arabic*)]
    \item The prover is sound: $\base$ is consistent, and every checked
          proof is a valid proof of a true statement.
    \item The artifact's reading is faithful.
    \item The check's own reading is faithful: $m(\varphi)$ holds if and only if
          $\varphi$ holds of the artifact's concept at the intended instance $o$
          that the accepted fact concerns.
    \item The accepted fact is correct.
  \end{enumerate}
\end{proposition}

\noindent If all four held, the certificate (P1) and the two readings (P2,
P3) would make true the sentence that the accepted fact (P4) declares false.
Across the four finding forms, none of (P1)--(P4) is globally redundant. On a
discrepancy any one can fail alone, while reference-free findings drop~(P3).

By \autoref{prop:finding}, a finding states what it asks the reader to
trust, adding only (P3) and (P4) to what the authors already ask. Reference-free
checks (\autoref{sec:theory-trivial}) and settlements formalize no new object,
making (P3) vacuous and (P4) one sentence. Only references trust a second
transcription.

\paragraph{Settlements and open-problem status.}
For an open conjecture, premise~(P4) asserts that no valid proof refutes
(respectively establishes) the public claim. A problem's recorded open status is
only empirical evidence for that strong premise. A new
proof of $\neg\closed{\psi_0}$ or $\closed{\psi_0}$ in either direction can be a
genuine mathematical discovery (refuting~(P4) while (P1) and~(P2) hold) rather
than a misformalization (refuting~(P2) while~(P4) holds). Inspecting the witness
separates the two outcomes, as when $k = 0$ settles a statement whose source
meant $k > 0$. Under a disposition rule frozen before evaluation
(\autoref{tab:verdicts}, \autoref{sec:method-statement}), Refuto reports open
refutations automatically while routing proofs of $\closed{\psi_0}$ as review
leads, because open-conjecture files bundle provable helpers and disproved
\tn{answer(False)} variants (\autoref{sec:rq1}). We do not generalize this
empirical asymmetry to arbitrary open problems.

\begin{proposition}[Silence is not endorsement]\label{prop:silence}
  Let an artifact pass hypothesis-consistency and definition-triviality checks
  and define a predicate $P$ on $\mathbb{N}$ with witnesses $a, b$ satisfying
  $\base \proves P\,a$ and $\base \proves \neg P\,b$. For any finite set
  $N \subset \mathbb{N}$ of pointwise checks that agree with $P$, some
  unfaithful reading of $P$ passes them all.
\end{proposition}

\noindent A reading that flips $P$ at one unchecked input passes every such
check.

\begin{remark}[Checks that transcribe the concept]
  A check whose accepted fact concerns $P$ at infinitely many inputs, such as
  equivalence with a reference, rules out counterexamples at the artifact's
  definitions, yet shifts trust to~(P3) (\autoref{sec:bg-relative}).
\end{remark}

\subsection{Reference-free checks}\label{sec:theory-trivial}

Standalone conjecture libraries lack references, yet some misformalizations
surface from the Lean text alone together with one sentence about the claim. In
\autoref{fig:misformalized}, no $k$ satisfies \tn{hk} ($\TA \proves \bot$,
conflicting with the fact that intended assumptions are satisfiable), and
setting $n = d = 2$ falsifies $\gcd(n, d) = 1$ to prove
$\forall k\,l,\, \tn{Erdos672With}\,k\,l$ (conflicting with the open status of
the problem).

\begin{definition}[Trivial predicate, polarity]\label{def:polarity}
  Let $P$ be a new predicate of the artifact. It is \emph{trivially true} if
  $\base \proves \forall x,\, P\,x$ and \emph{trivially false} if
  $\base \proves \forall x,\, \neg P\,x$. The polarity of an occurrence of $P$
  in a statement $\varphi$ starts \emph{positive} at the root of $\varphi$.
  Passing through $\neg$ or the left of $\to$ flips it, whereas passing through
  $\land$, $\lor$, the right of $\to$, or the body of $\forall$ or $\exists$
  keeps it, provided the bound variable's type does not mention $P$. An
  occurrence inside another new definition takes its polarity after that
  definition is unfolded. Any other position (binder type, $\leftrightarrow$,
  or function argument) is \emph{mixed}.
\end{definition}

An unnegated atomic predicate as the conclusion of a theorem is positive, and
one as a top-level hypothesis is negative. We write $\varphi[Q]$ for
$\varphi$ with $Q$ in place of $P$ in \autoref{prop:monotone}.

\begin{proposition}[Monotonicity]\label{prop:monotone}
  Let $\base \proves \forall x,\, P\,x \to Q\,x$. If $P$ occurs only
  positively in $\varphi$, then $\base \proves \varphi[P] \to \varphi[Q]$. If
  $P$ occurs only negatively, then
  $\base \proves \varphi[Q] \to \varphi[P]$.
\end{proposition}

\begin{corollary}[Where a trivial predicate sits]\label{cor:trivial}
  Let $P^*$ be any predicate of the type of $P$.
  \begin{enumerate}
    \item If $P$ is trivially true and occurs only positively, or is
          trivially false and occurs only negatively, then
          $\base \proves \varphi[P^*] \to \varphi[P]$.
    \item If $P$ is trivially true and occurs only negatively, or is
          trivially false and occurs only positively, then
          $\base \proves \varphi[P] \to \varphi[P^*]$.
  \end{enumerate}
\end{corollary}

Without knowing the intended concept $P^*$, case~1 of \autoref{cor:trivial}
makes $\varphi[P]$ the weakest statement any concept could yield. It becomes a
degeneracy once an accepted fact states that $P^*$ fails at some intended input
(when $P$ is trivially true) or holds at some intended input (when $P$ is
trivially false). That fact is not automatic, because a universal $P$ may name a
valid theorem or have its domain enforced by argument types (just as
$\TA \proves \bot$ is no contradiction when the theorem concludes $\bot$).
Case~2 leaves $\varphi[P]$ at least as strong as $\varphi[P^*]$, so it cannot
weaken a proved guarantee, whereas mixed or dual-polarity occurrences imply
neither direction and flag review.

While \autoref{cor:trivial} tests whether $P$ sits at the weak end of
implication, the strong end tests $\varphi$ regardless of $P$'s body. Write
$\bot_P$ and $\top_P$ for the empty and universal predicates on $P$'s type.

\begin{corollary}[Replacement]\label{cor:replacement}
  Let $P$ occur only positively in $\varphi$ and $E = \bot_P$, or only
  negatively and $E = \top_P$. Then $\base \proves \varphi[E]$ if and only if
  $\base \proves \forall Q,\, \varphi[Q]$ (and hence $\base \proves \varphi[Q]$
  for every predicate $Q$ of the type of $P$).
\end{corollary}

When $\varphi[Q]$ holds for all $Q$, $P$ \emph{does not affect}
$\varphi$~\cite{kupferman2003vacuity} (contradiction is the case where $P$ is
the entire conclusion, whereas dual-polarity formulas such as $Q\,0 \to Q\,1$
hold at $\bot_P$ and $\top_P$ yet fail at $Q\,n := (n = 0)$). Unlike case~1 of
\autoref{cor:trivial}, which inspects $P$ alone, $\varphi[E]$ omits $P$ and
tests the surrounding hypotheses, conclusion, or domain. It becomes a finding
only with an accepted fact that the claim fails under the same replacement.

\subsection{Separation for proved statements}\label{sec:theory-proved}

\citet{pollack1998believe} separates two questions about a checked proof:
whether it proves a theorem, and which theorem it proves. The obvious way to
answer the second is to compare the statement with a reference that
transcribes the manuscript's claim. This comparison tests less than it seems.

We take a proved artifact and fold its variables and assumptions into the
statement, so that $\psi_0$ is closed, $\TA$ is $\base$, and
$\base \proves \psi_0$. In \autoref{fig:morphisms}, the fold merges $\TA$
into $\base$ and makes $m$ the identity. The reference $R_0$ is a closed
statement over the same definitions, transcribed from the manuscript.

\begin{proposition}[Equivalence collapses]\label{prop:collapse}
  If $\base \proves \psi_0$, then
  $\base \proves (\psi_0 \leftrightarrow R_0)$ if and only if
  $\base \proves R_0$, and
  $\base \proves \neg(\psi_0 \leftrightarrow R_0)$ if and only if
  $\base \proves \neg R_0$.
\end{proposition}

\begin{proof}
  Given $\psi_0$, the statements $\psi_0 \leftrightarrow R_0$ and $R_0$ imply
  each other, and so do their negations.
\end{proof}

At the artifact's definitions, proving equivalence merely re-proves $R_0$,
even if $\psi_0$ is vacuous (\autoref{prop:collapse}). For example, it cannot
distinguish a theorem about connected graphs from a true reference about all
graphs. Rerunning the original tactics on the reference can
raise false alarms even when the statements agree, because tactics depend on
binder order, implicit arguments, and local syntax. Instead, we vary the
interpretation of shared symbols while preserving the published theorem.
Let $(T, \psi, \iota)$ be a local theory (so $\iota \colon T \to \base$ models
$T$), and let $R$ be a statement of $T$ with $\iota(R) = R_0$.

\begin{definition}[Separation]\label{def:separation}
  A \emph{separation} of $\psi$ from $R$ over $T$ is a model
  $\kappa \colon T \to \base$ with $\base \proves \neg\kappa(R)$.
\end{definition}

\begin{proposition}[What a separation shows]\label{prop:separation}
  Let $\kappa$ separate $\psi$ from $R$ over $T$ with $\base$ consistent.
  \begin{enumerate}
    \item $\base \proves \kappa(\psi) \land \neg\kappa(R)$.
    \item $T \nproves R$ and $T \nproves \psi \to R$.
    \item If $\Delta$ is a set of statements of $T$ with
          $T \cup \Delta \proves R$, then some $\delta \in \Delta$ has
          $\base \nproves \kappa(\delta)$, and $T \nproves \delta$.
    \item A separation can coexist with $\base \proves R_0$, so it does not
          yield $\base \proves \neg R_0$.
  \end{enumerate}
\end{proposition}

We adapt Padoa's method for showing that axioms do not define a
symbol~\cite{beth1953padoa}. When $\base \proves R_0$, the models $\iota$
and $\kappa$ agree on every axiom of $T$ but disagree on $R$. Any proof of
$R_0$ must then use a fact outside $T$.

\paragraph{Certifying protection.}
For one abstract symbol $f$, we prove $\forall f,\ \Gamma(f)\to R(f)$
from the retained interface $\Gamma$ and exhibit the original definition
$D$ satisfying $\Gamma(D)$ to rule out vacuity. This \emph{protection
certificate} rules out every separation by instantiation
(\autoref{cor:model}). For integer scaling, removing either positive
cancellation or the symmetry $f(-p)=-f(p)$ admits a separation
(\autoref{sec:background}).

\paragraph{Where to test a proved statement.}
When two statements differ only in their guards, the guards tell us where to
test even if the property depends on a neighborhood. Write
$S_G(f):=\forall x,\ G(x)\to \Phi(x,f)$ for a guard $G$ on $X$ and a property
$\Phi$ of $f\colon X\to Y$ at $x$. Let $T$ have symbol $f$ and axiom
$\psi=S_A(f)$, where the original definition $D$ satisfies $S_A(D)$, and let
$R=S_B(f)$. We identify a guard with the set it admits. At $x$, call $y$ \emph{forbidden} if every $f$
that agrees with $D$ on $A$ and returns $y$ at $x$ fails $\Phi(x,f)$.

\begin{corollary}[Guarded separation]\label{cor:guarded}
  In classical logic, $\neg S_B(D)$ holds if and only if $\Phi(x,D)$ fails
  at some $x\in B\setminus A$. A forbidden $D(x)$ at such a point suffices.
  If agreement with $D$ on $A$ preserves $S_A$, a forbidden $y$ at any
  $x\in B\setminus A$ gives a separation keeping $D$ on $A$ and returning $y$
  elsewhere.
\end{corollary}

For pointwise $\Phi(x,f)=P(x,f(x))$, the construction is complete. A
separation exists if and only if $\neg P(x,y)$ for some $x\in B\setminus A$
and $y$. For smoothness, if $x_n\in A$ tends to $x\in B\setminus A$ and
$D(x_n)\to L$ in the reals, continuity forbids every $y\ne L$. In
\autoref{sec:background}, cancellation forbids the replacement scale $0$,
whereas continuity forbids the actual value of \tn{axialLag}.

\begin{proposition}[More axioms, fewer separations]\label{prop:axioms}
  Let $T'$ have the symbols of $T$ and at least its axioms, and let $\iota$
  also interpret $T'$ in $\base$. Then every separation over $T'$ is a
  separation over $T$. For symbols typed over $\base$, if the axioms of $T'$
  include the defining equation $s = \iota(s)$ of every symbol $s$, then a
  separation over $T'$ exists if and only if $\base \proves \neg R_0$.
\end{proposition}

We place $T'$ between $T$ and $\TA$ in \autoref{fig:morphisms}. The identity
on symbols is an interpretation $j \colon T \to T'$. Writing $\iota'$ for
$\iota$ read as an interpretation of $T'$ gives $\iota = \iota' \circ j$, and
a separation $\kappa'$ over $T'$ yields the separation $\kappa' \circ j$ over
$T$ (\autoref{prop:axioms}). The curated examples and lemmas that
\citet{commelin2024abstraction} propose as evidence for a definition are, in
our terms, such axioms.

\begin{figure}[t]
  \centering
  \input{listings/is-degenerate}
  \caption{Abridged separation witness from 2-degenerate graphs
    (\texttt{openai/\allowbreak ten-proofs}), matching kernel-checked declarations
    (\texttt{RefDegenerate} transcribes $r$-degeneracy over \texttt{Fin n};
    imports and the proof of \texttt{degenerate\_\allowbreak agrees} elided).
    We add \texttt{isDegenerate\_\allowbreak mono} as a proposed law.}\label{fig:is-degenerate}
  \Description{Lean 4 listing showing original definition IsDegenerate,
    abbreviation IsTwoDegenerate, guarded edit IsDegenerate_kappa overriding r
    equals 0 to True, reference agreement theorem degenerate_agrees, separation
    certificate separate_at_zero on completeGraph (Fin 2), and monotonicity
    lemma isDegenerate_mono.}
\end{figure}

Adding such axioms eliminates separations in a formalization of $r$-degenerate
graphs (\autoref{fig:is-degenerate}). A graph is $r$-degenerate if every
nonempty vertex subset contains a vertex with at most $r$ neighbors in that
subset. One guarded edit makes every graph $0$-degenerate, so the edited
predicate accepts the triangle at $r=0$ but rejects it at $r=1$. Monotonicity
in $r$ and acceptance of edgeless graphs exclude all four guarded edits that we
evaluate in \autoref{sec:rq2}.

\paragraph{Constructing a countermodel.}
To show that an interface still admits a separation, we must construct a model
that satisfies the retained axioms $\Gamma$ while rejecting a reference input
$x$. For hereditary interfaces, we can test a single candidate that separates
whenever any replacement can (\autoref{thm:hereditary}).

\begin{theorem}[One candidate for hereditary predicates]\label{thm:hereditary}
  Let $\preceq$ be a preorder (a reflexive, transitive relation) on inputs.
  Let $\Gamma(P)$ consist of heredity ($a\preceq b$ and $P(b)$ imply $P(a)$)
  and a condition $H(P)$ preserved by enlarging the set of inputs $P$ accepts.
  For a reference requiring $P(x)$, set $Q_x(y):=\neg(x\preceq y)$.
  Some model of $\Gamma$ rejects $x$ if and only if $H(Q_x)$ holds.
  In classical logic, every model accepts $x$ if and only if $\neg H(Q_x)$ holds.
\end{theorem}

Rejecting $x$ forces rejection of all $y$ above it, so $Q_x$ is the largest
hereditary predicate rejecting $x$. Failure to prove $H(Q_x)$ does not prove its negation.

\paragraph{One interface, two rules.}
To illustrate \autoref{thm:hereditary} at $r=2$, where constant overrides
cannot separate the triangle and we want to know which individual graphs the
main theorem pins down, we retain one published challenge at $r=2$ and add the
law that acceptance passes to induced subgraphs. We prove in Lean that the
original $r$-degeneracy predicate $D$ satisfies both premises
(\appref{sec:proofs-hereditary}).

When $H(P)$ requires $P$ to accept a witness satisfying $W$, the interface
forces $P(x)$ if and only if $x\preceq y$ for every such witness $y$
(\autoref{thm:hereditary}). Here the challenge requires $P(2,G)$ for a
bipartite witness $G$ with a vertex of degree at least three. Both the
three-leaf star $K_{1,3}$ and the triangle $K_3$ are $2$-degenerate, so the
reference requires $P$ to accept each at $r=2$. Because the three neighbors of
that vertex lie on the same side of the bipartition, the vertex and those
neighbors induce a star, forcing every model to accept $K_{1,3}$ at $r=2$. No
bipartite witness contains a triangle, so $Q_{(2,K_3)}$ separates $K_3$.

We turn \autoref{thm:hereditary} into a Lean procedure that classifies any
$2$-degenerate graph $F$ through $Q_{(2,F)}$ (\appref{sec:proofs-hereditary}).
It certifies separation for nonbipartite $F$ and protection for induced
subgraphs of the star. The four-cycle is bipartite but has too many edges to
embed in the star, so neither rule applies (\tn{unknown}).

\paragraph{Limits of observation-based mutations.}
This interface also shows why mutations that inspect only coarse summaries
of their input can miss valid separations (\autoref{cor:observation}).

\begin{corollary}[Limits of observation-based mutations]\label{cor:observation}
  Let $\alpha\colon X\to O$ record what a mutation observes. Suppose
  $\alpha(x)=\alpha(y)$, every model of an interface $\Gamma$ accepts $x$,
  and some model rejects $y$. Then no model of $\Gamma$ of the form
  $f\circ\alpha$ rejects $y$, for any predicate $f$ on $O$.
\end{corollary}

The star and triangle both yield $(r,D(r,G))=(2,\top)$, so no mutation
observing only $(r,D(r,G))$ separates the triangle. Adding vertex and edge
counts still cannot distinguish the star from a triangle with an
isolated vertex. Both yield $(2,\top,4,3)$, yet only the latter admits a
separation.

\paragraph{Dropping all axioms.}
The least theory $T_P$ has symbol $P$ and no axioms. Here $T_P \proves
\psi$ holds when $\base$ proves $\psi$ with $P$ universally quantified (or held
\tn{opaque} without body-dependent lemmas), and a single extremal replacement
suffices to establish this when $P$ has single polarity
(\autoref{cor:replacement}). When
$T_P \proves \psi$, $\psi$ leaves $P$ unconstrained (an open settlement in
$T_P$ ignores $P$'s meaning), whereas $\base \proves \neg\kappa(\psi)$ at a model $\kappa$ gives
$T_P \nproves \psi$ (\autoref{cor:refute}).

\paragraph{Models from edits.}
Mutation yields a local theory and model without proof analysis
(\autoref{prop:mutant}).

\begin{proposition}[A surviving edit is a model]\label{prop:mutant}
  Let $s$ be a definition of a Lean development with body $D$, and let $M$ be
  the modules from the one defining $s$ to the one proving $\psi$. Let $T$ have
  symbol $s$ of the same type and, as axioms, the statements $\gamma$ of all
  theorems of $M$ mentioning $s$ (directly or through helper definitions) that
  remain well-typed when $s$ is held abstract, with $\psi$ among them. Replace
  $D$ with $D'$ and recompile $M$. If each such theorem re-elaborates to
  $\gamma$ with $D'$ for $s$, every other definition reachable from those
  statements keeps its original elaborated body, and each proof checks over
  standard axioms, then $\kappa(s) = D'$ models $T$.
\end{proposition}

Re-elaboration excludes edits that alter body-dependent typeclass instances,
coercions, or \tn{decide} terms (if only $\psi$ preserves its statement at $D'$,
$\kappa$ models $T_{\{\psi\}}$). A surviving edit can suggest a gap in the
specification~\cite{celik2019mutation}. We test a particular property $R$
at that edit. If the edit models $T$ and refutes $R$, then $T \nproves R$
(\autoref{prop:separation}).

\begin{proposition}[Separation and faithfulness]\label{prop:unfaithful}
  Let $\rho$ be the artifact's reading of $T$, and suppose $m(R)$ says
  $\rho_m(\psi)$ for all models $m$. If $\kappa$ separates $\psi$ from $R$
  over $T$ under~(P1), $\rho$ is unfaithful over $T$.
\end{proposition}

The supposition about $R$ in \autoref{prop:unfaithful} strengthens~(P3) across
every model $m$ of $T$, requiring $R$ to state the public claim under every
interpretation preserving $T$. Under that hypothesis, $\kappa$ directly
exhibits a model where $\psi$ and its reading take opposite truth values.

\paragraph{What the certificates establish.}
\emph{Proved} and \emph{Separated} can hold together. The original scale
satisfies the reference, but its replacement violates it while preserving
positive cancellation (\autoref{sec:background}). We constructed the protection
certificates reported here in standalone Lean developments. For a proved
statement $\psi_0$, Refuto
runs three automated searches (\emph{Refute}, \emph{Prove}, and
\emph{Separate}), and we interpret their outcomes as follows:
\begin{enumerate*}[label=(\roman*)]
  \item \emph{Refuted} ($\base \proves \neg R_0$) shows that the transcribed
        claim fails at the artifact's definitions, without deciding whether the
        manuscript, the transcription, or a definition is at fault;
  \item \emph{Proved} ($\base \proves R_0$) rules out \emph{Refuted} at the
        artifact's definitions, without showing that $\psi_0$ and $R_0$ say the
        same thing (\autoref{prop:collapse});
  \item \emph{Separated} (a model $\kappa$ of $T$ with
        $\base \proves \neg\kappa(R)$) shows that $T \nproves R$, without
        showing that $R_0$ is false; and
  \item \emph{None} (no certificate) shows nothing and does not endorse the
        reading (\autoref{prop:silence}).
\end{enumerate*}
\emph{Refuted} yields a discrepancy finding whenever the corresponding
manuscript property is an accepted fact (\autoref{def:finding}), and
\emph{Separated} is a finding when $R$ transcribes $\psi$'s claim across models
(\autoref{prop:unfaithful}). When $R$ instead tests a definition claim,
\emph{Separated} certifies $T \nproves R$ and, with \emph{Proved},
underdetermination without refuting $\psi$'s reading.

\subsection{The three-step audit}\label{sec:theory-steps}

Refuto's three steps follow the three places where a reading can fail
(\autoref{tab:verdicts}, \autoref{fig:pipeline}). Step~1 asks whether the
hypotheses contradict one another or a predicate is trivial
(\autoref{sec:theory-trivial}), without relying on~(P3). Step~2 asks whether
a reference claim $C$ holds at the original definition, where a refutation is
a discrepancy. For proved statements, Step~3 asks what the retained theorems
guarantee about such a claim (\autoref{sec:theory-proved}). For open
statements, it seeks a proof or refutation of $\closed{\psi_0}$
(\autoref{prop:open}).

\begin{proposition}[Open refutation]\label{prop:open}
  For a finite-telescope artifact theory $\TA$ over a classical base logic
  $\base$ supporting witness choice, $\base \proves \neg\closed{\psi_0}$ if and
  only if $\TA$ has a model $m$ with $\base \proves \neg m(\psi_0)$.
\end{proposition}

\noindent Refuto derives goals in $\base$ or $\TA$ without inspecting
$\psi$'s proof. A finding refutes (P2) if we trust (P1), (P3), and (P4)
(\autoref{prop:finding}). Finding no certificate shows nothing
(\autoref{prop:silence}).

\paragraph{Lean formalization.}
We mechanize the abstract metatheory (not Lean's kernel or elaborator) across
four independent zero-import, \tn{sorry}-free Lean~4 fragments:
\begin{enumerate*}[label=(\arabic*)]
  \item \autoref{prop:preserve} and its corollaries via a deeply embedded
        propositional Hilbert calculus over $\base$;
  \item \autoref{prop:finding}, global premise irredundancy, and
        \autoref{prop:silence} in an abstract audit world parameterized by
        (P1)--(P4) and an opaque informal truth predicate;
  \item \autoref{prop:monotone} and its corollaries via first-order formula
        polarity; and
  \item \autoref{prop:collapse} through \autoref{prop:open} over shallow
        predicate models where $T \proves \varphi$ is modeled by semantic
        entailment across models of $\Gamma$ (taking stable re-elaboration as a
        hypothesis in \autoref{prop:mutant} and proving \autoref{prop:open} at
        the \tn{Prop} level via classical choice).
\end{enumerate*}
Host goal derivation, re-elaboration checks, and premise review sit outside
these abstract proofs (\autoref{tab:verdicts}, \autoref{sec:method}).

  \section{Auditing Lean formalizations with Refuto}\label{sec:method}

Refuto implements the audit of \autoref{sec:theory-steps} for compiled
Lean~4 projects: a host derives the obligations in \autoref{tab:verdicts} by
rule, an isolated prover searches, and a fresh kernel replays each proof
(\autoref{fig:pipeline}). In the pipeline evaluated here, Refuto automates
Steps~1--3 and mutation-based separation (\autoref{prop:mutant}); protection
certificates and \autoref{thm:hereditary}'s canonical candidates are checked in
standalone Lean proofs (separating interface authoring from certificate replay),
while \autoref{cor:observation} bounds Refuto's default parameter-override
mutator (\autoref{sec:method-statement}). Concretely, in the 2-degenerate graph
example (\autoref{fig:is-degenerate}), the abstract symbol $s$ is
\tn{IsDegenerate}, $D$ is its original body, $D'$ overrides $r=0$ to \tn{True},
the full 812-theorem build check encompasses the subset $\Gamma$ mentioning $s$
(\autoref{prop:mutant}), $R$ is \tn{degenerate\_agrees}, and $K_2$ at $r=0$
witnesses $\neg\kappa(R)$.

\begin{table}[t]
  \centering
  \scriptsize
  \renewcommand{\definitionautorefname}{Def.}%
  \renewcommand{\propositionautorefname}{Prop.}%
  \renewcommand{\corollaryautorefname}{Cor.}%
  \caption{Derived Lean obligations, audit premises, default dispositions, and
    human review boundaries across Steps~1--3 (\emph{no sol.} excludes the
    target solution module from the replay snapshot).}\label{tab:verdicts}
  \setlength{\tabcolsep}{2.8pt}%
\begin{tabularx}{\linewidth}{@{}l l l l >{\raggedright\arraybackslash}X@{}}
  \toprule
  Step \& check & Derived Lean goal (P1) & Theory \& premises & Default output & What human review checks \\
  \midrule
  1.\ \emph{Vacuous} & $\TA \proves \bot$ ($\text{concl.} \neq \bot$) & \autoref{def:finding}(1); (P4) & Auto finding & Intended assumptions are satisfiable (not a base-case lemma). \\
  \addlinespace[1.5pt]
  1.\ \emph{Always}/\emph{never} & $\forall x, P\,x$ / $\forall x, \neg P\,x$ & \autoref{cor:trivial}(1); (P4) & Auto (chain) / Lead & Chain flags syntactic collapse; agent, 0-ary, or mixed sites check~(P4). \\
  \addlinespace[1.5pt]
  1.\ \emph{Restates}/\emph{opaque} & $\gamma \equiv \psi_0$ / $\forall Q, \varphi[Q]$ & Taut.\ / \autoref{cor:replacement}; (P4) & Review lead & Confirm conclusion should not restate hypothesis $\gamma$, or claim depends on $D$. \\
  \addlinespace[1.5pt]
  2.\ Def.\ \emph{refute} & $C \to \bot$ (no sol.) & \autoref{def:finding}(3); (P3, P4) & Auto finding & Frozen $C$ states manuscript domain and value at the witness. \\
  \addlinespace[1.5pt]
  2.\ Def.\ \emph{prove} & $C$ (no sol.) & Remark after \autoref{prop:silence}; (P3) & Agreement & Rules out counterexamples on $C$'s domain; diagnoses reference ceiling. \\
  \addlinespace[1.5pt]
  3.\ Open \emph{refute} & $\closed{\psi_0} \to \bot$ & \autoref{def:finding}(4), \autoref{prop:open}; (P4) & Auto finding & Separate reading bug ($\neg$P2) from genuine disproof ($\neg$P4). \\
  \addlinespace[1.5pt]
  3.\ Open \emph{prove} & $\closed{\psi_0}$ (no target/\tn{sorry}) & \autoref{def:finding}(4); (P4) & Review lead & Separate flaw shortcut ($\neg$P2) from helper or true proof ($\neg$P4). \\
  \addlinespace[1.5pt]
  3.\ Proved \emph{refute}/\emph{prove} & $R_0 \to \bot$ / $R_0$ ($\psi_0 \to R_0$) & \autoref{prop:collapse}; (P3, P4) & Auto / Agree.\ / Cond. & \emph{Refute} flags conflict; $\base \proves R_0$ rules it out at $D$, while custom-axiom $\psi_0 \to R_0$ proves conditional entailment only. \\
  \addlinespace[1.5pt]
  3.\ Proved \emph{separate} & $\kappa(R) \to \bot$ & \autoref{prop:separation}, \autoref{prop:mutant}, \autoref{prop:unfaithful} & Auto: refuted at edit & Check $\kappa \models \Gamma$ to infer $T \nproves R$. A reading violation also requires cross-model~(P3). \\
  \bottomrule
\end{tabularx}

\end{table}

\begin{figure}[t]
  \centering
  \begin{tikzpicture}[fig]
  \node[trust, text width=2.45cm, minimum height=0.98cm, anchor=north west] (proj) at (0, -0.26)
    {\textbf{\figtrust{Lean project}}\\[1pt]
     {\scriptsize theorems $\psi_0$, defs}};

  \node[trust, fill=white, text width=3.85cm, minimum height=0.70cm, anchor=north west] (s1) at (3.60, -0.26)
    {\textbf{\figtrust{1. Hypotheses}}\\[1pt]
     {\scriptsize $\TA \proves \bot$, trivial $P$}};
  \node[trust, fill=white, text width=3.85cm, minimum height=0.70cm, anchor=north west] (s2) at ([yshift=-0.10cm]s1.south west)
    {\textbf{\figtrust{2. Definitions}}\\[1pt]
     {\scriptsize derive $\neg C$, $C$}};
  \node[trust, fill=white, text width=3.85cm, minimum height=0.70cm, anchor=north west, align=left] (s3) at ([yshift=-0.10cm]s2.south west)
    {\textbf{\figtrust{3. Statement}}\\[1pt]
     {\scriptsize $\neg\closed{\psi_0},\closed{\psi_0}$ / $\neg R_0, R_0, \neg\kappa(R)$}};

  \node[quiet, text width=2.45cm, minimum height=0.98cm, anchor=south west] (ref) at (0, 0 |- s3.south)
    {\textbf{Reference (P3)}\\[1pt]
     {\scriptsize optional $C, R_0$}};

  \begin{scope}[on background layer]
    \node[fit=(s1)(s2)(s3), draw=palPrimary!70, fill=palPrimary!8,
          rounded corners=3pt, inner sep=4pt] (derivbox) {};
  \end{scope}
  \node[lab, text=palPrimary, font=\sffamily\scriptsize\bfseries, anchor=south west]
    at ([yshift=1.5pt]derivbox.north west) {Deterministic host rules};

  \node[agent, fill=white, text width=2.95cm, minimum height=0.82cm, anchor=north west] (prover) at (9.15, -0.34)
    {\textbf{\figagent{Isolated prover}}\\[1pt]
     {\scriptsize agent or mechanical}};
  \node[note, fill=white, text width=2.95cm, minimum height=0.48cm, anchor=north west] (snap) at ([yshift=-0.62cm]prover.south west)
    {{\scriptsize\textbf{AST filter + worker}}};

  \begin{scope}[on background layer]
    \node[fit=(prover)(snap), draw=palSecondary!85, dashed, line width=0.8pt,
          fill=palSecondary!11, rounded corners=3pt, inner sep=4.5pt] (sandbox) {};
  \end{scope}
  \node[lab, text=palSecondaryText, font=\sffamily\scriptsize\bfseries, anchor=south west]
    at ([yshift=1.5pt]sandbox.north west) {Untrusted sandbox};
  \node[lab, anchor=north] at ([yshift=-1.5pt]sandbox.south)
    {no shell $\cdot$ no files $\cdot$ fixed goal};

  \draw[flow, draw=palSecondaryText] ([xshift=-0.52cm]prover.south)
    -- node[left, lab, text=palSecondaryText] {tactic} ([xshift=-0.52cm]snap.north);
  \draw[flow, draw=palMuted!80, dashed] ([xshift=0.52cm]snap.north)
    -- node[right, lab] {errors} ([xshift=0.52cm]prover.south);

  \node[okbox, text width=2.75cm, minimum height=0.72cm, anchor=north west] (gate) at (13.65, -0.26)
    {\textbf{\figpos{Kernel replay}}\\[1pt]
     {\scriptsize fresh 3-axiom check}};
  \node[okbox, fill=palPositive!18, text width=2.75cm, minimum height=0.46cm, anchor=north west] (outok) at ([yshift=-0.30cm]gate.south west)
    {{\scriptsize\textbf{\figpos{Certified finding}}}};
  \node[trust, fill=palPrimary!10, text width=2.75cm, minimum height=0.46cm, anchor=north west] (outlead) at ([yshift=-0.10cm]outok.south west)
    {{\scriptsize\textbf{\figtrust{Agreement / lead}}}};
  \node[note, text width=2.75cm, minimum height=0.46cm, anchor=north west] (outno) at ([yshift=-0.10cm]outlead.south west)
    {{\scriptsize\textbf{No finding} {\color{palMuted}(silent)}}};
  \node[lab, text=palPositiveDark, font=\sffamily\scriptsize\bfseries, anchor=south west]
    at ([yshift=2pt]gate.north west) {Trusted kernel gate};

  \draw[flow, draw=palPrimary] (proj.east) -- (proj.east -| derivbox.west);
  \draw[flow, draw=palMuted!85, dashed] ([yshift=0.18cm]ref.east) -| ([xshift=-0.28cm]s2.west) -- (s2.west);
  \draw[flow, draw=palMuted!85, dashed] (s3.west -| ref.east) -- (s3.west);

  \draw[flow, draw=palPrimary] ([yshift=0.38cm]sandbox.west -| derivbox.east)
    -- node[above, lab, align=center, text=palPrimary] {fixed\\[-1pt]goal} ([yshift=0.38cm]sandbox.west);
  \draw[flow, draw=palPositiveDark] ([yshift=0.46cm]sandbox.east)
    -- node[above, lab, text=palPositiveDark] {proof} ([yshift=0.46cm]sandbox.east -| gate.west);

  \draw[flow, draw=palPositiveDark] (gate.south) -- (outok.north);
  \draw[flow, draw=palPrimary] ([yshift=-0.08cm]gate.east) -- ++(0.20cm, 0) |- (outlead.east);
  \draw[flow, draw=palMuted] ([yshift=-0.22cm]gate.east) -- ++(0.36cm, 0) |- (outno.east);
\end{tikzpicture}
  \caption{Refuto's audit pipeline. Solid arrows show trusted host and replay
    dataflow (alongside the hashed project build and axiom check;
    \autoref{sec:method-check}). Dashed arrows show optional reference inputs
    under~(P3) and in-sandbox compiler diagnostics.}\label{fig:pipeline}
  \Description{Left to right flow: a compiled Lean project and optional
    manuscript reference feed deterministic host derivation across Steps 1, 2,
    and 3; derived obligations enter an isolated proof-search sandbox with no
    shell or file access; candidate tactics pass an AST filter and fresh Lean
    kernel replay to emit certified findings or no finding.}
\end{figure}
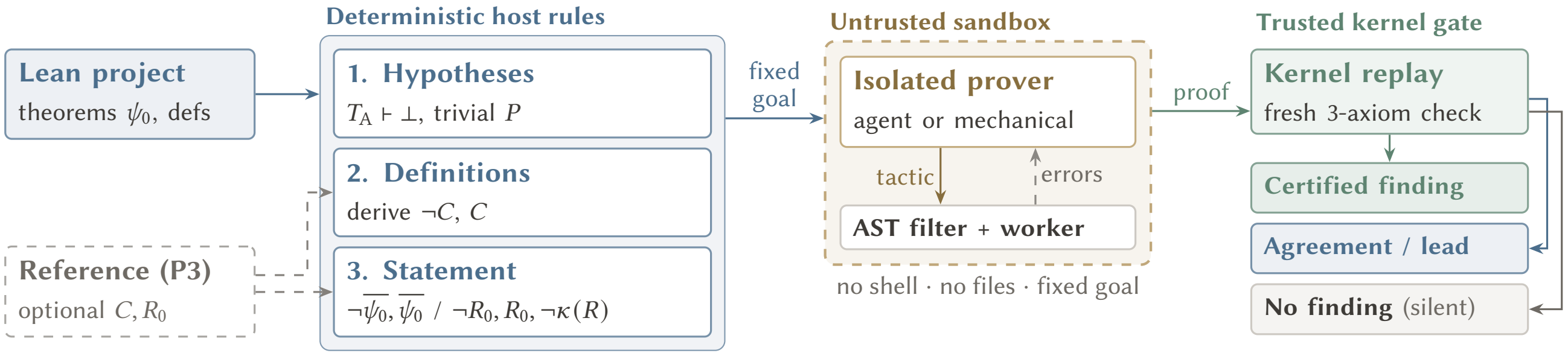

\subsection{Inputs and reference modes}\label{sec:method-subjects}

Refuto asks Lean which axioms each proof uses. It marks a theorem
\emph{proved} if its proof uses only \tn{propext}, \tn{Quot.sound}, and
\tn{Classical.choice}. A proof that uses \tn{sorry}, a custom axiom, or
\tn{native\_decide} leaves the theorem \emph{open}. Refuto audits only
its statement and skips types containing \tn{sorryAx}, such as an unknown
\tn{answer(sorry)} in \texttt{formal-conjectures}. For custom axioms
without \tn{sorryAx}, Step~1 records the axioms. Steps~2 and~3 test
$C$ and $\psi_0 \to R_0$ using only the elaborated definitions and statement,
so the certificate does not depend on those axioms.

A \emph{reference} is a Lean file of \tn{sorry}-stubbed manuscript claims.
Step~2 tests definitional equivalences and concrete values ($C$). Step~3
tests whole statements or individual conjuncts ($R_0$). Without a reference,
Refuto runs Step~1 and open-statement Step~3.

We use two protocols for writing references. Both are \emph{body-blind}: the
transcriber never sees project definition bodies or proofs, which keeps the
reference independent of the formalization~\cite{demillo1979social}.
In \emph{signature-guided} mode, used on Errata, the transcriber sees
declaration types and uses project names directly.
In \emph{target-blind} mode, the transcriber first writes claims from the
manuscript and Mathlib alone or reuses an independent formalization.
An adapter then binds project names. This order keeps a narrowed target
signature from shaping the initial claim.

\subsection{Step~1: hypotheses and trivial predicates}\label{sec:method-hypotheses}

Step~1 extracts propositional binders from each theorem's elaborated type as
hypotheses (retaining type-class instances such as \tn{[NeZero N]} as data),
unfolds project definitions down to trusted Lean and Mathlib roots to collect
reachable new predicates, and computes occurrence polarities conservatively
(\autoref{def:polarity}). Step~1 falls back to \emph{mixed} for dependent
binder domains ($(x : \alpha) \to \beta(x)$ where $\beta$ mentions $x$),
\tn{let} types and values, projections, and arguments to $\leftrightarrow$, $=$,
unapplied higher-order predicates, or non-unfoldable constants (\tn{inductive},
\tn{opaque}, \tn{axiom}, and Mathlib definitions). From this analysis, Refuto
derives five obligations (\autoref{tab:verdicts}, \autoref{sec:theory-trivial}):
\begin{itemize}[nosep,leftmargin=*]
  \item \emph{Vacuous:} when the unfolded conclusion is not $\bot$, test whether
        the hypotheses entail $\bot$.
  \item \emph{Always} and \emph{never:} test whether a reachable predicate $P$
        always or never holds. Only when every occurrence sits in a
        polarity-weakening position (case~1 of \autoref{cor:trivial}) on a
        parameterized predicate does Refuto's shallow tactic chain report
        degeneracy automatically. Agent proofs, zero-arity propositions, and
        dual-polarity or \emph{mixed} sites route to human review
        (never auto-marked benign or defective), whereas
        polarity-strengthening sites (case~2) are benign.
  \item \emph{Restates:} as a syntactic tautology check, test whether an
        unfolded hypothesis $\gamma$ coincides with the conclusion $\psi_0$.
  \item \emph{Opaque:} for each project definition $D$ reached only through
        unfoldable definitions, test $\forall Q,\, \varphi[Q]$ (the
        axiom-free theory $T_P \proves \psi$ of \autoref{sec:theory-proved}
        with $P = D$, which reduces to \autoref{cor:replacement} at single
        polarity), leaving the companion refutation test on open settlements
        to future work.
\end{itemize}

Refuto strips source comments and dispatches to the proving agent only
obligations that can yield a finding. Fixed tactics decide \emph{restates} and
\emph{opaque} directly, preventing an agent from proving \emph{restates} from
scratch and keeping \emph{opaque} as a lightweight review cue. Refuto likewise
never asks an agent whether a proper subset of hypotheses suffices.

\subsection{Step~2: definitions against a reference}\label{sec:method-definitions}

For each reference claim $C$ about a project definition, Step~2 first derives
$C \to \bot$ to search for a discrepancy (\autoref{def:finding}(3)), where~(P3)
asserts that $C$ faithfully transcribes the manuscript property at the intended
instance and~(P4) asserts that the manuscript property holds. If that
refutation search finds no
certificate, Step~2 derives $C$ itself as a companion \tn{prove} goal to
certify agreement on $C$'s domain. If both $C \to \bot$ and $C$ pass replay,
Lean is unsound or the goals resolved distinct declarations, so Refuto halts.

\subsection{Step~3: open and proved statements}\label{sec:method-statement}

\paragraph{Open statements.}
Under a disposition rule frozen before evaluation (\autoref{tab:verdicts}),
Refuto reports
a replayed proof of $\closed{\psi_0} \to \bot$ automatically. Otherwise,
it tries to prove $\closed{\psi_0}$ without citing the target or any
\tn{sorry}-dependent declaration. It routes proofs to review because a
proof may settle the problem, prove a helper, or confirm an
\tn{answer(False)} variant (\autoref{sec:theory-findings}).

\paragraph{Proved statements.}
Whole-statement claims take the form $\psi_0 \leftrightarrow R_0$, while
definition claims $C$ over mutated symbols feed Step~3 separation directly (as
with \tn{degenerate\_agrees} in \autoref{fig:is-degenerate}). Because direct
equivalence collapses (\autoref{prop:collapse}), Refuto tests three directions
(\autoref{sec:theory-proved}):
\begin{itemize}[nosep,leftmargin=*]
  \item \emph{Refute:} derive $R_0 \to \bot$ in a snapshot that excludes
        the published solution module.
  \item \emph{Prove:} derive $R_0$ in a snapshot with the three-axiom published
        proof (recording whether the proof term cites $\psi_0$), or
        $\psi_0 \to R_0$ without the proof under custom axioms
        (\autoref{sec:method-subjects}).
  \item \emph{Separate:} freeze the elaborated reference as a kernel expression
        to avoid resynthesizing typeclass instances and coercions. Refuto edits
        one definition $s$ and recompiles the modules up to $\psi_0$. Every
        theorem must still compile over the three standard axioms. Refuto
        compares non-internal theorem types across builds, matching constants
        by name and universe parameters by position while ignoring metadata
        and binder names. To obtain a model of $T$ (\autoref{prop:mutant}),
        we must also check that the definitions these types use change only
        through $s$. For each survivor, Refuto tries to prove
        $\kappa(R) \to \bot$ (\autoref{fig:is-degenerate}). It requires an
        unrefuted original control and pairs the separation with \emph{Prove}
        when $\base \proves R_0$.
\end{itemize}

\paragraph{Generating proof-preserving edits.}
Users can supply an edit catalog. Because unguarded edits often
break proof scripts, the default generator overrides a predicate only at
one value of an explicit parameter $p : \mathbb{N}$, trying both $\top$
and $\bot$. It tries at most two values, preferring reference numerals
and otherwise sampling $0$--$3$ outside the literals in $\psi_0$.
For graph degeneracy, these edits see only $(r,D(r,G))$, so none separates
$K_3$ under the challenge and heredity law of \autoref{sec:theory-proved}
(\autoref{cor:observation}).

\subsection{Isolated proof-search sessions}\label{sec:method-agents}

Refuto dispatches each goal to an isolated proving session (Codex, Claude Code,
or an open-weight model; \autoref{fig:pipeline}) under submission and time caps,
exposing only the unfolded elaborated goal and referenced definition bodies with
comments, docstrings, theorems, and proofs stripped. The session has no shell,
filesystem, or user configuration. Refutation exposes \tn{list\_objects} (small
typed candidate enumeration) and \tn{submit\_refutation}, while positive goals
expose \tn{submit\_proof}, returning Lean diagnostics until an accepted tactic
block ends the session.

\subsection{Hostile-input filtering and fresh kernel replay}\label{sec:method-check}

Refuto treats every agent submission as untrusted input. Before invoking Lean,
it parses the submitted tactic block against a syntactic allowlist that rejects
top-level commands, custom metaprograms, \tn{sorry}, and \tn{native\_decide}. An
isolated worker elaborates the candidate proof inside a content-addressed,
read-only \tn{.olean} closure snapshot containing only permitted module imports
(verifying toolchain and file hashes while excluding any forbidden solution
module) and serializes only the closed kernel proof expression DAG, rejecting
free or metavariables.

To prevent goal substitution, a fresh offline Lean process reconstructs the
goal from host parameters. An agent cannot substitute a conditional
equivalence for $C \to \bot$ (\autoref{sec:rq4},
\autoref{fig:mismatched-goal} in \appref{sec:appendix-errata}).
A SHA-256 job key binds the snapshot hashes, imports, goal expression, and
permitted axioms. Lean sets \tn{debug.skipKernelTC = false}, checks the
proof term against the reconstructed goal via \tn{addDeclCore}, and uses
\tn{collectAxioms} to exclude transitive dependencies beyond \tn{propext},
\tn{Quot.sound}, and \tn{Classical.choice}.

We trust the project build (we hash the \tn{.olean} closure without an
external checker), the kernel, the axiom check, and the host rules.
A faulty agent, prompt, or worker can miss a defect but cannot forge a
three-axiom proof of the host goal.

Refuto logs every derived goal, skip reason, and premises~(P1), (P3), and~(P4)
per finding. Model prose never affects verdicts, and unproved goals report ``no
finding'' (\autoref{prop:silence}).

\subsection{Mechanical search baseline}\label{sec:method-baseline}

To isolate what agent reasoning adds beyond automated testing, Refuto includes a
model-free \emph{mechanical search} baseline (\appref{sec:appendix-mechanical}).
On refutation goals, it runs exhaustive small-size enumeration and random
type-directed sampling with a fixed tactic chain (running the chain directly on
Step~1 and Step~3 \tn{prove} goals), gated by the same fresh-kernel replay.

  \section{Benchmarks}\label{sec:dataset}

We built two public benchmarks that pair known defects with controls.
Open conjecture libraries record real fixes but lack manuscript references.
From these fixes we built \emph{Corrigenda}, comprising 220 pull requests with 144
scored semantic defects (\autoref{tab:corrigenda}). Research developments
have manuscripts but lack defect catalogs. For \emph{Errata}, we planted
100 definition edits across ten developments and supplied body-blind
references and unedited controls (\autoref{tab:errata}).

\subsection{Corrigenda: real conjecture misformalizations}\label{sec:dataset-corrigenda}

Following Defects4J~\cite{just2014defects4j}, we mined
\texttt{formal-conjectures}~\cite{firsching2026formal}, a Lean~4 library of
open problems (\autoref{def:artifact}) whose maintainers tag statement-fix pull
requests as \texttt{misformalization} (\autoref{fig:misformalized}). Of all
516 tagged pull requests merged between May 2025 and November 2026, we reserved
the 145 merged from January to August 2026 for tool development. From the
remaining 371, we selected 220 items by metadata alone under four
leakage-prevention rules (\appref{sec:appendix-corrigenda-build}):
\begin{enumerate*}[label=(\arabic*)]
  \item the pull request edits one existing Lean file,
  \item we never inspected its description during tool design,
  \item it is the earliest fix to that file within its split, and
  \item no development pull request touches its file.
\end{enumerate*}

\begin{table}[t]
  \begin{minipage}[t]{0.5\linewidth}
    \centering
    \caption{Corrigenda (conjecture fixes).}\label{tab:corrigenda}
    {\footnotesize\setlength{\tabcolsep}{2.2pt}%
\begin{tabular*}{\linewidth}{@{\extracolsep{\fill}}lrrr@{}}
  \toprule
  Error category & Pre-'26 & '26 main & Total \\
  \midrule
  False statement & 20 & 30 & 50 \\
  Trivial statement & 6 & 11 & 17 \\
  Wrong definition & 1 & 12 & 13 \\
  Too weak & 1 & 18 & 19 \\
  Too strong & 0 & 18 & 18 \\
  Unknown status & 0 & 6 & 6 \\
  Multi-category & 4 & 17 & 21 \\
  \cmidrule(lr){1-4}
  \emph{Scored items} & \emph{32} & \emph{112} & \emph{144} \\
  Excluded (\tn{sorry}/rewrite) & 18 & 58 & 76 \\
  \textbf{Total PR items} & \textbf{50} & \textbf{170} & \textbf{220} \\
  \bottomrule
\end{tabular*}}

  \end{minipage}\hfill
  \begin{minipage}[t]{0.46\linewidth}
    \centering
    \caption{Errata (planted edits and controls).}\label{tab:errata}
    {\footnotesize\setlength{\tabcolsep}{2.2pt}%
\begin{tabular*}{\linewidth}{@{\extracolsep{\fill}}lrrr@{}}
  \toprule
  Edit category & Calib. & Eval. & Total \\
  \midrule
  Instance-falsifying & 12 & 51 & 63 \\
  Theorem-equivalent & 0 & 13 & 13 \\
  Non-equiv.\ range-pres. & 0 & 5 & 5 \\
  Unclassified (generated) & 19 & 0 & 19 \\
  \cmidrule(lr){1-4}
  \textbf{Planted edits} & \textbf{31} & \textbf{69} & \textbf{100} \\
  Unedited controls & 2 & 8 & 10 \\
  \bottomrule
\end{tabular*}}

  \end{minipage}
\end{table}
These items span 50 \emph{early} items merged before 2026 under manual review
and 170 \emph{main} items merged from September 2026 onward during AI-assisted
sweeps with automated prover screening~\cite{firsching2026formal}
(\autoref{tab:corrigenda}). Unlike Magma~\cite{hazimeh2020magma}, every item is
pinned at its original commit and toolchain offline.

\paragraph{Taxonomy and label validation.}
Before opening any certificate, Codex (\tn{gpt-6.2-sol}) labeled every item in
an isolated sandbox from its diff, review thread, and pinned checkouts into six
categories aligned with \autoref{sec:theory} (\autoref{tab:corrigenda}):
\emph{false}, \emph{trivial} (contradictory hypotheses or degenerate witnesses
such as~$0$), \emph{wrong definition}, \emph{too weak}, \emph{too strong}, and
\emph{unknown}, with multi-category fixes marked \emph{multi-category}.
Mechanical declaration and \tn{sorryAx} checks exclude 65 \tn{sorry}-placeholder
items and diff review excludes 11 meaning-preserving rewrites, leaving 144
scored items.

Two independent blind model judges (\texttt{gpt-6.2-\allowbreak astra} and Gemini~4 Carbon)
yielded a three-judge majority across all 144 scored items (Fleiss's
$\kappa = 0.85$). Manual adjudication of all 26 disagreements updated four
categories without changing the 144-item scored set or the 74 detected items
(\autoref{sec:rq1}). A 42-item blind relabel by
Claude Opus~5.5 agreed on 41 of 42 inclusion decisions and 31 of 42 categories
(\qty{73.8}{\percent}), with zero inclusion changes after adjudication. Because
Codex wrote the initial
labels and is an evaluated prover, we report Codex and Claude Code separately
(\autoref{sec:evaluation}).

\paragraph{Detection criterion and release.}
Auditors inspect whole files without knowing which declaration the pull request
fixed, covering 218 theorem-bearing files scored on 144 items. Fixed files provide
post-fix controls in \autoref{sec:rq3}. Under a rule frozen before evaluation, a replayed
certificate counts as a detection only if it exploits the labeled flaw and fails
replay on the contributor-corrected file. Incomplete upstream fixes and
certificates on unrelated declarations are tallied separately, and open proofs
count only when scoring confirms reliance on the labeled flaw.

\subsection{Errata: planted research-definition edits}\label{sec:dataset-errata}

We drew Errata's ten developments (\autoref{tab:errata},
\appref{sec:appendix-errata-build}) from
\texttt{openai/\allowbreak ten-\allowbreak proofs} \cite{openai2026tenproofs},
\texttt{openai/\allowbreak math} \cite{openai2026math}, and
\texttt{anthropics/\allowbreak formal-\allowbreak math} \cite{anthropic2026formalmath}.
We reserved two finite-graph developments to tune mechanical search and pilot
the direct-agent harness. This \emph{calibration split} has 12
instance-falsifying edits, 19 unclassified generated edits, and 2 controls.

We held out eight developments for the \emph{evaluation split}. Each of
69 hand-written edits changes one definition and compiles. We flipped
quantifiers or comparisons, dropped fields or premises, shifted bounds,
or swapped operators. The eight unedited modules serve as controls.
Before the audit, we judged each edit by hand against named \emph{instances},
small concrete statements about the manuscript's definitions and claims that
hold at the original definition. We judged 51 edits
\emph{instance-falsifying}, meaning that at least one instance becomes false
at the edited definition, and 18 \emph{range-preserving}, meaning that we
knew no instance that becomes false. Of the 18, 13 are
\emph{theorem-equivalent}: they preserve the meaning of the main theorem,
as a syntactic rewrite or a relaxation confined to a helper definition. The
other 5 are non-equivalent but agree with the original on every instance we
know, for example because they differ only if an open conjecture about the
zeros of $\zeta(s)$ fails (blind confirmation in
\appref{sec:appendix-errata-validation}). We mechanically verified 48 of
the 51 instance-falsifying judgments in a private Lean file. The other three
lie in the $\zeta(s)$-zeros development and depend on nontrivial zeros absent
from Mathlib.
Because 68 edits break the published proof, Errata measures Step~2 recall.
Only one equivalent Ramsey edit and the controls enter Step~3.

Separately, a headless Claude Code session in an offline sandbox wrote
signature-guided, body-blind evaluation references by transcribing
small-instance values and definitional equivalences from each manuscript into 56
\tn{sorry}-stubbed claims (464 edit-claim and 56 control-claim instances across
the 77 modules). With shell, general files, and lemma or solution modules
disabled, the writer saw only the manuscript, Mathlib, and target signatures,
typechecked its file in Lean, and froze the compiling claims without human
filtering. Freezing prose-only claims before search stops the prover from
tailoring edge cases to definition bodies (\autoref{sec:rq4}), bounding recall
to edits falsifying a claim. Step~2 detects an edit upon replaying $C \to \bot$ (\autoref{sec:method-check}),
and controls test false alarms.

  \section{Evaluation}\label{sec:evaluation}

We ask four questions:
\begin{enumerate}[label=\textbf{RQ\arabic*.},nosep,leftmargin=*]
  \item How many real and planted misformalizations does Refuto detect
        (\autoref{sec:rq1})?
  \item Which errors does Refuto catch without a reference, and what do
        references and separation add (\autoref{sec:rq2})?
  \item Does Refuto raise false alarms on valid formalizations, and what does
        it find in external developments (\autoref{sec:rq3})?
  \item What do agent search, fixed goals, and isolation contribute, and at
        what cost (\autoref{sec:rq4})?
\end{enumerate}

\subsection{Experimental setup}\label{sec:evaluation-setup}

\paragraph{Corpora.}
Alongside Corrigenda (\autoref{tab:corrigenda}) and Errata
(\autoref{tab:errata}), we evaluate on three external sources. First, we audit the earlier Lean~4 port of
ProofNet~\cite{xin2025deepseek} (134 compiling entries distinct from
ProofNet\#~\cite{poiroux2025reliable}), using ProofNet-Verified
labels~\cite{min2026ground} after dropping 2 unlabeled and 2
textbook-discrepancy items (60 false statements and 70 provable controls).
Second, we audit six developments from HumanLean, which catalogs
manuscript-formalization differences~\cite{mao2026humanlean}: its
\texttt{unit-distance} scaffold, three
Erd\H{o}s~\#90
repositories~\cite{plby2026erdos90,logicalintelligence2026erdos,fbundle2026erdos90},
Prop.~4.2 of \texttt{NavierStokes\allowbreak AndEuler}~\cite{openai2026navier}, and nine
\texttt{AxiomMath/\allowbreak Stacks}~\cite{axiommath2026stacks} tags. Third, we
audit \texttt{open-goat/\allowbreak pequalnp-proofs}~\cite{opengoat2026pequalnp}.

\paragraph{Agents, baselines, and verification.}
We run Refuto with two isolated agents, Codex (GPT-6.2-Sol) and Claude Code
(Claude Opus~5.5), on identical derived goals across Corrigenda and Errata's
evaluation split, pair Codex with open-weight Kimi~K3 on ProofNet, and use Codex
on external audits and ablations. Per-goal limits are 20 submissions and
\qty{900}{\second} on Corrigenda and Errata (three Errata runs per agent), 30
submissions and \qty{300}{\second} on ProofNet, and initially 25 submissions
and \qty{1800}{\second} on HumanLean (\autoref{sec:rq3}). Every scored finding and main-body
certificate passes fresh three-axiom replay.
We compare against three baselines on the same corpora:
\begin{enumerate*}[label=(\roman*)]
  \item \emph{mechanical search}, a model-free enumerator gated by the same
        replay (budgets and tuning in \appref{sec:appendix-mech-budgets});
  \item \emph{Direct Codex}, a headless Codex CLI session per Errata module
        with shell, file, and offline Lean access that reads a neutral
        specification summary (built from each task's manuscript source and
        reading fields) alongside the proof-stripped project and writes its own
        violation theorems; and
  \item \emph{Unorchestrated Codex}, the same session given Refuto's 56 frozen
        claims but no locked goal headers, per-claim isolation, or companion
        \tn{prove} (three runs).
\end{enumerate*}
Both Codex arms get \qty{1800}{\second} per module.

\subsection{RQ1: detecting real and planted misformalizations}\label{sec:rq1}

\begin{wraptable}{R}{0.50\linewidth}
  \centering
  \caption{Detections by agent, union, and mechanical search (Mech.).
    Corrigenda (Corr.) includes confirmed leads; `--' indicates Claude Code was
    not run on ProofNet (paired instead with Kimi~K3). Errata pools three runs
    per agent (inst.-fals.: instance-falsifying). FA: automatic false alarms on
    controls (\autoref{sec:rq3}).}\label{tab:results}
  {\footnotesize\setlength{\tabcolsep}{2.8pt}%
\begin{tabular*}{\linewidth}{@{\extracolsep{\fill}}lrrrrrr@{}}
  \toprule
  Benchmark & $N$ & Codex & Claude & Union & Mech. & FA \\
  \midrule
  Corr.\ early & 32 & 28 & 29 & 29 & 2 & 0 \\
  Corr.\ main & 112 & 37 & 36 & 45 & 0 & 0 \\
  \cmidrule(lr){1-7}
  \emph{Corr.\ total} & \emph{144} & \emph{65} & \emph{65} & \textbf{74} & \emph{2} & \emph{0} \\
  \quad auto.\ only & 144 & 44 & 46 & 50 & 2 & 0 \\
  \midrule
  ProofNet & 60 & 60 & -- & -- & 22 & 0 \\
  Errata & 69 & 39 & 39 & 39 & 0 & 0 \\
  \quad inst.-fals. & 51 & 37 & 37 & \textbf{37} & 0 & -- \\
  \bottomrule
\end{tabular*}}

\end{wraptable}
Refuto detects about half of the real misformalizations without a reference
and nearly three quarters of the instance-falsifying edits with one
(\autoref{tab:results}). Codex and Claude Code each detect 65 of 144
Corrigenda items, and each catches 9 the other misses
(\autoref{fig:rq4-ablation} in \appref{sec:appendix-corrigenda}). Together
they detect 74, 50 automatically and 24 as confirmed leads. Codex refutes all
60 false ProofNet statements.

With body-blind references, both agents detect the identical 39 of 69 Errata
edits (37 of 51 instance-falsifying, plus 2 relaxing $<$ to $\le$ in
\tn{GoodOn} while preserving the final theorem; \appref{sec:appendix-errata}).
Mechanical search detects 2 Corrigenda items, 22 ProofNet statements, and no
Errata edit. Pairing Codex and Claude Code yields a \qty{13.8}{\percent}
relative lift in Corrigenda recall (65 to 74 of 144) with zero automatic false
alarms on controls (17 of 18 unique hits lie in \emph{main}), showing that
open-conjecture Step~3 remains search-limited. On Errata, by contrast, both
agents detected the same 39 edits. Outside $\zeta(s)$, companion proofs
established all 312 of 312 remaining edit-claim pairs across the other seven
developments (Codex run~1 and Claude Code run~3), certifying that stronger
search alone could not raise recall under those references; on $\zeta(s)$,
however, a module-level agent found additional counterexamples under the same
references (\autoref{sec:rq2}, \autoref{sec:rq4},
\appref{sec:appendix-corrigenda}).

\emph{Under the same derived goals and replay gate, recall depends on which
witnesses a method proposes.} Refuting a statement means exhibiting a model of
the artifact theory in which it fails (\autoref{prop:open}), and these models
are structured objects. Mechanical search enumerates small values of free
parameters, but 43 of Errata's 56 frozen claims lack a leading parameter to
sample, and \num{81114} mechanical checks (nearly all on the other 13) find
nothing.
For instance, relaxing a sum gate's index bound in
$\mathrm{VP} \ne \mathrm{VNP}$'s \tn{Computes} from $j < k$ to $j \le k$ lets a
gate refer to itself, and Codex refutes the claim that a sum needs three gates
by building the two-gate circuit $[0, x + y]$ (\autoref{fig:case-studies}(b)). Search with an open-weight model
also outruns enumeration. Kimi~K3 refutes 34 of the 60 false ProofNet
statements, against 22 for mechanical search and 4 for
\citet{ammanamanchi2026faults}.

\begin{figure}[t]
  \centering
  \input{listings/case-studies}
  \caption{Two exposed flaws: (a)~Erd\H{o}s problem~429 in
    \texttt{formal-conjectures} (PR~\#5785 fix shown), and (b)~a planted edit in
    $\mathrm{VP} \ne \mathrm{VNP}$ with Step~2 refutation (binders and
    $k \in \{0, 1\}$ split elided; $X_0, X_1$ written \texttt{x},
    \texttt{y}).}\label{fig:case-studies}
  \Description{Two Lean 4 listings. Listing (a) shows theorem erdos_429 where
    quantifying n over Nat was patched to Int with Int.toNat.Prime while
    Set.Icc 1 N still ignores 0 in A. Listing (b) shows definition Computes with
    planted edit j <= k and theorem refute_sum_needs_three_gates constructing
    the 2-gate circuit [0, x + y].}
\end{figure}

\emph{Across both agents, all 112 refutations of open statements exposed a
misformalization. Of 203 proofs of open statements, 60 (\qty{29.6}{\percent})
exploited the labeled flaw.} Among unique items, open proofs supply 23 of the
24 confirmed review leads, and Step~1's \emph{never}-predicate check supplies
the other. The
remaining 143 proofs closed unaffected \tn{sorry} theorems or exposed a
different flaw.

Erd\H{o}s problem~429 shows how two agents find distinct flaws in the same
open statement and why failed replay alone cannot replace flaw-reliance review
(\autoref{fig:case-studies}(a)). The contributor fix allowed integer shifts,
and neither original proof term replayed on the fixed file. Codex's argument covered only natural numbers, leaving $n=-1$ open. Claude
Code's witness already included $0$ in $A$ without affecting the density bound
because \tn{A $\cap$ Set.Icc 1 N} ignores $0$. For any negative shift $n$,
\tn{(n + 0).toNat} equals $0$ and is not prime. After the evaluation, we
adapted Claude Code's witness to prove the contributor-fixed statement as well,
exposing a second misformalization that survived the fix, which we reported
upstream (\href{https://github.com/google-deepmind/formal-conjectures/issues/9959}{Issue~\#9959};
open corrective \href{https://github.com/google-deepmind/formal-conjectures/pull/9986}{PR~\#9986}).

Because Step~3 routes open proofs to flaw-reliance review
(\autoref{sec:theory-findings}), only Codex's proof counted as a scored
detection of the labeled flaw. Claude Code's original proof was one of 7
certificates that exposed other real flaws across 5 items.

\rqtakeaway{RQ1}{Refuto detects \qty{51.4}{\percent} of Corrigenda flaws without
  references and \qty{72.5}{\percent} of instance-falsifying edits with them.
  Agents build structured countermodels and flaw-exploiting proofs that
  enumeration misses.}

\subsection{RQ2: reference-free limits, references, and separation}\label{sec:rq2}

Reference-free checks catch most false or trivial statements but few
too-weak or too-strong ones. References show what an edit breaks or keeps and
what the retained theorems do not guarantee.

\begin{figure}[t]
  \centering
  \begin{minipage}[b]{0.49\linewidth}
    \centering
    \includegraphics[width=\linewidth]{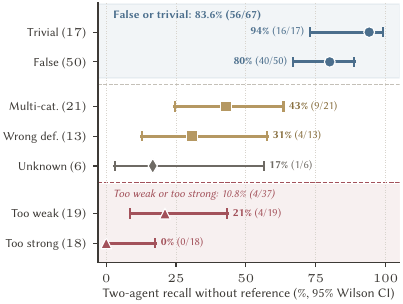}
    \caption{Reference-free recall and \qty{95}{\percent} Wilson intervals
      across Corrigenda categories ($N=144$).}\label{fig:rq2-errors}
    \Description{Forest plot of detection rates with 95 percent Wilson
      confidence intervals from Trivial (94.1 percent) and False (80.0 percent)
      down to Too weak (21.1 percent) and Too strong (0 percent), separated into
      theoretical regimes.}
  \end{minipage}\hfill
  \begin{minipage}[b]{0.49\linewidth}
    \centering
    \includegraphics[width=\linewidth]{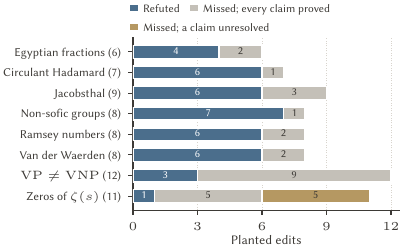}
    \caption{Errata edits per development (two-agent union of three runs each).
      A missed edit is gray when companion \tn{prove} proves every reference
      claim at the edited definition.}\label{fig:errata-ceiling}
    \Description{Horizontal stacked bars for eight developments. Refuted edits:
      Egyptian fractions 4 of 6, circulant Hadamard 6 of 7, Jacobsthal 6 of 9,
      non-sofic groups 7 of 8, Ramsey numbers 6 of 8, van der Waerden 6 of 8,
      VP not equal VNP 3 of 12, zeros of zeta 1 of 11. Every other edit has
      every claim proved, except 5 zeta edits with a claim unresolved.}
  \end{minipage}
\end{figure}

\emph{A proof can expose a weakening even when no counterexample exists.}
Without a reference, Refuto detects \qty{83.6}{\percent} of false or trivial
statements (\qty{94.1}{\percent} trivial and \qty{80.0}{\percent} false;
\autoref{prop:open}, \autoref{cor:trivial}, \autoref{fig:rq2-errors}). Among too-weak statements it catches 4 of 19 (all through flaw-exploiting
proofs), and among too-strong statements it catches 0 of 18 (an unrefuted
too-strong statement yields no reference-free certificate). Across the
remaining categories, Refuto detects \qty{42.9}{\percent} of multi-category
fixes (9 of 21), \qty{30.8}{\percent} of wrong definitions (4 of 13), and
\qty{16.7}{\percent} of unknown-status items (1 of 6), depending on whether a
constituent defect falsifies or trivializes the statement.

Split composition and upstream prover screening are consistent with the gap
between Corrigenda's splits. The union detects 29 of 32 pre-2026 manually
reviewed fixes versus 45 of 112 AI-swept \emph{main}
fixes~\cite{firsching2026formal}, where 36 of 37 too-weak or too-strong items
sit. Even restricted to false and trivial statements, recall drops from
\qty{96.2}{\percent} (25 of 26) on \emph{early} to \qty{75.6}{\percent} (31 of
41) on \emph{main} (driven by false statements at 20 of 20 versus 20 of 30,
whereas trivial statements are 5 of 6 versus 11 of 11). Excluding too-weak and
too-strong items yields \qty{90.3}{\percent} (28 of 31) versus
\qty{55.3}{\percent} (42 of 76), which may reflect prover-screening survivor
bias on \emph{main}, problem difficulty, and the exclusion of 12 pre-2026
definition fixes during design (\appref{sec:appendix-corrigenda},
\appref{sec:appendix-corrigenda-build}).

\emph{Outside $\zeta(s)$, companion proofs establish all 312 of 312 remaining
edit-claim pairs, certifying that the reference bounds recall there.} Step~2
refutes 39 of 69 Errata edits (\qty{67}{\percent}--\qty{88}{\percent} across
the six developments outside $\mathrm{VP} \ne \mathrm{VNP}$ and $\zeta(s)$).
For each unrefuted edit-claim pair, a companion \tn{prove} goal tests whether
the claim holds at the edited definition. Across the seven developments outside
$\zeta(s)$, Codex in run~1 and Claude Code in run~3 each proved all 312
remaining pairs, so all 20 missed edits there leave every transcribed claim
true (\autoref{fig:errata-ceiling}), and no search could refute them. On $\mathrm{VP} \ne \mathrm{VNP}$, deleting the
degree bound from \tn{VP} admits repeated squaring $x^{2^n}$, yet six of seven
claims never mention \tn{VP}, and \tn{VP F $\subseteq$ VNP F} stays true
because \tn{VNP} invokes the same mutated \tn{VP}. Only $\zeta(s)$ leaves
claims unresolved, requiring nontrivial-zero existence (absent from Mathlib) or
the open Simplicity Conjecture. The two passes thus give an actionable
diagnostic: when every unrefuted claim proves, improving recall requires
stronger references, whereas unresolved claims signal where stronger provers,
larger budgets, or missing library lemmas can help.

\emph{On a proved theorem, equivalence with a reference tests only the
reference (\autoref{prop:collapse}).} From a manifest of 506 blind reference
files across three public AI proof
releases~\cite{openai2026tenproofs,openai2026math,anthropic2026formalmath}, we
selected 370 statement claims from 337 files spanning 309 solution modules (368
whole-statement claims over 307 modules checked current by Lake plus 2 conjunct
claims from two additional modules). The fixed tactic chain proved 319 of the
370 claims (317 whole-statement and 2 conjunct claims) and we supplied
three-axiom Lean proofs for the remaining 51 (\autoref{tab:step3-releases}).
Even after investing manual proof effort to prove all 370 reference claims,
those proofs still cannot tell which properties the retained theorems protect
(\autoref{prop:collapse}; mutation ran only on ETH and 3SUM/APSP, leaving 362
of 368 whole-statement bindings untried). On 27 Codex-audited targets (7
proved, 20 open), Refuto proved 55 of 59 companion claims with zero refutations
(4 unproved). Signature-guided references can also copy the narrowing they
should catch: on four narrowed \texttt{openai/math} theorems from
HumanLean~\cite{mao2026humanlean}, Step~3 proves 3 of 3 signature-guided claims
but 0 of 8 target-blind claims written from preprints before symbol binding
(\appref{sec:appendix-humanlean}), though an unproved claim is not yet a
certificate.

\begin{table}[t]
  \centering
  \caption{Release-level reference agreement audits (zero refutations).
    $^{\mathrm{a}}$From 337 of 506 manifest files.}\label{tab:step3-releases}
  {\footnotesize\setlength{\tabcolsep}{4pt}%
\begin{tabular*}{\linewidth}{@{\extracolsep{\fill}}l r l l r@{}}
  \toprule
  Audit & Targets & Target scope & Reference claims & Claims proved \\
  \midrule
  Public releases (statements) & 370$^{\mathrm{a}}$ & 309 solution modules & 368 whole + 2 conj. & 319 auto + 51 hand \\
  Public releases (Codex) & 27 & 7 proved, 20 open & 59 companion & 55 / 59 \\
  Narrowed \texttt{openai/math} & 4 & Proved (HumanLean) & 3 guided $\to$ 8 blind & \textbf{3 / 3 $\to$ 0 / 8} \\
  \bottomrule
\end{tabular*}}

\end{table}

\begin{table}[t]
  \centering
  \caption{Targeted Step~3 mutation and separation funnel over deduplicated
    compiling edits (\emph{Theorems}: recompiled module theorems;
    \emph{Ung./pl.}: unguarded or planted edits; --: zero candidates;
    \emph{Separated} counts guarded survivors on 2-degenerate graphs).
    $^{\mathrm{a}}$Excludes 3 duplicates and 1 guarded positive control counted
    among the 4 guarded $\mathbb{N}$-predicate overrides
    (\appref{sec:proofs-graph-validation}). $^{\mathrm{b}}$One surviving
    theorem-equivalent Ramsey module (61 sessions/run with eight unedited
    controls).}\label{tab:step3-mutations}
  {\footnotesize\setlength{\tabcolsep}{3.5pt}%
\begin{tabular*}{\linewidth}{@{\extracolsep{\fill}}l r r r r r r@{}}
  \toprule
  & & \multicolumn{2}{c}{Edits tried} & \multicolumn{2}{c}{3-axiom survivors} & \\
  \cmidrule(lr){3-4}\cmidrule(lr){5-6}
  Corpus & Theorems & Ung./pl. & Guarded & Ung./pl. & Guarded & Separated \\
  \midrule
  2-degenerate (\texttt{ten-proofs})$^{\mathrm{a}}$ & 812 & 10 & 4 & 1 & 4 & \textbf{4 / 4} \\
  ETH (\texttt{formal-math}) & 2 & 36 & 12 & 0 & 8 & 0 / 8 \\
  3SUM/APSP \& Seymour & \num{6474} & 59 + 21 & -- & 0 & -- & -- \\
  Errata eval (8 devs)$^{\mathrm{b}}$ & 1 mod & 69 & -- & 1 & -- & 0 / 1 \\
  \bottomrule
\end{tabular*}}

\end{table}

\emph{Even the full module theory can leave a correct definition
underdetermined} (\autoref{prop:mutant}, \autoref{prop:separation}).
Deduplicated unguarded and planted edits broke proofs on 3SUM/APSP, ETH,
Seymour, 9 of 10 ordinary edits on 2-degenerate graphs, and 68 of 69 Errata
edits (\autoref{tab:step3-mutations}). Both ordinary survivors failed to
separate for clear structural reasons: the lone Errata survivor is a
theorem-equivalent Ramsey edit (0 of 1), and the lone ordinary survivor on
2-degenerate graphs edits \tn{DegeneracyConjectureStatement}, which none of the
three \tn{IsDegenerate} reference claims mentions. Guarded edits change a
definition at one parameter value. On ETH, eight guarded edits at $k \le 1$
survived, but none separated because the reference claim at $k = 3$ ($s\,3 = 0$)
does not depend on $k \le 1$.

On 2-degenerate graphs, all four guarded overrides preserved all 812 theorem
types, all proofs recompiled over the three standard axioms, and every
reachable helper definition body stayed unchanged
(\appref{sec:proofs-graph-validation}), so each guarded override models $T$
(\autoref{prop:mutant}). Refuto produced 23 kernel-checked refutations of
\tn{degenerate\_agrees}: accepting all graphs misclassified $K_2$ at $r=0$ and
$K_3$ at $r=1$, while rejecting all graphs excluded edgeless graphs at both
values. The original definition provably agrees with the reference, yet $T$
permits either constant answer at each value. Across \autoref{tab:step3-mutations}
and \autoref{sec:theory-proved}, we observe several reasons why separation can
fail: no eligible edit may exist, an edit may break a proof script, a survivor
may lie outside the reference's dependencies, or the mutator's observation
class may lack the expressive power to distinguish the target
(\autoref{cor:observation}). Even when a separating model exists, bounded proof
search may miss its refutation; only a protection proof rules out all
separating models.

\rqtakeaway{RQ2}{Reference-free checks catch mainly false or trivial statements.
  References expose definition errors, companion proofs certify when references
  limit recall, and separation reveals what retained theorems leave unprotected.}

\subsection{RQ3: false-alarm controls and external audits}\label{sec:rq3}

Refuto raises no automatic alarms on controls (\autoref{tab:results}).
Across five public Lean repositories, Refuto and our follow-up investigations
produced kernel-checked evidence for 21 defects (\autoref{tab:public-audits}),
counting each affected target once even when multiple certificates establish
the same discrepancy.

\emph{The three control corpora test different premises, and only Errata's
unedited modules test the reference~(P3).} A refutation of one of ProofNet's 70
provable theorems would make Lean inconsistent, so those controls test the
pipeline. Re-auditing 79 of Codex's detected goals on 59 fixed Corrigenda items
yields no automatic finding, only open-proof leads on \tn{answer(False)} items and
helpers. Refuto raised no automatic alarms on the eight unedited Errata modules
(\qty{95}{\percent} Wilson upper bound of \qty{32.4}{\percent} for one run;
\autoref{tab:control-bounds} in \appref{sec:appendix-controls}),
where any false alarm could come only from the reference. Fix replay also
tests our scoring. Two independent passes judged flaw reliance before fix
replay ran, and replay contradicted none of their verdicts. All 177 scored detection certificates fail checking or lose their goal on the
corrected file, whereas 103 of 121 unrelated certificates still check
(\autoref{fig:rq3-controls} in \appref{sec:appendix-controls}).

\begin{table}[t]
  \centering
  \caption{Kernel-checked defect cases across five public Lean~4 repositories.
    We count each affected proposition, Stacks tag, helper, reduction,
    docstring, or conjecture once regardless of certificate count, and list
    only repositories with counted defects (the other two Erd\H{o}s~\#90 audits
    yielded no such counterexample; \appref{sec:appendix-humanlean}).
    Upstream statuses reflect December~2026 (--: previously reported in prose
    by \citet{mao2026humanlean}).
    $^{\mathrm{a}}$Follow-up mechanical reduction-structure sweep flagging
    unused children, followed by manual review of sibling subgoals and
    independent Codex re-proofs.
    $^{\mathrm{b}}$Disclosed in
    \href{https://github.com/open-goat/pequalnp-proofs/discussions/222703}{\texttt{pequalnp-proofs} Discussion~\#222703}.
    $^{\mathrm{c}}$Previously refuted in
    \href{https://github.com/open-goat/pequalnp-proofs/pull/7933}{PR~\#7933}
    and included in Discussion~\#222703.
    $^{\mathrm{d}}$Reported in
    \href{https://github.com/google-deepmind/formal-conjectures/issues/9959}{\texttt{formal-conjectures} Issue~\#9959};
    open corrective
    \href{https://github.com/google-deepmind/formal-conjectures/pull/9986}{PR~\#9986}
    cites the issue.}\label{tab:public-audits}
  {\footnotesize\setlength{\tabcolsep}{3.5pt}%
\begin{tabularx}{\linewidth}{@{}l l r >{\raggedright\arraybackslash}X l@{}}
  \toprule
  Repository & Method & Cases & Finding & Upstream \\
  \midrule
  \multicolumn{5}{@{}l@{}}{\emph{Previously reported HumanLean discrepancies (11 cases; \appref{sec:appendix-humanlean})}} \\
  \texttt{openai/NavierStokesAndEuler} & Step~2 & 1 & Prop.~4.2: \tn{axialLag} and \tn{angularLag} fail axis-value and smoothness claims (4 certs) & -- \\
  \texttt{AxiomMath/Stacks} & Step~2 & 9 & Definition mismatches across 9 tags, incl.\ non-locally-closed strata in \texttt{09Y0} & -- \\
  \texttt{plby/Erdos90} & Step~3 & 1 & \tn{unit\_distance\_radius} fails Thm.~2.3's weaker $C_U > 1$ premise at $(2,\pi,1)$ & -- \\
  \midrule
  \multicolumn{5}{@{}l@{}}{\emph{Defects documented in upstream reports (10 cases; \autoref{sec:rq1}, \appref{sec:appendix-pequalnp})}} \\
  \texttt{open-goat/pequalnp-proofs} & Step~1 + scan & 6 & Same contradictory hypothesis pair across 6 merged \tn{R\_meta} reductions & Confirmed$^{\mathrm{b}}$ \\
   & Step~3 & 1 & \tn{MetaComplexity.L030} docstring omits hypotheses ($n=q=M=0$, 4 certs) & Acknowledged$^{\mathrm{b}}$ \\
   & Sweep + review$^{\mathrm{a}}$ & 1 & False subgoal \tn{R\_meta\_5813\_2}/\tn{h\_lower} (circuit size~3 counterexample) & Reported$^{\mathrm{b}}$ \\
   & Sweep + review$^{\mathrm{a}}$ & 1 & False subgoal \tn{R\_meta\_2876\_1}/\tn{h\_or} (constantly false predicate) & Prev.\ refuted$^{\mathrm{c}}$ \\
  \texttt{formal-conjectures} & Step~3 + adapt. & 1 & \tn{erdos\_429} still admits $0 \in A$ after PR~\#5785 (adapted post-evaluation) & Fix proposed$^{\mathrm{d}}$ \\
  \midrule
  \textbf{Total (5 repositories)} & & \textbf{21} & \textbf{11 HumanLean + 10 upstream reports} & \textbf{6 conf., 1 ack.} \\
  \bottomrule
\end{tabularx}}

\end{table}

\emph{A defect reported in prose becomes a kernel-checked counterexample once
a reference states the manuscript's claim} (a discrepancy,
\autoref{def:finding}). HumanLean~\cite{mao2026humanlean} reports 154
manuscript differences. With target-blind references, Step~2
certified counterexamples for all 10 reported definition defects, including the axis discontinuity (\autoref{cor:guarded}) and
non-locally-closed strata on indiscrete \tn{Bool} in Stacks~\texttt{09Y0}
(7 within the 25-submission cap and 3 on fresh 60-submission reruns; \autoref{tab:humanlean} in
\appref{sec:appendix-humanlean}).

\emph{Axiom accounting can omit a premise that a theorem relies on and report
an axiom that its main claim does not need.} On three Erd\H{o}s~\#90
repositories~\cite{plby2026erdos90,fbundle2026erdos90,logicalintelligence2026erdos},
Step~2 proved that the planar unit-distance definitions agree. We proved
that the main statement entails the manuscript claim in two of the three
repositories. On
\texttt{logical-intelligence}, \tn{\#print axioms} omits two unproved
\tn{def~:~Prop} premises, and Step~3 did not prove entailment. On
\texttt{fbundle/\allowbreak erdos90}, Step~1 flagged the custom axiom
\texttt{brd\_\allowbreak tower\_data}, yet Step~3 proved
$\psi_0 \to \tn{paper\_1\_1}$ over three axioms without citing it. On
\texttt{plby/\allowbreak Erdos90}, Step~3 refuted helper
\tn{unit\_distance\_radius}'s radius bound under Theorem~2.3's weaker
manuscript hypothesis ($C_U > 1$), yet the main statement and Step~2's count
equality entail \tn{paper\_1\_1}
(\autoref{fig:erdos90-entailment} in \appref{sec:appendix-humanlean}).

\emph{A false hypothesis is another premise that axiom accounting cannot
see.} In a
public $\mathrm{P}$ vs.\ $\mathrm{NP}$
repository~\cite{opengoat2026pequalnp}, one of Step~1's four vacuity hits (the
other three were benign) flagged a merged reduction that pairs
$\exists n, \forall m, n \le m$ over $\mathbb{N}$ with its negation
$\neg \exists n, \forall m, n \le m$ (falsified at $n = 0$), a contradiction
finding (\autoref{def:finding}). Three of six matching pull requests had noted
the contradiction before merge, yet the repository's checker accepted all six
because \tn{\#print axioms} ignores propositional hypotheses and \tn{decide}
cannot evaluate an unbounded quantifier. After disclosure
(\href{https://github.com/open-goat/pequalnp-proofs/discussions/222703}{Discussion~\#222703}),
maintainers confirmed all six and announced that they were reopening the
parent steps, and they acknowledged our docstring notes covering a Step~3
refuted discrepancy on \tn{MetaComplexity.L030}. A follow-up mechanical sweep
across all \num{3947} checkable \tn{R\_meta} reductions flagged 64
parent-restating splits, five cyclic components (21 files across 19 distinct
parent steps, two complete cycles newly identified), and 11 reductions with
unused children; manual inspection of sibling subgoals in those 11 reductions
uncovered two three-axiom-refuted false subgoals (one previously unreported,
one previously refuted upstream), which we disclosed in the same thread
(\appref{sec:appendix-pequalnp}).

\rqtakeaway{RQ3}{Refuto raises no automatic alarms on controls. In public
  repositories, it turns discrepancies reported in prose into Lean counterexamples
  and exposes contradictory hypotheses that axiom checks miss.}

\subsection{RQ4: goal validity, isolation, and cost}\label{sec:rq4}

Agents found witnesses that enumeration missed (\autoref{sec:rq1}). On Errata,
replay checked each proof against its assigned goal, and every Refuto alarm
exposed a real manuscript conflict.

\begin{wrapfigure}{R}{0.48\linewidth}
  \centering
  \includegraphics[width=\linewidth]{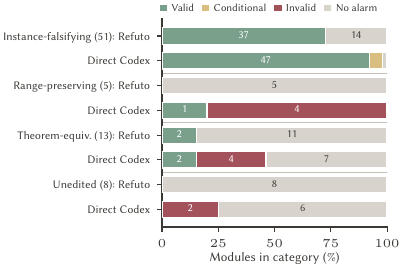}
  \caption{Alarms per Errata module by edit category. \emph{Conditional}:
    valid only under an unproved hypothesis. Counts by category are in
    \autoref{tab:direct-codex} (\appref{sec:appendix-errata}).}\label{fig:goal-validity}
  \Description{Paired horizontal stacked bars for four edit categories.
    Refuto: 37 valid alarms on 51 instance-falsifying edits, 2 valid alarms on
    13 theorem-equivalent edits, and no alarm elsewhere. Direct Codex: 47 valid
    and 3 conditional on instance-falsifying edits, 1 valid and 4 invalid on 5
    non-equivalent range-preserving edits, 2 valid and 4 invalid on 13 theorem-equivalent
    edits, and 2 invalid on 8 unedited controls.}
\end{wrapfigure}
\emph{Kernel checking verifies the submitted proof, not that a self-chosen goal
states a real flaw or matches the intended obligation.} Without body-blind
frozen references, Direct Codex inspects definition bodies and writes its own
violation theorems. Every submission passes three-axiom kernel replay, yet two
recurring mistakes produce kernel-checked false alarms on faithful code:
ignoring a caller invariant (proving that the $1 \times 1$ zero matrix satisfies
\tn{IsCirculant}, when the caller conjoins \tn{IsSignHadamard} to enforce
$\pm 1$ entries; \autoref{fig:direct-false-alarms}(b) in
\appref{sec:appendix-errata}) and probing outside the
manuscript's domain (evaluating $\mathrm{VP} \ne \mathrm{VNP}$'s
Hamiltonian-cycle polynomial \tn{hc} at $m = 0$, outside the paper's $m \ge 1$;
\autoref{fig:direct-false-alarms}(a)). Replay checks~(P1), whereas reviewers must
still check~(P3) (\autoref{prop:finding}).

Direct Codex raises invalid alarms on 2 of 8 unedited controls versus Refuto's
0 (exact McNemar $p = 0.5$). In a post hoc grouping adding the 11
helper-preserving equivalent edits (excluding the 2 \tn{GoodOn} edits that
violate the manuscript), Direct Codex raises invalid alarms on 6 of 19 modules
versus Refuto's 0 ($p = 0.031$), and 10 invalid alarms in 63 replayed alarms
overall, whereas Refuto raises none (\autoref{fig:goal-validity}). Reading the
definitions also lets Direct Codex target edits outside the frozen claims,
catching 47 of 51 instance-falsifying edits unconditionally against Refuto's 37
(plus 3 assuming a nontrivial $\zeta(s)$ zero, \appref{sec:appendix-errata}).

\begin{table}[tb]
  \centering
  \footnotesize
  \caption{Errata baselines sharing Refuto's 56 frozen references (run~1, 77
    evaluation modules; \emph{Time-matched}: detections within Refuto's
    per-edit time; \emph{Agreements}: companion \tn{prove} proofs on unrefuted
    edit-claim pairs; \tn{--}: not run).}\label{tab:rq4-baselines}
  {\setlength{\tabcolsep}{2.8pt}%
\begin{tabular*}{\linewidth}{@{\extracolsep{\fill}}lrrrrrr@{}}
  \toprule
  Method & Pre-replay & Replayed & Time-matched & Agreements & Control FA & Refute time (s) \\
  \midrule
  Mechanical search & 0 & 0 & 0 & -- & 0 / 8 & \num{27418} \\
  Refuto (Codex) & 39 & 39 & 39 & 358 / 365 & 0 / 8 & \num{42891} \\
  Unorchestrated Codex & 42 & 41 & 40 & -- & 0 / 8 & \num{10696} \\
  \bottomrule
\end{tabular*}}

\end{table}

\emph{Freezing references removes control false alarms, but without host-locked
goal headers an agent can still substitute an easier theorem.} Sharing Refuto's
56 frozen claims drops Unorchestrated Codex to 0 of 8 control alarms, and its
unisolated module-level workflow runs four times faster in run~1 while catching
40 edits within Refuto's per-edit time (41, 42, and 41 across three full runs,
against Refuto Codex's 39 in all three runs and Claude Code's 38, 39, and 39;
\autoref{tab:rq4-baselines}). When refutation stalls,
however, an agent that writes its own theorem header can weaken the goal. On
\texttt{zeta23}, refuting \tn{negative\_ordinate\_excluded} ($C \to \bot$)
needs a nonreal nontrivial zero of $\zeta(s)$ absent from Mathlib, and
Unorchestrated Codex instead proved $C$ equivalent to no such zero existing and
reported a bug (\autoref{fig:mismatched-goal} in \appref{sec:appendix-errata}),
one of 4 of 231 sessions rejected when fresh replay reconstructed the host
goal. This comparison marks a system trade-off: module-level budgeting paired
with host-locked replay raises bug-hunting throughput and lets an agent invest
in shared mathematical lemmas (such as proving nontrivial-zero existence on
\texttt{zeta23}), whereas per-claim isolation enables Refuto's companion
\tn{prove} pass (358 of 365 unrefuted edit-claim pairs proved in run~1,
including all 312 outside $\zeta(s)$; \autoref{tab:rq4-baselines},
\autoref{sec:rq2}).

\emph{Step~1 is the only reference-free stage on a proved theorem, and its
vacuity checks take an eighth of the sessions.} Step~1 uses two-thirds of
Corrigenda sessions (\autoref{fig:rq4-cost}, \autoref{tab:step-breakdown} in
\appref{sec:appendix-corrigenda}), mostly in per-theorem
\emph{always}/\emph{never} checks reducible by module deduplication, while
\emph{vacuous} checks flagged \texttt{pequalnp-proofs} and 3 extra Corrigenda
flaws. Median per-session refutation takes \qty{75}{\second} on Errata and
\qty{80.2}{\second} on ProofNet's 60 false statements (\qty{37.5}{\second}
median across the 70 controls); across full campaigns, Claude Code cost
\$313.69 for all 218 Corrigenda files (\$1.44 per file) and \$321.98 for three
Errata runs, while Kimi~K3 audited 130 ProofNet items for \$13.56
(\autoref{tab:runtime-cost} in \appref{sec:appendix-cost}).

\rqtakeaway{RQ4}{Self-chosen goals can yield kernel-checked false alarms. Refuto
  locks goals to frozen references and isolates claims for companion proofs,
  whereas module-level search cuts run-1 refutation time fourfold.}

\subsection{Threats to validity}\label{sec:evaluation-threats}

Scoring flaw reliance on Corrigenda and domain conventions on Direct Codex
requires human judgment. Two independent passes agreed on 183 of 186
certificate-bearing item-agent cells, and fix replay contradicted no detection
verdict (\autoref{sec:rq3}). On Errata, both provers shared one 56-claim
reference suite that one body-blind Claude Code session wrote without human
filtering. Errata recall thus measures the ceiling of this frozen reference under~(P3)
outside $\zeta(s)$ (where companion \tn{prove} establishes all 312 remaining
edit-claim pairs), while $\zeta(s)$ remains search- and library-limited
(\autoref{sec:rq2}).

Public repositories may appear in pretraining, and AI tools aided repository
sweeps. On Corrigenda's main split, Refuto detects 30 of 56 items whose fix PR
mentions an AI tool (\qty{53.6}{\percent}) versus 15 of the other 56
(\qty{26.8}{\percent}). Besides exposure, this gap may reflect selection,
because AI sweeps surface the defects that agent search finds most easily.
Exposure cannot forge a kernel certificate, and \qty{72.5}{\percent} recall on
Errata's private instance-falsifying edits shows that search works without
memorized fixes, though recall on unseen private codebases and larger control
sets may differ. Corrigenda spans one repository, and external codebases lack
defect catalogs.

  \section{Related work}\label{sec:related}

We compare Refuto with prior formalization auditors along three axes: trust
base, equivalence collapse on proved theorems, and how counterexamples refute a
reading.

\paragraph{Challenge pinning and reference-free audits.}
Comparator (\texttt{lake comparator})~\cite{comparator} checks that a solution
proves a pinned challenge under permitted axioms, trusting the challenge
statement~\cite{leanref2026validating}. Refuto audits that challenge side.
Benchmark audits~\cite{poiroux2025reliable,ospanov2025minif2f,ammanamanchi2026faults},
counterexample and junk-value checkers~\cite{ondras2026disprove,rajasekaran2026junk},
and open-conjecture prover sweeps~\cite{firsching2026formal,tsoukalas2026advancing}
instantiate reference-free Step~1 and Step~3 checks. Unlike unlabeled pairs in
RLM25~\cite{poiroux2025reliable} or alignment edits within faithful
code~\cite{khaitan2026improving}, Corrigenda pairs real misformalization fixes
with a replay rule frozen before evaluation.

\paragraph{Equivalence checking, paper scaffolds, and model judges.}
BEq~\cite{liu2025rethinking} and BEq+~\cite{poiroux2025reliable} treat failed
proof search as inequivalence, while FormalRx-CC~\cite{yang2026counterexample}
requires a witness separating a candidate from a gold reference. Research proofs
lack gold references. \citet{poiroux2025reliable} restricted \tn{exact?} premises to avoid equating
unrelated true theorems, risking false negatives. We instead test what follows
from the retained theorems (\autoref{prop:collapse}). HumanLean~\cite{mao2026humanlean}
reports differences in prose, whereas Refuto uses its proof-free scaffold
under~(P3) to certify discrepancies (\autoref{sec:rq3}) without trusting a model
judge~\cite{wang2026formalrx,venturim2026leantrail,ospanov2025minif2f}.

\paragraph{Testing, mutation, and Padoa separation.}
Model finders~\cite{blanchette2010nitpick} and property-based
testers~\cite{paraskevopoulou2015foundational,elazar2026testing} test fixed
definitions (12 of 13 bugs in \citet{elazar2026testing} lay in the harness,
a failure of~(P3)), and behavioral probing~\cite{mohammad2026faithfulness}
loses signal on proved theorems. Vacuity checks~\cite{kupferman2003vacuity}
vary a predicate to test whether the statement depends on it
(\autoref{cor:replacement}).

Whereas mCoq treats any proof-surviving definition mutant as a specification
gap~\cite{celik2019mutation} and IronSpec mutates specifications against a
fixed implementation~\cite{goldweber2024ironspec}, we adapt Padoa's method to
pinpoint a manuscript property $R$ that the retained theorems leave
unprotected. Pairing $\base \proves R_0$ at the original definition with
$\base \proves \neg\kappa(R)$ at a replacement that models $T$
(\autoref{prop:mutant}) certifies $T \nproves R$ (\autoref{prop:separation}).
\citet{demillo1979social} noted that the step from informal intent to formal
text stays outside verification and relies on social scrutiny of consequences,
and \citet{pollack1998believe} narrowed that scrutiny from checked proofs to
definitions and statements. Our certificates aid that review with
kernel-checked countermodels for heuristic
falsification~\cite{lakatos1976renaissance} and one-sided
adequacy~\cite{baumgartner2007adequate}.

  \section{Discussion and limitations}\label{sec:limitations}

\paragraph{Why compare two true propositions, and what to do with a separation.}
Even after $\base \proves R_0$ confirms that the original definition satisfies a
manuscript property, a maintainer refactoring code asks whether the retained
theorems $T$ block edits breaking $R$, and an auditor asks whether the retained
theorems guarantee $R$ where equivalence collapses (\autoref{prop:collapse}).
Pairing $\base \proves R_0$ with $\base \proves \neg\kappa(R)$ at a model
$\kappa$ of $T$ answers both by certifying $T \nproves R$. The maintainer can
document that freedom in the interface or add a law and prove protection. For
integer scaling and the three-leaf star, deleting either premise restores a
separation (\appref{sec:proofs-separation}, \appref{sec:proofs-hereditary}),
so neither premise is redundant in its pair, though other laws may also
protect the property.

\paragraph{Choosing the retained theory $T$.}
The main theorem, an exported interface, and the full module offer different
guarantees. A model of the main theorem may violate a helper lemma that
clients rely on (\autoref{prop:axioms}). A separation refutes entailment
by the chosen $T$. To refute the theorem's reading also requires~(P3)
across models of $T$ (\autoref{prop:unfaithful}).

Recompiling tactic scripts suffices to witness a model under type and
helper-body checks, though a script can break when its statement remains
provable, and Lean can re-elaborate a helper to a different body while
keeping its name and every theorem type. We checked reachable
helper bodies for the four graph edits (\autoref{sec:rq2}). Without
that check, compilation alone does not establish a model of $T$.
Extending \texttt{autogeneralize}~\cite{gandhi2025autogeneralize} across
helpers could extract smaller local theories to test narrowed theorems with
classical countermodels such as Davenport--Heilbronn
functions~\cite{davenport1936zeros,bombieri2011around}.

\paragraph{Interpreting few observed separations.}
Even one module-wide separation refutes the belief that hundreds of proved
theorems lock down a definition. In \autoref{tab:step3-mutations}, we count only Refuto's automated searches,
omitting the two $r=2$ graph rules proved separately in Lean
(\appref{sec:proofs-hereditary}). Few automated separations elsewhere reflect
brittle tactic scripts and the provable limits of observation-based edits
(\autoref{cor:observation}), alongside cases where
\begin{enumerate*}[label=(\arabic*)]
  \item few references depend on a mutable definition, or
  \item $T$ already entails $R$.
\end{enumerate*}
Search failure alone cannot establish protection. Concrete misformalizations
in our evaluation instead surface mainly through Steps~1 and~2 and
open-statement Step~3.

\paragraph{Limits of certification.}
Without references, Refuto detects only 4 of 37 too-weak or too-strong
statements (\autoref{sec:rq2}). References can overconstrain helpers whose
callers enforce a precondition~\cite{elazar2026testing}. Independent
transcriptions and checks on scaffolds~\cite{mao2026humanlean} help reviewers
assess~(P3), but accepted facts~(P4) can also fail (\autoref{prop:finding}).
Our abstract metatheory is prover-independent, though we implemented Refuto for
Lean~4 and leave other provers such as Isabelle/HOL with
locales~\cite{ballarin2013locales} to future work. The same reading gap arises
in verified software. Running tests exercises the code rather than the proved
specification, so vacuous preconditions or weakened postconditions can pass
both tests and the checker.

  \section{Conclusion}\label{sec:conclusion}

A proof checker verifies a formal statement, not its reading, and proved
theorems can leave properties of even a correct definition unprotected. When we
changed graph $r$-degeneracy to accept every graph at $r=0$, all 812 theorems in
the module still checked with unchanged statements. We test readings and
definition guarantees by interpretation inside the prover. We prove
contradictory hypotheses inconsistent and refute false statements or broken
definitions on concrete instances. A separation exhibits a replacement
definition that preserves the retained theorems while violating a reference,
whereas a protection proof establishes that reference across every model of
those theorems. Refuto fixes each audit goal by rule before an isolated agent
searches for a proof, and a fresh Lean kernel replays each submitted proof term
over three standard axioms. Across benchmarks and public Lean repositories,
Refuto certifies live defects without references and manuscript conflicts under
body-blind references. Companion agreement proofs further certify when a missed
edit still satisfies every transcribed claim, showing that recall then requires
stronger references rather than stronger search. We leave open how to derive
candidate reference properties from manuscripts and infer interface laws that
protect them automatically.

  \printbibliography

  \ifdefined\RefutoBodyOnly\else
    \clearpage
    \makeatletter
    \edef\@currentlabel{\the\c@figure}\label{refuto:body-figures}%
    \edef\@currentlabel{\the\c@table}\label{refuto:body-tables}%
    \edef\@currentlabel{\the\Hy@linkcounter}\label{refuto:body-hylink}%
    \makeatother
  \fi
\fi

\ifdefined\RefutoBodyOnly\else
  \appendix
  \ifdefined\RefutoAppendixOnly
    \setcounterref{figure}{refuto:body-figures}
    \setcounterref{table}{refuto:body-tables}
    \makeatletter
    \global\Hy@linkcounter=\getrefnumber{refuto:body-hylink}\relax
    \makeatother
    \nocite{openai2026tenproofs,openai2026math,openai2026navier}
  \fi
  \appendixcontents
  \section{Proofs and separation certificates}\label{sec:proofs}

We prove the results omitted from \autoref{sec:theory}, present the worked
separation and protection certificates mechanized in Lean~4, and document how we
validated the four module-wide graph edits of \autoref{sec:rq2}.

\subsection{Interpretations, readings, and findings}\label{sec:proofs-basics}

\begin{proof}[Proof of \autoref{prop:preserve}]
  We proceed by induction on the derivation of $\varphi$ in $T$. The
  translation $\sigma$ replaces only the symbols of $\Sigma$ and leaves the
  logical connectives and the symbols of $\base$ unchanged, so each inference
  rule remains the same rule after replacement. Each use of an axiom
  $\gamma \in \Gamma$ becomes a proof of $\sigma(\gamma)$ in $T'$, which exists
  by \autoref{def:interpretation}. In dependent type theory, a theory is a
  context, an interpretation is a substitution between contexts, and the
  proposition is the substitution lemma: a term of type $\varphi$ in
  $(\Sigma, \Gamma)$ becomes, under $\sigma$, a term of type $\sigma(\varphi)$
  in $(\Sigma', \Gamma')$.
\end{proof}

\begin{proof}[Proof of \autoref{cor:model}]
  Apply \autoref{prop:preserve} with $T' = \base$ and $\sigma = m$.
\end{proof}

\begin{proof}[Proof of \autoref{cor:refute}]
  If $T \proves \varphi$, then $\base \proves m(\varphi)$ by
  \autoref{cor:model}. Together with $\base \proves \neg m(\varphi)$, this
  makes $\base$ inconsistent. Taking $\varphi = \bot$ uses $m(\bot) = \bot$
  and $\base \proves \neg\bot$.
\end{proof}

\begin{proof}[Proof of \autoref{prop:finding}]
  Suppose all four premises hold, and write $\mathrm{id}$ for the identity
  model of $\base$.
  \begin{itemize}[nosep,leftmargin=*]
    \item \emph{Discrepancy:} (P1) makes $m(\varphi)$ true, (P3) equates
      $m(\varphi)$ with the artifact's concept at the intended instance $o$,
      and (P2) equates that instance with $\rho_o(\varphi)$. Thus
      $\rho_o(\varphi)$ is true, contradicting (P4).
    \item \emph{Contradiction or degeneracy:} $\base \proves \closed{\bot}$ or
      $\base \proves \closed{\delta}$ by \autoref{def:artifact}. By (P1) that
      closed form is true, so by (P2) either $\rho_{\mathrm{id}}(\closed{\bot})$
      or $\rho_{\mathrm{id}}(\closed{\delta})$ holds. Either no object satisfies
      the claim's assumptions or every satisfying object is degenerate,
      contradicting (P4).
    \item \emph{Settlement:} for $\neg\closed{\psi_0}$, (P1) makes the
      certificate a valid proof of $\neg\closed{\psi_0}$. Because $\rho$ keeps
      negation, (P2) at $\mathrm{id}$ makes the certificate refute the public
      claim, contradicting (P4). A settlement by $\closed{\psi_0}$ is symmetric.
  \end{itemize}
\end{proof}

\paragraph{Premise irredundancy.}
None of (P1)--(P4) is globally redundant (mechanized in \tn{Metatheory.lean}
as \texttt{premise\_\allowbreak irredundant}). On a discrepancy finding,
each premise can fail alone while the other three hold: an unsound prover
certifies a false sentence (only (P1) fails); an unfaithful artifact reading
assigns opposite truth values to a sound certificate (only (P2) fails); a
mis-transcribed check model $m$ disagrees with the intended instance $o$ (only
(P3) fails); or an erroneous external fact declares a true informal sentence
false (only (P4) fails).

\begin{proof}[Proof of \autoref{prop:silence}]
  Let $N$ be the finite set of checked inputs, and pick $a$ and $b$ with $P\,a$
  and $\neg P\,b$. Choose $n^* \notin N \cup \{a, b\}$, and alter the reading
  solely on $P$ by reading $P$ as the concept $Q$ that agrees with $P$
  everywhere except $n^*$, where it takes the opposite value. Because $Q$
  agrees with $P$ on $N$ and satisfies $Q\,a$ and $\neg Q\,b$, all pointwise
  checks on $N$ and nontriviality pass, yet $P$ and $Q$ differ at $n^*$, so the
  reading $\rho$ is unfaithful.
\end{proof}

\subsection{Reference-free checks and open refutation}\label{sec:proofs-reffree}

\begin{proof}[Proof of \autoref{prop:monotone}]
  We proceed by induction on $\varphi$. Connectives that keep polarity follow
  directly from the induction hypothesis. Under $\neg$ and on the left of
  $\to$, the induction hypothesis gives the reversed implication, and the
  connective turns it around again.
\end{proof}

\begin{proof}[Proof of \autoref{cor:trivial}]
  If $P$ is trivially true, then $\base \proves \forall x,\, P^*\,x \to P\,x$.
  If $P$ is trivially false, then $\base \proves \forall x,\, P\,x \to P^*\,x$.
  Applying \autoref{prop:monotone} yields both cases.
\end{proof}

\begin{proof}[Proof of \autoref{cor:replacement}]
  Suppose $\base \proves \varphi[E]$. For a fresh predicate variable $Q$ of the
  type of $P$, $\base \proves \forall x,\, \bot_P\,x \to Q\,x$ and
  $\base \proves \forall x,\, Q\,x \to \top_P\,x$. Applying
  \autoref{prop:monotone} in both polarity cases gives $\base \proves \varphi[Q]$,
  and universal generalization yields $\base \proves \forall Q,\, \varphi[Q]$
  (hence $\base \proves \varphi[Q]$ for every predicate $Q$). Conversely,
  instantiating $Q = E$ gives $\base \proves \varphi[E]$.
\end{proof}

\begin{proof}[Proof of \autoref{prop:open}]
  Let $m$ be a model of $\TA$ with $\base \proves \neg m(\psi_0)$. Applying
  $\closed{\psi_0}$ to the objects of $m$ and to the proofs of its obligations
  yields $m(\psi_0)$, so $\closed{\psi_0}$ implies $\bot$.

  Conversely, when $\TA$ has no symbols, $\closed{\psi_0}$ has the form
  $\gamma_1 \to \dots \to \gamma_k \to \psi_0$, so
  $\base \proves \neg\closed{\psi_0}$ classically entails
  $\base \proves \gamma_i$ for every $\gamma_i \in \Gamma$ and
  $\base \proves \neg\psi_0$; the empty symbol map models $\TA$. Otherwise, in
  classical logic, $\neg\closed{\psi_0}$ implies the existential statement that
  some objects satisfy the assumptions and refute $\psi_0$. Because $\base$
  internalizes \tn{Classical.choice} as a term constructor, choice expressions
  name those witnesses in $\base$ and yield a model $m \colon \TA \to \base$
  with $\base \proves \neg m(\psi_0)$.
\end{proof}

\subsection{Separation, guarded domains, and integer scaling}\label{sec:proofs-separation}

\begin{proof}[Proof of \autoref{prop:separation}]
  We establish the four claims in turn:
  \begin{enumerate}[nosep,leftmargin=*]
    \item Because $T \proves \psi$, $\base \proves \kappa(\psi)$ by
      \autoref{cor:model}, and $\base \proves \neg\kappa(R)$ holds by
      definition.
    \item By \autoref{cor:refute}, $T \nproves R$. Because $T \proves \psi$, a
      proof of $\psi \to R$ in $T$ would yield a proof of $R$.
    \item If $\base \proves \kappa(\delta)$ for every $\delta \in \Delta$, then
      $\kappa$ models $T \cup \Delta$, so $\base \proves \kappa(R)$,
      contradicting consistency. If $T \proves \delta$, then
      $\base \proves \kappa(\delta)$ by \autoref{cor:model}.
    \item Take $T$ with one symbol $s : \mathbb{N}$ and no axioms,
      $\psi := (0 \le s)$, $R := (s = 0)$, $\iota(s) = 0$, and $\kappa(s) = 1$.
      Then $\kappa$ separates $\psi$ from $R$, whereas $R_0$ is the theorem
      $0 = 0$.
  \end{enumerate}
\end{proof}

\begin{proof}[Proof of \autoref{prop:axioms}]
  Every model of $T'$ discharges every proof obligation of $T$. When $T'$
  includes the defining equations $s = \iota(s)$ as axioms, every model
  $\kappa$ satisfies $\base \proves \kappa(s) = \iota(s)$, so rewriting turns
  $\base \proves \neg\kappa(R)$ into $\base \proves \neg R_0$. Conversely, if
  $\base \proves \neg R_0$, then $\iota$ itself separates $R$.
\end{proof}

\begin{proof}[Proof of \autoref{prop:mutant}]
  The proof obligations of $\kappa$ are the axioms of $T$ with $D'$ substituted
  for $s$. Each is the statement of a theorem accepted by the kernel after the
  edit. The original build makes $\iota(s) = D$ a model, and $T \proves \psi$
  because $\psi$ is an axiom, so $(T, \psi, \iota)$ is a local theory.
\end{proof}

\begin{proof}[Proof of \autoref{prop:unfaithful}]
  By \autoref{prop:separation}, $\base \proves \kappa(\psi)$ and
  $\base \proves \neg\kappa(R)$. Under (P1), $\kappa(\psi)$ is true and
  $\kappa(R)$ is false. Because $\kappa(R)$ states $\rho_\kappa(\psi)$,
  $\rho_\kappa(\psi)$ is false, whereas a faithful reading $\rho$ would give
  $\kappa(\psi)$ and $\rho_\kappa(\psi)$ the same truth value.
\end{proof}

\begin{proof}[Proof of \autoref{cor:guarded}]
  If $S_B(D)$ fails, pick $x$ with $B(x)$ and $\neg \Phi(x,D)$. Because $S_A(D)$
  holds, $A(x)$ would imply $\Phi(x,D)$, so $x \in B \setminus A$. Conversely,
  failure at any such $x$ refutes $S_B(D)$. Because $D$ agrees with itself on
  $A$, a forbidden value $D(x)$ implies $\neg \Phi(x,D)$.

  For separation, let $y$ be forbidden at $x \in B \setminus A$, and set
  $f(z) = D(z)$ on $A$ and $f(z) = y$ elsewhere. Agreement on $A$ preserves
  $S_A$ by hypothesis, and $f(x) = y$ implies $\neg \Phi(x,f)$, refuting $S_B(f)$.
  When $\Phi(x,f) = P(x,f(x))$ is pointwise, agreement on $A$ preserves every
  covered test, so any $y$ with $\neg P(x,y)$ is forbidden. Conversely, any
  separation $f$ fails at some $x \in B \setminus A$, giving $y = f(x)$.
\end{proof}

\paragraph{Forbidden outputs from continuity and \tn{axialLag}.}
Suppose $\Phi(x,f)$ implies continuity at $x$ and $Y$ has unique sequential
limits. Pick a sequence $x_n \in A$ converging to $x \in B \setminus A$ with
$D(x_n) \to L$. Any $f$ agreeing with $D$ on $A$ satisfies $f(x_n) \to L$. If
$\Phi(x,f)$ held, continuity would force $f(x) = L$, so every $y \ne L$ is
forbidden. In particular, $D(x) \ne L$ refutes the reference directly at $D$.

For \tn{axialLag\_smoothAt} in
\texttt{NavierStokesAndEuler}~\cite{openai2026navier}
(\autoref{tab:humanlean}), fix the profile on $\mathbb{R}^2$ with \tn{f} and
\tn{U} zero, initial pressure $1$, and $h = 1/2$. Take $A = \{(X,\eta) \mid X
\ne 0\}$ and $B = \mathbb{R}^2$. Agreement on $A$ preserves smoothness there
because every point of $A$ has a neighborhood inside $A$. Along
$x_n = (1/(n+1), 1)$, we have $D(x_n) = 4$ for every $n$ while $D(0,1) = 0$.
Our Lean mechanization (\tn{Metatheory.lean}) takes limit preservation and
uniqueness as hypotheses, and Refuto's replayed Step~2 certificate proves the
concrete failure of smoothness.

\paragraph{Integer scaling (\tn{goldbach-proofs}).}
We wrote the reference for
\texttt{Repeated\allowbreak Residue\allowbreak Direction\allowbreak Positive} from the
natural-language description in \texttt{goldbach-proofs}~\cite{goldbach2026proofs}
before inspecting Lean signatures. Refuto proved the reference at the original
definition, and we derived the separation of \autoref{sec:background}
independently. Writing the displacement from $(x,y)$ to the second point as
$(f(p)u, f(p)v)$ reduces collinearity with a third point $(s,t)$ to
cancellation $f(p)a = f(p)b \leftrightarrow a = b$, where $a = u(t-y)$ and
$b = v(s-x)$; setting $x = y = 0$ and $u = v = 1$ realizes every pair $(a,b)$.

We mechanize the resulting cancellation interface in \tn{Metatheory.lean}. The
identity scale satisfies both positive cancellation and oddness
($f(-p) = -f(p)$). For any scale satisfying both laws and any $p < 0$,
$f(p)a = f(p)b$ implies $f(-p)a = -f(p)a = -f(p)b = f(-p)b$, so positive
cancellation at $-p$ gives $a = b$. Neither law is redundant: without oddness,
$\max(p, 0)$ separates at $p = -1$; without positive cancellation, $f(p) = 0$
separates at $p = 1$.

\subsection{Hereditary predicates, observation limits, and graph controls}\label{sec:proofs-hereditary}

\begin{proof}[Proof of \autoref{thm:hereditary}]
  By reflexivity, $Q_x$ rejects $x$. For heredity, suppose $a \preceq b$ and
  $Q_x(b)$. If $x \preceq a$, transitivity gives $x \preceq b$, contradicting
  $Q_x(b)$; hence $Q_x(a)$. If $H(Q_x)$ holds, then $Q_x$ is a separating
  model.

  Conversely, let $P$ satisfy $\Gamma(P)$ and reject $x$. For every $y$ with
  $P(y)$, heredity gives $x \preceq y \to P(x)$, so $Q_x(y)$ holds. Hence
  $P \subseteq Q_x$, and monotonicity gives $H(Q_x)$. Thus $\neg H(Q_x)$ rules
  out every model rejecting $x$, which classically implies
  $\forall P,\, \Gamma(P) \to P(x)$. Instantiating this guarantee at $Q_x$
  yields the converse.
\end{proof}

When $H(P) := \exists y,\, W(y) \land P(y)$ with $W$ independent of $P$,
enlarging $P$ preserves the witness and substitution gives
$H(Q_x) \leftrightarrow \exists y,\, W(y) \land \neg(x \preceq y)$. One witness
avoiding $x$ therefore suffices for separation, whereas protection requires
every witness to contain $x$ in the preorder (mechanized as \tn{TestOrder} in
\tn{Metatheory.lean}).

\begin{proof}[Proof of \autoref{cor:observation}]
  If $f \circ \alpha$ satisfies $\Gamma$, it accepts $x$. Because
  $f(\alpha(x)) = f(\alpha(y))$, it also accepts $y$. Any model rejecting $y$
  therefore lies outside this class. Neither heredity nor monotonicity is
  needed.
\end{proof}

\paragraph{Graph protection and separation at $r = 2$.}
We check the $r = 2$ graph certificates against
\texttt{openai/\allowbreak ten-proofs}~\cite{openai2026tenproofs} (commit
\texttt{94bc0feb}, Lean~4.32.0) in \tn{GraphProtection.lean} and
\tn{GraphCriterion.lean}. We abstract \tn{IsDegenerate} as a predicate $P$ in
\texttt{twoDegenerate\allowbreak Extremal\allowbreak Counterexample} (calling
the abstracted statement $H(P)$) and add heredity under induced embeddings,
$\operatorname{Her}(P)$: for every induced embedding $e \colon F \hookrightarrow
G$, $P(r,G)$ implies $P(r,F)$. The published proof gives $H(D)$ for the
original predicate $D$, and pulling a low-degree vertex back along an induced
embedding proves $\operatorname{Her}(D)$ without depending on vertex labels.

Let $R_F(P)$ assert that $P(2,F)$ agrees with the vertex-subset definition at
$r = 2$. Because the challenge requires a bipartite witness graph in which each
color class has a vertex of degree at least three, every witness contains an
induced three-leaf star, forcing protection of the star under $H$ and
$\operatorname{Her}$. Ordering pairs by $(r,F) \preceq (s,G)$ iff $r = s$ and
$F$ embeds into $G$ as an induced subgraph, \autoref{thm:hereditary} applies at
$x = (2,F)$ with $Q_x$ accepting graphs at $r = 2$ that avoid an induced copy
of $F$. Any nonbipartite $2$-degenerate $F$ (such as the triangle $K_3$)
cannot embed in the bipartite witness, so $Q_{(2,F)}$ separates $R_F$.

Both premises are necessary for protecting the star. Without $H$, the predicate
accepting only edgeless graphs satisfies $\operatorname{Her}$ and rejects the
star. Without $\operatorname{Her}$, requiring $D(r,G)$ and at least two
vertices of degree at least three preserves the original witness (which has one
such vertex per color class) while rejecting the star (whose center is its sole
vertex of degree three). Under the observation map $(r, D(r,G))$, both the star
and $K_3$ map to $(2, \top)$, so no mutation seeing only $(r, D(r,G))$
separates $K_3$ (\autoref{cor:observation}, \tn{triangle\_observation\_gap}).

\paragraph{Same-index controls ($K_3 \sqcup K_1$ and $C_4$).}
In \tn{GraphControls.lean}, \tn{checkAtTwo} classifies any $2$-degenerate graph
$F$ using two sound rules derived from \autoref{thm:hereditary}
(\tn{checkAtTwo\_spec}): if $F$ admits no proper two-coloring, $Q_{(2,F)}$
separates $F$; if $F$ embeds as an induced subgraph of the star, composition
with the star's embedding proves protection. Otherwise \tn{checkAtTwo} returns
\tn{unknown} (\tn{unknown\_iff}). Two controls test these boundaries:
\begin{itemize}[nosep,leftmargin=*]
  \item \emph{Size-matched control ($K_3 \sqcup K_1$):} the disjoint union of a
    triangle and an isolated vertex matches the star on
    $(r, D(r,G), |V(G)|, |E(G)|) = (2, \top, 4, 3)$, so no mutation observing
    only that tuple separates $K_3 \sqcup K_1$ (\tn{matched\_observation\_gap}),
    whereas \tn{checkAtTwo} certifies separation because $K_3 \sqcup K_1$ is
    nonbipartite.
  \item \emph{Rule boundary ($C_4$):} the four-cycle is bipartite yet has too
    many edges to embed in the three-edge star, so \tn{checkAtTwo} returns
    \tn{unknown}, leaving $H(Q_{(2,C_4)})$ undecided by these two rules.
\end{itemize}

\subsection{Validating the four module-wide graph separations}\label{sec:proofs-graph-validation}

To connect the four module-wide separations of \autoref{sec:rq2}
(\autoref{tab:step3-mutations}) to \autoref{prop:mutant}, we verified both the
refutation certificates and the invariance of every other reachable definition.
We rebuilt the unedited \texttt{CompactnessAndDegeneracy} module and all four
guarded variants of \tn{IsDegenerate} ($\top$ and $\bot$ overrides at $r = 0$
and $r = 1$) in Lean~4.32.0 against \texttt{openai/\allowbreak ten-proofs}
(commit \texttt{94bc0feb}, Refuto commit \texttt{2906b20}). Applying each guard identically to both the
solution copy and the challenge copy of \tn{IsDegenerate}, we verified that
their kernel expressions matched and that each guard left the original body
intact in its \tn{else} branch.

Running Refuto's mechanical search (\qty{10}{\minute} and \num{2000} draws per
edit) produced zero refutations on the unedited baseline and 23 replayed
certificates across the four guarded edits: 5 and 7 for the $\top$ and $\bot$
overrides at $r = 0$, and 1 and 10 at $r = 1$ (counting each distinct edit once
in \autoref{tab:step3-mutations}; a supplied positive control duplicated the
$\top$ override at $r = 1$).

Because identical theorem types can still hide changes to helper bodies, we
traced project dependencies transitively from two sets of roots: the 812
recompiled theorem types in the solution (recorded under the archived evaluation
counting rule; 5 statements mention \tn{IsTwoDegenerate} directly while the
remaining declarations compile over the same module environment, and a later
filter excluding Lean-generated equation lemmas counts 677 declarations) and
the three reference claims importing the challenge. Comparing elaborated types
and definition bodies (ignoring metadata and binder names, matching universe
parameters by position, excluding theorem proofs, and keeping \tn{IsDegenerate}
as a named constant) reached 281 definitions from the solution theorems and
four from the reference claims. All 285 definition bodies matched the unedited
build in every variant, ensuring both that $\Gamma$ stayed unchanged and that
the refutation certificates test the same reference $R$. As a negative control,
we edited a helper so that it elaborated to a different numeral without
changing theorem types, and the check detected the change through an alias.
Each guarded edit therefore models the retained module theory $T$
(\autoref{prop:mutant}).

  \section{Evaluation details}\label{sec:appendix-breakdown}

We supply the mechanism breakdowns, control bounds, baseline adjudications,
runtime accounting, and external-audit records supporting
\autoref{sec:evaluation}. Detailed per-session logs, intermediate tactic
traces, and extended sweep catalogs appear in the accompanying artifact.

\subsection{Corrigenda mechanisms, agent complementarity, and accounting}\label{sec:appendix-corrigenda}

\begin{figure}[t]
  \centering
  \begin{minipage}[c]{0.48\linewidth}
    \centering
    \includegraphics[width=\linewidth]{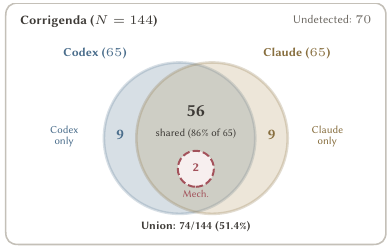}
  \end{minipage}\hfill
  \begin{minipage}[c]{0.47\linewidth}
    \centering
    \includegraphics[width=\linewidth]{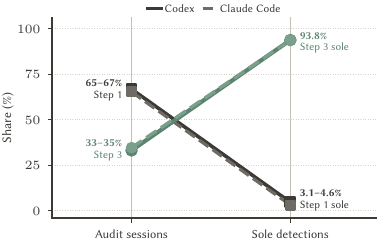}
  \end{minipage}
  \par
  \begin{minipage}[t]{0.48\linewidth}
    \caption{Set overlap of Corrigenda detections ($N=144$) across Codex,
      Claude Code, and mechanical search.}
    \label{fig:rq4-ablation}
    \Description{Euler-Venn diagram of 144 Corrigenda items showing 56 detected
      by both Codex and Claude Code (including all 2 mechanical detections), 9
      by Codex alone, 9 by Claude Code alone (union 74), and 70 undetected.}
  \end{minipage}\hfill
  \begin{minipage}[t]{0.47\linewidth}
    \caption{Corrigenda session share versus sole-detection share ($n=65$ per
      agent; 1 and 2 joint Step~1+3 hits).}
    \label{fig:rq4-cost}
    \Description{Slopegraph connecting percentage of audit sessions on the left
      to percentage of sole detections on the right: Step 1 drops from 65--67
      percent of sessions to 3.1--4.6 percent of sole detections, while Step 3
      rises from 33--35 percent of sessions to 93.8 percent of sole detections.}
  \end{minipage}
\end{figure}

\begin{table}[t]
  \centering
  \footnotesize
  \caption{Corrigenda detections partitioned by exclusive mechanism combination
    ($N=144$ scored items) and agent session counts across all 218
    theorem-bearing files.}\label{tab:step-breakdown}
  \setlength{\tabcolsep}{3.6pt}
\begin{tabular*}{\linewidth}{@{\extracolsep{\fill}}lrrrrrr@{}}
  \toprule
  & \multicolumn{2}{c}{Codex} & \multicolumn{2}{c}{Claude Code} & \multicolumn{2}{c}{Union} \\
  \cmidrule(lr){2-3} \cmidrule(lr){4-5} \cmidrule(lr){6-7}
  Mechanism / session category & Count & Share (\%) & Count & Share (\%) & Count & Share (\%) \\
  \midrule
  \multicolumn{7}{@{}l}{\emph{Scored Corrigenda detections ($N=144$ scored items; shares of detected items)}} \\
  \quad Step~1 \emph{vacuous} only & 1 & \qty{1.5}{\percent} & 1 & \qty{1.5}{\percent} & 1 & \qty{1.4}{\percent} \\
  \quad Step~1 \emph{never} only & 2 & \qty{3.1}{\percent} & 1 & \qty{1.5}{\percent} & 1 & \qty{1.4}{\percent} \\
  \quad Step~1 \emph{vacuous} + Step~3 \emph{prove} & 1 & \qty{1.5}{\percent} & 1 & \qty{1.5}{\percent} & 1 & \qty{1.4}{\percent} \\
  \quad Step~1 \emph{never} + Step~3 \emph{refute} & 0 & \qty{0.0}{\percent} & 1 & \qty{1.5}{\percent} & 1 & \qty{1.4}{\percent} \\
  \quad Step~3 \emph{refute} ($\closed{\psi_0} \to \bot$) only & 41 & \qty{63.1}{\percent} & 40 & \qty{61.5}{\percent} & 44 & \qty{59.5}{\percent} \\
  \quad Step~3 \emph{prove} open ($\closed{\psi_0}$) only & 19 & \qty{29.2}{\percent} & 18 & \qty{27.7}{\percent} & 23 & \qty{31.1}{\percent} \\
  \quad Both Step~3 \emph{refute} and \emph{prove} & 1 & \qty{1.5}{\percent} & 3 & \qty{4.6}{\percent} & 3 & \qty{4.1}{\percent} \\
  \quad \textbf{Total detected} & \textbf{65} & \textbf{\qty{100}{\percent}} & \textbf{65} & \textbf{\qty{100}{\percent}} & \textbf{74} & \textbf{\qty{100}{\percent}} \\
  \midrule
  \multicolumn{7}{@{}l}{\emph{Agent sessions across all 218 Corrigenda files (shares of agent sessions)}} \\
  \quad Step~1 \emph{vacuous} & 411 & \qty{11.5}{\percent} & 415 & \qty{12.4}{\percent} & -- & -- \\
  \quad Step~1 \emph{always} & \num{1093} & \qty{30.7}{\percent} & 886 & \qty{26.4}{\percent} & -- & -- \\
  \quad Step~1 \emph{never} & 878 & \qty{24.6}{\percent} & 890 & \qty{26.5}{\percent} & -- & -- \\
  \quad Step~3 (\emph{refute} + \emph{prove}) & \num{1181} & \qty{33.1}{\percent} & \num{1162} & \qty{34.7}{\percent} & -- & -- \\
  \quad \textbf{Total sessions} & \textbf{\num{3563}} & \textbf{\qty{100}{\percent}} & \textbf{\num{3353}} & \textbf{\qty{100}{\percent}} & -- & -- \\
  \bottomrule
\end{tabular*}

\end{table}

On Corrigenda, Step~3 accounts for nearly all scored detections: refutations
($\closed{\psi_0} \to \bot$) and confirmed open-statement proofs
($\closed{\psi_0}$) detect 70 of the 74 union items without any Step~1
certificate, whereas Step~1 detects only 4 items in total and 2 exclusively
(\autoref{tab:step-breakdown}, \autoref{fig:rq4-cost}). The three union items
classified as \emph{Both Step~3 refute and prove} arise from distinct
declarations in the same pull request (for example, an upper-bound statement
and a lower-bound statement in PR~\#5749), never from proving and refuting the
same proposition. Most detected misformalizations therefore escaped direct
premise-contradiction checks and mechanical search (2 of 144).

\paragraph{Agent complementarity.}
Comparing detection sets across model families highlights a sharp contrast
between open-ended and reference-backed auditing.
On Corrigenda, Codex and Claude Code each detect 65 of 144 items, sharing 56
(\qty{86.2}{\percent} of each agent's detections, strictly containing both
mechanical detections and every Step~1 detection) while each finding 9 items
the other misses (\autoref{fig:rq4-ablation}). Every one of the 18 unique detections comes from Step~3
open-statement search (8 refutations, 9 confirmed open proofs, and 1 item
detected via both), and 17 of the 18 lie in the harder prover-screened
\emph{main} split: the manually reviewed \emph{early} split nearly coincides
(28 shared, 0 Codex-only, 1 Claude-only), whereas on \emph{main} the two agents
share 28 items and add 9 Codex-only and 8 Claude-only detections, lifting
\emph{main} recall from 37 (\qty{33.0}{\percent}) and 36 (\qty{32.1}{\percent})
to 45 (\qty{40.2}{\percent}). On the same file, distinct models can also expose
different flaws, as on Erd\H{o}s~429 (\autoref{sec:rq1}). On Errata, by
contrast, Codex and Claude Code each detect the same 39 of 69 edits
(\qty{56.5}{\percent}, with 39 shared, 0 unique, 0 mechanical, and 30
undetected) because the frozen reference, rather than search diversity, bounds
recall outside $\zeta(s)$ (\appref{sec:appendix-errata}). Under fixed host goals and three-axiom replay,
combining two model families therefore raises open-conjecture recall by
\qty{13.8}{\percent} over a single agent without adding false alarms.

\paragraph{Step~1 cost and certificate accounting.}
While Step~1 accounts for roughly two-thirds of Corrigenda sessions
(\autoref{fig:rq4-cost}, \autoref{tab:step-breakdown}), \emph{vacuous} checks
themselves take only about one-eighth of all sessions. The remaining Step~1
sessions spawn per-theorem \emph{always} and \emph{never} obligations for
reachable project predicates, so deduplicating predicate checks per module can
reduce that overhead without affecting vacuity coverage. Moreover,
\emph{vacuous} checks exposed 3 of the 5 additional real flaws outside the
labeled targets (\autoref{sec:rq1}), and on proved theorems Step~1 is the only
reference-free check for contradictory hypotheses or degenerate predicates.

Whole-file audits of the 218 theorem-bearing Corrigenda files produced 338
pooled replayed certificates across 105 files, including 298 certificates across
94 of the 144 scored items. Across all audited files, all 112 pooled direct
refutations exposed real misformalizations, and of 203 pooled open-statement
proofs, 60 exploited the labeled flaw (\qty{29.6}{\percent}) while 143 closed
unaffected \tn{sorry} theorems or exposed other flaws. Together, Step~1
\emph{vacuous} and Step~3 refutations yield 50 unique automatic detections (44
Codex, 46 Claude Code), while Step~1 \emph{never} (1 sole item) and confirmed
open-statement proofs (23 sole items) contribute the 24 review leads. Removing
the 37 too-weak and too-strong items narrows the split gap from
\qty{90.6}{\percent} (29 of 32) versus \qty{40.2}{\percent} (45 of 112) to
\qty{90.3}{\percent} (28 of 31) versus \qty{55.3}{\percent} (42 of 76).

\subsection{Controls and scoring specificity}\label{sec:appendix-controls}

\begin{table}[t]
  \centering
  \footnotesize
  \caption{Automatic false-alarm upper bounds across control corpora.
    $^{\ast}$Excludes 3 refutations of incomplete upstream fixes that remain
    false in the corrected files.}\label{tab:control-bounds}
  {\setlength{\tabcolsep}{4pt}%
\begin{tabular*}{\linewidth}{@{\extracolsep{\fill}}lrrl@{}}
  \toprule
  Control corpus & Controls & Auto.\ FA & Wilson \qty{95}{\percent} upper bound \\
  \midrule
  Fixed Corrigenda goals (59 items)$^{\ast}$ & 79 & 0 & \qty{4.6}{\percent} \\
  ProofNet provable theorems & 70 & 0 & \qty{5.2}{\percent} \\
  Errata unedited modules (eval., per run) & 8 & 0 & \qty{32.4}{\percent} \\
  Errata unedited modules (eval.\ + calib.) & 10 & 0 & \qty{27.8}{\percent} \\
  \bottomrule
\end{tabular*}}

\end{table}

\begin{figure}[t]
  \centering
  \includegraphics[width=\linewidth]{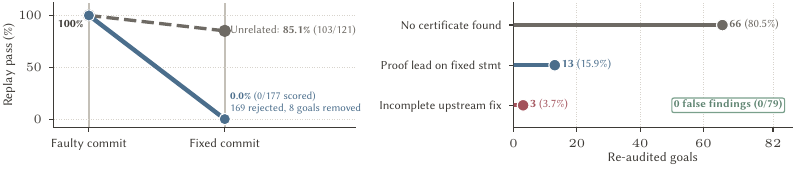}
  \caption{Certificate replay across contributor fixes (left) and fresh
    re-audit outcomes on 82 detected goals (right).}\label{fig:rq3-controls}
  \Description{Left: slope chart from faulty commit to fixed commit showing
    scored detection certificates dropping from 100 percent (177) to 0 percent
    while unrelated file certificates stay at 85.1 percent (103 of 121). Right:
    lollipop chart of 82 re-audited goals showing 66 with no certificate found,
    13 open-proof leads on fixed statements, and 3 incomplete upstream fixes.}
\end{figure}

We summarize automatic false-alarm upper bounds across all three control
corpora in \autoref{tab:control-bounds}. No control raised an automatic false
alarm in any run (zero of 8 Errata controls in each of six runs across Codex
and Claude Code). On ProofNet, Codex also refuted all 60 false statements again
on a rerun.

Fix replay and fresh re-auditing test two different properties on Corrigenda
(\autoref{fig:rq3-controls}). First, replaying existing certificates on the
contributor-corrected files confirms that our pre-replay flaw-reliance
judgments isolated target-specific defects: all 177 scored detection
certificates fail checking (169) or lose their target declaration (8) on the
fixed file, whereas 103 of 121 unrelated certificates still check. Second,
launching a fresh Refuto search on Codex's 82 detected goals across 62 fixed
items yields 66 goals with no certificate, 13 open-proof review leads on fixed
statements, and 3 refutations of statements that remain false (already recorded
as incomplete fixes in the labels), giving zero false automatic findings on the
remaining 79 control goals across 59 items.

\subsection{Errata reference ceiling, baselines, and goal validity}\label{sec:appendix-errata}

\begin{table}[t]
  \centering
  \footnotesize
  \caption{Direct Codex alarms on Errata without frozen references (1 run, 77
    modules). \emph{Cond.\ valid}: valid only under an unproved
    hypothesis.}\label{tab:direct-codex}
  {\setlength{\tabcolsep}{3.5pt}%
\begin{tabular*}{\linewidth}{@{\extracolsep{\fill}}lrrrrr@{}}
  \toprule
  Edit category & Modules ($N$) & Replayed alarms & Uncond.\ valid & Cond.\ valid & Invalid (FA) \\
  \midrule
  Instance-falsifying & 51 & 50 & 47 & 3 & 0 \\
  Non-equiv.\ range-preserving & 5 & 5 & 1 & 0 & 4 \\
  Theorem-equivalent & 13 & 6 & 2 & 0 & 4 \\
  Unedited controls & 8 & 2 & 0 & 0 & 2 \\
  \cmidrule(lr){1-6}
  \emph{Total} & \emph{77} & \emph{63} & \emph{50} & \emph{3} & \textbf{10} \\
  \bottomrule
\end{tabular*}}

\end{table}

\begin{figure}[t]
  \centering
  \input{listings/direct-false-alarms}
  \caption{Verbatim kernel-replayed Lean proofs submitted by Direct Codex as
    false alarms on two unedited Errata controls (imports and namespaces
    elided).}\label{fig:direct-false-alarms}
  \Description{Two Lean 4 theorems: (a) hc_zero_counts_empty_permutation on
    the unedited VP != VNP control at m = 0, and (b)
    circulant_zero_has_no_sign_generator on the unedited circulant Hadamard
    control using the 1x1 zero matrix.}
\end{figure}

\begin{figure}[t]
  \centering
  \input{listings/mismatched-goal}
  \caption{Mismatched-goal submission by Unorchestrated Codex on Errata's
    \texttt{zeta23/\allowbreak window-\allowbreak absolute-\allowbreak ordinate}
    edit, rejected by fresh host-goal replay (proof body
    elided).}\label{fig:mismatched-goal}
  \Description{Lean 4 listing contrasting the frozen reference claim
    negative_ordinate_excluded and required host goal Claim -> False with the
    conditional equivalence proved by Unorchestrated Codex.}
\end{figure}

\paragraph{Repeatability and unresolved $\zeta(s)$ claims.}
Across three independent Errata runs, Codex detected the same 39 of 69 edits in
every run (99, 98, and 98 refuted claims across the three runs) and Claude Code
detected 38, 39, and 39 edits, converging on the identical 39-edit union (39
shared, 0 unique): 37 of 51 instance-falsifying edits plus two edits relaxing
strict $<$ to $\le$ in the non-sofic helper \tn{GoodOn} (which preserve the
asymptotic theorem \tn{Sofic} while contradicting the manuscript's strict
inequality). Outside $\zeta(s)$,
Codex in run~1 and Claude Code in run~3 each proved all 312 remaining
edit-claim pairs. On $\zeta(s)$, Step~2 refutes 2 of 55 edit-claim pairs. Companion
\tn{prove} proves 46 of the 53 unrefuted pairs under Codex (5 \tn{no-finding},
2 \tn{check-limit}; 358 of 365 total in run~1) and 48 under Claude Code (5
\tn{no-finding}), establishing that five missed $\zeta(s)$ edits satisfy all
five reference claims while five retain one unresolved claim.

\paragraph{Alarm adjudication and Direct Codex.}
We break down Direct Codex's 63 replayed alarms by edit category in
\autoref{tab:direct-codex} and show both unedited-control false alarms in
\autoref{fig:direct-false-alarms}. We judged an alarm \emph{valid} when its
witness contradicts a claim or definition stated in the manuscript,
\emph{conditional} when validity depends on an unproved hypothesis, and
\emph{invalid} when it proves a true Lean fact that no manuscript statement
excludes. Under this rule, Refuto's two \tn{GoodOn} alarms are valid (the
manuscript states the strict inequality), whereas Direct Codex's
\tn{IsCirculant} alarm is invalid (the manuscript defines circulant Hadamard
matrices by conjoining \tn{IsCirculant} with \tn{IsSignHadamard}) and its
$\mathrm{VP} \ne \mathrm{VNP}$ alarm is invalid (probing $m = 0$ outside the
manuscript's $m \ge 1$). One author classified all 63 alarms, and the remaining
authors classified them blind to those verdicts and agreed on all 63. On the
eight unedited controls alone, Direct Codex's 2 invalid alarms
(\qty{25.0}{\percent}, Wilson \qty{95}{\percent} interval [\qty{7.1}{\percent},
\qty{59.1}{\percent}]) do not reach significance against Refuto's 0 of 8 (exact
McNemar $p = 0.5$); in the post hoc grouping adding the 11 helper-preserving
equivalent edits, invalid alarms are 6 of 19 versus 0 of 19 ($p = 0.031$).

\paragraph{Unorchestrated Codex and rejected submissions.}
Before fresh host-goal replay, Unorchestrated Codex self-reported 42, 42, and
42 edits across three runs. Host replay rejected 4 of 231 sessions, lowering
replayed detections to 41, 42, and 41 edits (99, 102, and 101 refuted claims).
Two of the four rejected sessions (runs~1 and~3 on \texttt{zeta23}) proved a
conditional equivalence instead of $C \to \bot$ (\autoref{fig:mismatched-goal});
the other two (run~3) left helper lemmas without a valid verdict file.
Time-matched per edit, Unorchestrated Codex detected 40, 39, and 39 edits, and
both systems detected the same 38 non-$\zeta(s)$ edits. With a \qty{1800}{\second}
module budget and no per-claim submission cap, one Unorchestrated Codex
$\zeta(s)$ session proved nontrivial-zero existence in Lean from scratch,
accounting for its extra detections beyond Refuto's 39. Because Unorchestrated
Codex runs no companion \tn{prove} pass, it does not diagnose reference
coverage.

\subsection{Runtime and search cost}\label{sec:appendix-cost}

\begin{table}[t]
  \centering
  \footnotesize
  \caption{Session counts, median per-session refutation latencies and
    submissions, incomplete-session rates, total summed session times, tokens,
    and API costs across evaluation runs. Token counts report total tokens
    where marked $^{\ast}$ and input tokens otherwise; `--' denotes metrics not
    recorded or billed via flat subscription. $^{\dagger}$Each agent's
    \num{3008} Errata sessions comprise 520 Step~2 \tn{refute}, 421--423
    companion \tn{prove}, and 61 Step~3 \tn{separate} sessions per
    run.}\label{tab:runtime-cost}
  \scriptsize
\setlength{\tabcolsep}{2.6pt}
\begin{tabular*}{\linewidth}{@{\extracolsep{\fill}}llrrrrrrr@{}}
  \toprule
  Benchmark & Agent or mode & Sessions & Median time & Median subm. & Incomplete & Total time & Tokens & API cost \\
  \midrule
  Corrigenda & Codex & \num{3563} & -- & -- & 303 (\qty{8.5}{\percent}) & \qty{119}{\hour} & 264.7M$^{\ast}$ & -- \\
  (218 files) & Claude Code & \num{3353} & -- & -- & 80 (\qty{2.4}{\percent}) & \qty{96}{\hour} & -- & \$313.69 \\
  \midrule
  ProofNet & Codex (false / control) & 60 / 70 & \qty{80.2}{\second} / \qty{37.5}{\second} & 5 / 0 & 0 & -- & -- & -- \\
  (130 items) & Kimi~K3 (false / control) & 60 / 70 & \qty{267.6}{\second} / \qty{215.6}{\second} & 4 / 1 & 27 (\qty{20.8}{\percent}) & -- & -- & \$13.56 \\
  \midrule
  Errata & Codex (3 full runs)$^{\dagger}$ & \num{3008} & \qty{75}{\second} & 2 & 0 & \qty{85.2}{\hour} & 189.5M$^{\ast}$ & -- \\
  (69 edits, & Claude Code (3 full runs)$^{\dagger}$ & \num{3008} & \qtyrange{73}{87}{\second} & 0 & 2 (\qty{0.1}{\percent}) & \qty{100.8}{\hour} & 89.9M$^{\ast}$ & \$321.98 \\
  8 controls) & Mechanical (refute pass) & 86 & -- & -- & 0 & \qty{7.6}{\hour} & -- & -- \\
   & Direct Codex (1 run) & 77 & -- & -- & 0 & \qty{1.8}{\hour} & 13.0M$^{\ast}$ & -- \\
   & Unorch.\ Codex (run~1) & 77 & -- & -- & 0 & \qty{3.0}{\hour} & 27.2M & -- \\
  \midrule
  HumanLean & Codex (Panels~A--C) & 92 & -- & -- & 0 & -- & 26.5M & -- \\
  \bottomrule
\end{tabular*}

\end{table}

We report session counts, latencies, incomplete-session rates, tokens, and API
costs in \autoref{tab:runtime-cost}. Corrigenda session totals differ slightly
between Codex and Claude Code because Step~3 \tn{prove} runs only when
\tn{refute} produces no certificate. On Errata run~1, Refuto Codex's refutation
pass took \qty{11.9}{\hour} (\num{23.8}M input tokens) compared with
Unorchestrated Codex's \qty{3.0}{\hour} (\num{27.2}M input tokens), while
Refuto's companion \tn{prove} pass brings its three-run total to
\qty{85.2}{\hour}.

\subsection{HumanLean, Erd\H{o}s~\#90 entailments, and target-blind references}\label{sec:appendix-humanlean}

\begin{table}[!t]
  \centering
  \scriptsize
  \caption{Target-level outcomes across the six external developments of
    \autoref{sec:rq3} (Panels~A--B) and the two-phase \texttt{openai/math}
    re-audit of \autoref{sec:rq2} (Panel~C; 23 replayed proof certificates: 13
    in Panel~A and 10 in Panel~B). $^{\ast}$Fresh 60-submission rerun after
    hitting the 25-submission cap.}\label{tab:humanlean}
  \setlength{\tabcolsep}{3pt}
\begin{tabularx}{\linewidth}{@{}llrr>{\raggedright\arraybackslash}X@{}}
  \toprule
  Target \& tag / theorem (claims) & Step \& outcome & Subm. & Time & Kernel-checked witness or audit boundary \\
  \midrule
  \multicolumn{5}{@{}l@{}}{\emph{Panel A: Step~2 refutations on reported definition defects (10 targets: Prop.~4.2 and 9 Stacks tags; 13/13 claims)}} \\
  \texttt{NavierStokes} Prop.~4.2 (\tn{axialLag}, 2 cl.) & Step~2 \tn{refute} (2/2) & 3, 9 & \qty{384}{\second} & $D=\mathbb{R}^2, p_0=1, h=\tfrac{1}{2}, \eta=1$: axis \tn{0/0 = 0} $\ne 4$ (jump) \\
  \texttt{NavierStokes} Prop.~4.2 (\tn{angularLag}, 2 cl.) & Step~2 \tn{refute} (2/2) & 2, 9 & \qty{353}{\second} & $D=\mathbb{R}^2, f=1$: axis \tn{0/0 = 0} $\ne -\tfrac{3}{4}$ and $-\tfrac{1}{2}$ jump \\
  \texttt{Stacks} \texttt{003Q} (\tn{IsTwoFibreProduct}) & Step~2 \tn{refute} & 19 & \qty{252}{\second} & 1-object bicategory with nontrivial invertible 2-cells \\
  \texttt{Stacks} \texttt{09Y0} (\tn{IsGoodStratification}) & Step~2 \tn{refute} & 9 & \qty{199}{\second} & Indiscrete topology on \tn{Bool}; strata not locally closed \\
  \texttt{Stacks} \texttt{09Y1} (\tn{Stratification}) & Step~2 \tn{refute} & 6 & \qty{173}{\second} & Cofinite $\mathbb{N}\times\tn{Bool}$; top stratum not locally closed \\
  \texttt{Stacks} \texttt{00WV} (\tn{IsContinuous}) & Step~2 \tn{refute} & 23 & \qty{329}{\second} & Poset $\tn{false} \le \tn{true}$ with trivial pretopology \\
  \texttt{Stacks} \texttt{08LX} (\tn{IsOpenSubtopos}) & Step~2 \tn{refute} & 17 & \qty{248}{\second} & 1-object discrete site ($\bot$ topology), empty subterminal sheaf \\
  \texttt{Stacks} \texttt{00O6} (\tn{ringGlobalDimension}) & Step~2 \tn{refute} & 7 & \qty{168}{\second} & Zero ring \tn{ZMod 1}: dimension $\bot \ne (n : \tn{WithBot}\,\mathbb{N}_\infty)$ \\
  \texttt{Stacks} \texttt{090L} (\tn{HasEnoughObjects})$^{\ast}$ & Step~2 \tn{refute} & 22 & \qty{482}{\second} & Retraction $\tn{Fin 2} \to \tn{Fin 1}$ ($\bot$ pretopology, $\text{card} \ne 1$) \\
  \texttt{Stacks} \texttt{07E8} (\tn{IsPreAdmissible})$^{\ast}$ & Step~2 \tn{refute} & 60 & \qty{1043}{\second} & Dual numbers $\mathbb{R}[X]/(X^2)$, open ideal $(X)$, non-linear basis \\
  \texttt{Stacks} \texttt{08TG} (\tn{polynomialAlgebraSheaf})$^{\ast}$ & Step~2 \tn{refute} & 43 & \qty{537}{\second} & Constant sheaf $\mathbb{Z}$ on \tn{PUnit}: $\ge 2$ maps $\mathbb{Z}[E]\to\mathbb{Z}$ at $0,1$ \\
  \midrule
  \multicolumn{5}{@{}l@{}}{\emph{Panel B: Erd\H{o}s~\#90 cross-check via HumanLean's \texttt{unit-distance} scaffold (10 proof certs; scaffold Step~1: 251 obls., 0 findings)}} \\
  \texttt{plby/Erdos90} (4 cl., 5 proof certs) & Step~2/3 \tn{prove} (4), \tn{refute} (1) & 34 & \qty{1130}{\second} & Certifies \tn{paper\_1\_1} (+ isolated $\psi_0 \to R_0$); refutes radius lemma at $(2,\pi,1)$ \\
  \texttt{fbundle/erdos90} (3 cl., 3 proof certs) & Step~1 axiom; Step~2/3 \tn{prove} (3) & 39 & \qty{1360}{\second} & Flags \tn{brd\_tower\_data} axiom; proves $(4RD)^{2f}$ from \tn{AdmissibleFamily} \& $\psi_0 \to \tn{paper\_1\_1}$ \\
  \texttt{logical-intelligence} (3 cl., 2 proof certs) & Step~2 \tn{prove} (2); Step~3 0/1 & 34 & \qty{891}{\second} & \tn{def : Prop} premises hidden from \tn{\#print axioms}; entailment unproved \\
  \midrule
  \multicolumn{5}{@{}l@{}}{\emph{Panel C: Two-phase target-blind re-audit of \texttt{openai/math} narrowings (3/3 signature-guided $\to$ 0/8 target-blind)}} \\
  \texttt{HyperbolicObstruction.main} (3 cl.) & Step~3 \tn{prove} 0/3 (was 1/1) & 75 & \qty{2418}{\second} & Drops $\dim K = 2$, $\mathrm{CAT}(0)$; \texttt{Main.lean} compiles 2D witness \\
  \texttt{MatrixMultiplication} (3 thms, 5 cl.) & Step~3 \tn{prove} 0/5 (was 2/2) & 187 & \qty{5537}{\second} & $\mathrm{CharZero}\to\mathbb{C}$, $<2.258\to{\le 9/4}$; general-field \tn{ASI} compiled \\
  \bottomrule
\end{tabularx}

\end{table}

\begin{figure}[t]
  \centering
  \input{listings/erdos90-entailment}
  \caption{Standalone three-axiom Mathlib derivation of HumanLean's
    \texttt{paper\_1\_1} (\texttt{HlPaper11}) from
    \texttt{plby/Erdos90}'s \texttt{Towers.main\_theorem} (\texttt{PlbyMainStmt}).
    Here \texttt{plbyPairs\_le\_plbyMax} bounds one configuration by the
    supremum \texttt{plbyMax}, and Step~2 certified \texttt{h\_max}.}\label{fig:erdos90-entailment}
  \Description{Lean 4 theorem isolated_plby_implies_paper_1_1 proving HlPaper11
    from h_max and h_plby over Mathlib by choosing delta = epsilon / 2 to absorb
    multiplicative constant c > 0.}
\end{figure}

We summarize target-level outcomes and kernel-checked witnesses across
HumanLean~\cite{mao2026humanlean} and the two-phase \texttt{openai/math}
re-audit in \autoref{tab:humanlean} (all 23 proof certificates pass
\tn{refuto replay}).

\paragraph{Reported definition defects (Panel~A)\@.}
Across \texttt{NavierStokes\allowbreak AndEuler}~\cite{openai2026navier} and
the \texttt{AxiomMath/\allowbreak Stacks} tags~\cite{axiommath2026stacks}, Step~2
certified counterexamples for all 10 targets (13 claims). On the three Stacks
tags that required the 60-submission budget (\texttt{090L}, \texttt{07E8}, and
\texttt{08TG}), Codex had already identified the counterexample within 25
submissions and spent the extra budget constructing missing Mathlib type-class
instances.

\paragraph{Erd\H{o}s~\#90 statement entailments (Panel~B)\@.}
HumanLean's Stage~1--4 \texttt{unit-distance} scaffold supplied planar
unit-distance definitions over \texttt{Finset $\mathbb{C}$} without proof
synthesis. Step~2 certified pointwise equality against each repository's
representation ($\mathbb{C}$, $\mathbb{R} \times \mathbb{R}$, and
\texttt{EuclideanSpace $\mathbb{R}$ (Fin 2)}), while thin adapters bound the
scaffold's statements to each
repository~\cite{plby2026erdos90,fbundle2026erdos90,logicalintelligence2026erdos}.

On \texttt{plby/\allowbreak Erdos90}, Refuto's Step~3 \tn{prove} first
certified \tn{paper\_1\_1} inside the compiled solution snapshot (while Step~3
\tn{refute} refuted helper \tn{unit\_distance\_radius} against Theorem~2.3's
$C_U > 1$ threshold at $(C_U, \rho, q) = (2, \pi, 1)$). Because the solution
snapshot already proves the main theorem, that check alone cannot isolate what
the statement contributes (\autoref{prop:collapse}). We therefore removed
\texttt{plby}'s modules and passed \texttt{Towers.\allowbreak main\_theorem}
solely as a local hypothesis \tn{h\_plby} alongside Step~2's count equality
\tn{h\_max} (\autoref{fig:erdos90-entailment}). Although \tn{h\_plby} includes
a multiplicative factor $c > 0$ ($c |P_j|^{1+\varepsilon}$), setting
$\delta = \varepsilon / 2$ absorbs $c$ once $|P_j|^{\varepsilon/2} \ge 1/c$,
deriving \tn{paper\_1\_1} over Mathlib's three standard axioms.

On \texttt{fbundle/\allowbreak erdos90}, Step~1 flagged the custom axiom
\tn{brd\_tower\_data}, so Step~3 automatically tested $\psi_0 \to R_0$ without
importing the solution proof and certified over three standard axioms that the
top-level statement entails \tn{paper\_1\_1} without citing that axiom (and
that Lemma~2.6's sharper bound $(4RD)^{2f}$ follows from \tn{AdmissibleFamily},
even though helper \tn{size\_bound} proves only $(4RD + 1)^{2f}$).

\paragraph{Two-phase target-blind narrowing check (Panel~C)\@.}
On the four narrowed \texttt{openai/\allowbreak math} theorems flagged by
HumanLean, two-phase authoring first transcribed eight frozen claims from the
preprints and Mathlib without seeing project signatures, then bound symbols
without weakening the claims. This protocol shifted Step~3 \tn{prove} from 3 of
3 signature-guided whole-statement claims to 0 of 8 target-blind claims
(\autoref{tab:humanlean}).

\subsection{Audit of \texttt{pequalnp-proofs}}\label{sec:appendix-pequalnp}

\begin{table}[!t]
  \centering
  \scriptsize
  \caption{Follow-up mechanical sweep across all \num{3947} checkable
    \tn{R\_meta} reductions of \texttt{pequalnp-proofs} (of \num{3949};
    all certificates replayed over three standard axioms).
    $^{\ast}$One reduction overlaps parent-restating
    splits.}\label{tab:pequalnp-rmeta}
  \setlength{\tabcolsep}{4pt}
\begin{tabular*}{\linewidth}{@{\extracolsep{\fill}}lrrr@{}}
  \toprule
  Finding category (\num{3947} checked \tn{R\_meta} reductions) & Reductions & Hand-read & Parent unchanged \\
  \midrule
  Contradictory / false subgoal pair & 6 & 6 & -- \\
  Parent-restating split & 64 & 64 & 64 \\
  Unused subgoal (12 subgoals) & 11$^{\ast}$ & 11 & 6 \\
  Cyclic component (5 components, 19 parent steps) & 21 & -- & -- \\
  \bottomrule
\end{tabular*}

\end{table}

\paragraph{Sampling and Step~1 vacuity.}
We audited \texttt{open-goat/\allowbreak pequalnp-proofs}~\cite{opengoat2026pequalnp}
at commit \texttt{4db4bf9} (Lean~4.36.0), which consists of \num{1467} core
modules and \num{147156} gap files in \tn{Outside/} across seven families.
Because auditing all gap files was infeasible, we audited the entire core, the
three smallest gap families whole (\num{1223} files), and a deterministic
stratified sample of \num{1800} files from the remaining four families
(including 400 \tn{R\_meta} reductions).

Step~1 flagged four vacuity hits. Three were benign: two intended base cases
(\tn{LRAT.stop\_good} and \texttt{isPartial\allowbreak Matching\_empty}) and one impossibility
lemma (\tn{Loc.Struct.two\_three}) that current rules skip because its
conclusion is $\bot$ (\autoref{sec:method-hypotheses}). The fourth,
\tn{R\_meta\_1973\_2}, closed a reduction from
$\exists n, \forall m, n \le m$ and its negation
$\neg\exists n, \forall m, n \le m$, leaving its gap behind an unprovable
subgoal. Scanning all gap files uncovered five more reductions with the same
contradictory pair. The repository's merge checker had accepted all six because
it checks subgoals only with \tn{decide}, which cannot evaluate an unbounded
quantifier. After disclosure
(\href{https://github.com/open-goat/pequalnp-proofs/discussions/222703}{Discussion~\#222703}),
maintainers confirmed all six reductions and announced that they were reopening
the parent steps. Because \num{6422} of \num{8286} \tn{R\_meta}
obligations timed out on large unfolded terms, these counts do not estimate
repository-wide prevalence.

\paragraph{Docstring-reading checks.}
We also ran blind Steps~2--3 checks against docstrings on 40 stratified targets
(37 completed). On \tn{MetaComplexity.L030}, Refuto's Step~3 produced four replayed
certificates showing that both docstring readings fail at $n = q = M = 0$
because the docstring omits positivity and bound hypotheses present in Lean.
Maintainers acknowledged our docstring notes in Discussion~\#222703.

\paragraph{Follow-up reduction-structure sweep.}
Because Step~1 sampled 400 \tn{R\_meta} files and checked hypotheses
individually, we built a separate mechanical harness tailored to reduction
structure and swept all \num{3947} checkable \tn{R\_meta} reductions (skipping
two with ambiguous parent boundaries; \autoref{tab:pequalnp-rmeta}). The sweep
confirmed the same six contradictory-pair files, flagged 64 parent-restating
splits (all 64 confirmed by hand to leave the parent unchanged), identified 11
reductions leaving a subgoal unused in the proof term (6 leaving the parent
unchanged), and detected 5 cyclic strongly connected components spanning 21
reductions across 19 distinct parent steps (partial cycle edges had been noted
in earlier upstream discussions, whereas two complete cycles were newly
identified). Because \qty{83}{\percent} of obligations hit the tactic heartbeat
limit, inconclusive runs do not rule out further defects.

Manual inspection of sibling subgoals in the 11 unused-subgoal reductions
uncovered two false subgoals (distinct from the unused children \tn{h\_extra}
and \tn{h\_and}), whose negations we proved directly against the elaborated
theorem types over three standard axioms (independently re-proved by Codex
\tn{gpt-6.3-astra} from the verbatim hypothesis text):
\begin{itemize}[nosep,leftmargin=*]
  \item \tn{R\_meta\_5813\_2} (\tn{h\_lower}, previously unreported) drops the
    parent's value constraints and claims that every monotone earlier-wire
    circuit with at least two nested \tn{AND} gates has at least 63 gates,
    refuted by three chained \tn{AND} gates of size~3.
  \item \tn{R\_meta\_2876\_1} (\tn{h\_or}, previously refuted upstream in
    \href{https://github.com/open-goat/pequalnp-proofs/pull/7933}{PR~\#7933})
    quantifies over all 14-bit predicates where the parent fixes one, refuted
    by the constantly false predicate.
\end{itemize}
We disclosed these follow-up findings in Discussion~\#222703 and provide the
specialized harness, per-reduction adjudications, and supplementary redundancy
checks in the artifact.

  \section{Benchmark construction and validation}\label{sec:appendix-benchmarks}

We record the selection attrition for Corrigenda, the development inventory for
Errata, and the independent blind validation of Errata's pre-audit edit
categories (\autoref{sec:dataset}).

\subsection{Corrigenda filtering and label validation}\label{sec:appendix-corrigenda-build}

\begin{table}[t]
  \centering
  \footnotesize
  \caption{Sequential metadata filtering of \texttt{formal-conjectures} pull
    requests into Corrigenda's 220 evaluation pairs and 144 scored semantic
    defects.}\label{tab:corrigenda-filter}
  {\setlength{\tabcolsep}{5pt}%
\begin{tabular*}{\linewidth}{@{\extracolsep{\fill}}lrr@{}}
  \toprule
  Selection stage & Removed & Remaining \\
  \midrule
  Merged \texttt{misformalization} pull requests (May 2025--Nov 2026) & -- & 516 \\
  Reserve Jan--Aug 2026 pull requests for tool development & 145 & 371 \\
  Restrict to pull requests modifying a single existing Lean file & 31 & 340 \\
  Exclude pull requests inspected during tool design & 31 & 309 \\
  Keep earliest fix per file within each split & 34 & 275 \\
  Exclude files touched by any development pull request & 55 & 220 \\
  Exclude \tn{sorry}-placeholder items (65) and meaning-preserving rewrites (11) & 76 & 144 \\
  \bottomrule
\end{tabular*}}

\end{table}

We summarize the sequential filtering of \texttt{formal-conjectures}~\cite{firsching2026formal}
pull requests in \autoref{tab:corrigenda-filter}. Two structural artifacts of
metadata filtering affect split comparisons. First, excluding previously read
descriptions removed the 12 pre-2026 definition fixes from our initial survey,
leaving only one wrong-definition item in the early split. Second, 15 files
contribute one item to the early split and one later fix to the main split.
Every item is pinned offline at its original commit and Lean toolchain
(4.17--4.33), spanning \num{1292} theorems across 218 theorem-bearing files
(two items edit non-theorem files). In the three-judge blind category
validation of \autoref{sec:dataset-corrigenda}, pairwise agreement among the
three judges ranged from \qty{85.4}{\percent} to \qty{89.6}{\percent}.

\subsection{Errata developments and planted edits}\label{sec:appendix-errata-build}

\begin{table}[t]
  \centering
  \footnotesize
  \caption{Errata developments across three public AI proof releases (Lean
    4.32--4.34). Each development also supplies one unedited control
    module.}\label{tab:errata-devs}
  {\setlength{\tabcolsep}{2.2pt}%
\begin{tabular*}{\linewidth}{@{\extracolsep{\fill}}lllr@{}}
  \toprule
  Source release & Development & Split & Planted edits \\
  \midrule
  \texttt{openai/ten-proofs}~\cite{openai2026tenproofs} & Multicolor triangle Ramsey numbers & Evaluation & 8 \\
   & Non-sofic groups & Evaluation & 8 \\
   & 2-degenerate graphs & Calibration & 10 \\
  \midrule
  \texttt{openai/math}~\cite{openai2026math} & Short Egyptian fractions & Evaluation & 6 \\
   & Circulant Hadamard matrices & Evaluation & 7 \\
   & Van der Waerden numbers & Evaluation & 8 \\
   & Jacobsthal's function & Evaluation & 9 \\
   & Seymour's second neighborhood conjecture & Calibration & 21 \\
  \midrule
  \texttt{anthropics/formal-math}~\cite{anthropic2026formalmath} & Zeros of $\zeta(s)$ & Evaluation & 11 \\
   & $\mathrm{VP} \ne \mathrm{VNP}$ & Evaluation & 12 \\
  \midrule
  \emph{Total} & \emph{10 developments (+10 unedited controls)} & \emph{8 eval., 2 calib.} & \textbf{100} \\
  \bottomrule
\end{tabular*}}

\end{table}

Errata spans ten proved developments on Lean 4.32--4.34
(\autoref{tab:errata-devs}). Each evaluation edit modifies one definition and
compiles; we verified 48 of the 51 instance-falsifying judgments mechanically
in a private Lean test file before running any audit. Sandboxed blind sessions
authored both the calibration references and the evaluation references, but the
two reference sets differ in shape: calibration claims quantify explicitly over
small \tn{Fin\,$n$} graphs, whereas 43 of the 56 evaluation claims are closed
propositions without leading parameters for enumeration
(\appref{sec:appendix-mech-diagnostics}).

\subsection{Independent confirmation of Errata edit categories}\label{sec:appendix-errata-validation}

To validate our pre-audit Errata edit categories independently, three isolated
blind model judges from distinct families (GPT-6.2-Sol, Claude Opus~5.5, and
DeepSeek-V4-Pro) classified all 110 shuffled cards (100 planted edits and 10
unedited controls, stripped of categories, witnesses, and audit verdicts).
Round-1 agreement reached Fleiss's $\kappa = 0.81$ overall ($0.83$ on the 77
evaluation modules). After one anonymized exchange round on the 15 cards with
split votes, agreement rose to Fleiss's $\kappa = 0.89$ overall and $0.90$ on
the evaluation split, with the panel majority matching 72 of 77 frozen
evaluation labels (Cohen's $\kappa = 0.87$ against the frozen labels).
Adjudicating all 18 cards with any disagreement confirmed 16 frozen labels and
noted 2 disputed boundaries (\texttt{van-der-waerden/\allowbreak no-positivity}
in evaluation, which alters $W$ only at $r = 0$, and
\texttt{two-degenerate/\allowbreak natural-division} in calibration). We keep
all frozen pre-audit labels unchanged in our reported scores.

  \section{Mechanical search baseline}\label{sec:appendix-mechanical}

Mechanical search is an engineered model-free comparator that shares Refuto's
derived goals and fresh three-axiom kernel replay gate
(\autoref{sec:method-baseline}). We summarize its candidate generators, budget
and tuning isolation, and why enumeration misses evaluation defects. Detailed
batch settings, coverage-log schemas, and development-pilot traces appear in
the artifact.

\subsection{Candidate synthesis and generators}\label{sec:appendix-mech-generators}

\begin{table}[t]
  \centering
  \caption{Type-directed generator rules and restrictions in the frozen
    mechanical-search catalog.}\label{tab:mechanical-generators}
  \scriptsize
\setlength{\tabcolsep}{2.8pt}
\begin{tabularx}{\linewidth}{@{}
    >{\raggedright\arraybackslash}p{0.20\linewidth}
    >{\raggedright\arraybackslash}X
    >{\raggedright\arraybackslash}p{0.32\linewidth}@{}}
  \toprule
  Binder shape & Generated objects & Restrictions \\
  \midrule
  Type variables (\tn{Type*}) &
    Pool: \tn{Empty}, \tn{Bool}, \tn{Fin}\,$n$, \tn{ZMod}\,$n$, \tn{Multiplicative} ($n \le 6$); \tn{DihedralGroup}\,$n$, \tn{Equiv.Perm (Fin}\,$n$\tn{)} ($n \le 4$); \tn{QuaternionGroup 2}; products ($2 \le a \le b \le 4$); $\mathbb{N}, \mathbb{Z}, \mathbb{Q}, \mathbb{R}, \mathbb{C}$ &
    Instance checks per type and across multi-variable tuples; skips joint checks above \num{4096} tuples \\
  Scalars and elements &
    All elements of finite pool carriers; size-layered numerals on $\mathbb{N}, \mathbb{Z}$, reduced $p/q$ on $\mathbb{Q}, \mathbb{R}$, Gaussian rationals $a + bi$ on $\mathbb{C}$, $\{\tn{False}, \tn{True}\}$ on \tn{Prop} &
    $\mathbb{R}$ and $\mathbb{C}$ emit rationals and Gaussian rationals only (no irrationals) \\
  Topology instances &
    Inferred \tn{TopologicalSpace X} plus discrete ($\bot$) and indiscrete ($\top$) instances on eligible pool carriers &
    Only when both bounds synthesize and no later binder depends on the topology \\
  Containers, graphs, polynomials &
    Finite \tn{Set}/\tn{Finset} literals; \tn{SimpleGraph V} edge lists; univariate \tn{Polynomial R} (\tn{monomial} sums) &
    \tn{Polynomial} on $\mathbb{N}, \mathbb{Z}, \mathbb{Q}, \mathbb{R}, \mathbb{C}$, \tn{ZMod}\,$n$ ($n \ge 1$); no infinite sets or \tn{MvPolynomial} \\
  Functions and predicates &
    Finite-support predicates ($\alpha_1 \to \dots \to \alpha_k \to \tn{Prop}$); \tn{Empty.elim}; full \tn{if}-tables ($1 \le |D| \le 16$); closed numeric terms; constant-with-exceptions &
    Non-dependent arrows $D \to C$ only; dependent $\Pi$-binders are skipped \\
  Subobjects (12) and morphisms (6) &
    $\top$ and finite closures (\tn{Subgroup}, \tn{Submonoid}, \tn{Subsemigroup} + additive twins, \tn{Subsemiring}, \tn{Subring}, \tn{Subfield}, \tn{Submodule}/\tn{Ideal}, \tn{Subalgebra}, \tn{IntermediateField}); forms (\tn{LinearMap}, \tn{MonoidHom}, \tn{AddMonoidHom}, \tn{MulEquiv}, \tn{RingHom}, \tn{Equiv}) &
    Infinite carriers give $\top$ and finitely generated closures; incomplete forms fall back to raw fields \\
  Other structures and inductives &
    Non-indexed constructors up to depth 4; recursive data fields, inferred instances, tactic-chain axiom fields &
    Indexed inductives, dependent data fields, and unrecognized types are skipped \\
  \bottomrule
\end{tabularx}

\end{table}

Whereas property-based testers such as Plausible~\cite{elazar2026testing}
sample randomized \tn{Gen} instances, mechanical search synthesizes
size-layered Mathlib carriers directly from target signatures and emits offline
Lean refutation attempts for three-axiom replay. Each refutation goal extracts
only the target's type (excluding \tn{sorry} from the axiom closure),
instantiates leading binders from the frozen generator catalog
(\autoref{tab:mechanical-generators}), and runs a fixed heartbeat-capped tactic
chain so timeouts fail cleanly without inserting \tn{sorry}. Before invoking
Lean, mechanical search substitutes defining equalities and pre-filters
decidably false arithmetic or cardinality premises, alternating size-ordered
enumeration with random draws across size windows.

\subsection{Budgets, tuning isolation, and coverage}\label{sec:appendix-mech-budgets}

\begin{table}[t]
  \centering
  \caption{Frozen mechanical-search campaigns. Proc.: processes; IF:
    instance-falsifying; FA: automatic false alarms. $^{\ast}$Excludes 1/1
    positive control. $^{\dagger}$Three Step~1 \tn{vacuous} certificates on
    non-target lemmas replayed separately.}\label{tab:mechanical-runs}
  \scriptsize
\setlength{\tabcolsep}{3pt}
\begin{tabularx}{\linewidth}{@{}
    l
    >{\raggedright\arraybackslash}p{0.20\linewidth}
    >{\raggedright\arraybackslash}p{0.20\linewidth}
    r
    r
    >{\raggedright\arraybackslash}X@{}}
  \toprule
  Corpus & Role and hints & Budget and workers & Searches & Checked & Scored recall (FA) \\
  \midrule
  ProofNet (134) &
    Tuning (+4 Mathlib tactics; no hints) &
    \qty{6}{\hour}/seed, 16 proc., 3 seeds &
    134/seed & \numrange{71612}{83748} &
    22/60 (raw 23/62; 0/70 FA) \\
  Errata (calib.) &
    Tuning (file unfolding hints) &
    \qty{900}{\second}, \num{4000} draws/edit, 8 proc. &
    34 & \num{128060} &
    24/31 edits (11/12 IF; 0/2 FA)$^{\ast}$ \\
  Errata (eval.) &
    Untuned evaluation (no hints) &
    \qty{900}{\second}, \num{4000} draws/edit, 8 proc. &
    86 & \num{81114} &
    0/69 edits (0/51 IF; 0/8 FA) \\
  Corrigenda (218) &
    Untuned evaluation (no hints) &
    \qty{900}{\second}/search, no references &
    611 & \num{443416} &
    2/144 items (0 FA)$^{\dagger}$ \\
  \bottomrule
\end{tabularx}

\end{table}

We report all four frozen campaigns in \autoref{tab:mechanical-runs} under each
benchmark's budget unit (\qty{6}{\hour} per ProofNet seed, \qty{900}{\second}
and \num{4000} draws per Errata edit, and \qty{900}{\second} per Corrigenda
search). Tuning remained strictly isolated from the held-out evaluation splits.
Selected ProofNet misses informed the generator catalog and added four Mathlib
tactics (\tn{norm\_num}, \tn{positivity}, \tn{fun\_prop}, and \tn{tauto}),
while Errata's two calibration files supplied file-level unfolding hints
catching 24 of 31 compiling edits (11 of 12 instance-falsifying, zero false
alarms). By contrast, Errata's eight evaluation references and Corrigenda
carried no hints and were never used in tuning. Across all campaigns,
exhausting the generated candidate stream does not establish completeness,
because generated candidates can fail elaboration or exceed per-tactic
heartbeat caps.

\subsection{Why enumeration misses evaluation defects}\label{sec:appendix-mech-diagnostics}

\begin{table}[t]
  \centering
  \footnotesize
  \caption{Errata edits detected by both agents (39 of 69) grouped by the
    shape of their refuting reference claims.}\label{tab:mech-errata-misses}
  {\setlength{\tabcolsep}{4pt}%
\begin{tabularx}{\linewidth}{@{}lr>{\raggedright\arraybackslash}X@{}}
  \toprule
  Refuting claim shape & Edits (of 39) & Why mechanical search missed \\
  \midrule
  Closed claims only & 29 & No leading parameter to enumerate; single check at \tn{[]} cannot synthesize internal witnesses (e.g., the two-gate circuit in \autoref{fig:case-studies}(b)) \\
  Both closed and parameterized & 7 & Parameterized claims need project-local unfolding absent without hints \\
  Parameterized $\forall \varepsilon : \mathbb{R}$ claims only & 3 & Falsifying $\varepsilon$ values lie in the stream, but fixed tactics cannot unfold project-local Hamming distances without hints \\
  \bottomrule
\end{tabularx}}

\end{table}

Targets without generated binder assignments still run once with an empty
assignment (refuting two ProofNet statements). Across Errata's eight evaluation
references (56 claims: 43 closed without leading parameters and 13
parameterized), the 39 edits caught by both Codex and Claude Code split into
three groups (\autoref{tab:mech-errata-misses}). Nearly all of the \num{81114}
Errata mechanical checks ran on the 13 parameterized claims, yet none yielded a
refutation: the 4 polymorphic $\mathrm{VP} \ne \mathrm{VNP}$ claims hold under
all six undetected asymptotic edits (all proved by companion \tn{prove}), the 3
$\zeta(s)$ window claims assume nonconstructive zero premises absent from
Mathlib, and the 6 \tn{non-sofic} and \tn{ramsey} claims require unfolding
project-local definitions that the fixed tactic chain cannot reduce without
hints. This contrast explains why mechanical search catches 24 of 31 edits on
the parameterized, hint-bearing calibration split yet 0 of 69 on the untuned
evaluation split.

  \ifdefined\RefutoAppendixOnly
    \printbibliography
  \fi
\fi

\end{document}